\documentclass[]{raa}            

\usepackage{graphicx,times}             
\usepackage{natbib}
\usepackage{amssymb,amsmath}
\bibpunct{(}{)}{;}{a}{}{,}
\usepackage{threeparttable}

\usepackage[pagebackref=true]{hyperref}

\begin{document}

  \title{X-ray Spectral Evolution of Neutron Star Low-mass X-ray Binaries: XSPECT/XPoSat view
}

   \volnopage{Vol.0 (20xx) No.0, 000--000}      
   \setcounter{page}{1}          

   \author{Vivek Kumar Agrawal
      \inst{1}
   \and Rwitika Chatterjee
      \inst{1}
   \and V. P. Shyam Prakash
      \inst{1}
   }

   \institute{Space Astronomy Group, ISITE Campus, U. R. Rao Satellite Centre, Bangalore, India, 560037 {\it vivekag@ursc.gov.in}\\
   {\small Received 20xx month day; accepted 20xx month day}}

\abstract{ We present the results of a detailed spectral evolution study of six  neutron star low-mass X-ray 
binaries: Cyg X-2, 4U 1820-30,4U 0614+091, Ser X-1, GX 9+1, and 4U 1735-44, in the soft energy band using data from X-ray SPECtroscopy and Timing (\textit{XSPECT}) payload onboard \textit{XPoSat}. The observations revealed a prominent HB and NB in the HID of Cyg X-2. The source 4U 0614+091 showed `island' and `banana' states, 4U 1820-30 remained in the lower island state. The X-ray spectra of these sources are well described by a thermal Comptonization model,  in which disk emission is either partially or completely Comptonized by a thermal corona. We  detect  an absorption feature at $\sim$ 1 keV in the X-ray spectra of 4U 1820-30 and 4U 0614+091. The X-ray spectra of Cyg X-2 required a low energy emission line at $0.9-1.0$ keV. An iron line at $\sim$ 6.6 keV was detected in five sources, excluding 4U 0614+091. In Cyg X-2, the optical depth  increased from 14 to 20, while the electron temperature ($kT_e$) decreased from $\sim$ 2.2 keV to $\sim$ 1.3 keV as  the source moved from HB to lower NB. During this transition, the inferred inner disk radius also showed an increase from $\sim$ 130 km to $\sim$ 220 km as the source evolved from the HB to lower NB. We further find that  the photon index decreases with increasing total flux in atoll sources, indicating spectral hardening. $kT_e$ decreased from $\sim$ 100 keV to $\sim$ 1.3 keV  as the source 4U 0614+091  moved from the island to the banana state. The source 4U 1820-30  exhibited cooling of the corona with increasing X-ray flux. Ser X-1, GX 9+1, and 4U 1735-44 were found in the soft spectral state, where the accretion disk appears truncated and is covered by an optically thick, low temperature corona. We discuss the implications of our findings in detail. 
}

   \authorrunning{Agrawal et al }            
   \titlerunning{XSPECT View of Neutron Star Low-mass X-ray Binaries }  
   \maketitle

\section{Introduction}
In a low-mass X-ray binary,  a weakly magnetized neutron star or a black hole accretes matter through Roche-lobe overflow from a late type companion star with a mass $<$ 1 $M_\odot$. Low-mass X-ray binaries with the accreting compact object  as neutron stars (NS-LMXBs) are of special interest, as they provide a natural laboratory for understanding the accretion mechanisms close to ultra-dense objects. A small fraction of these systems has an almost persistent luminosity close to the Eddington rate. They show subtle variations in  luminosity in the range of $0.5-1.0$ $L_{Edd}$ on time scales of a  few hours to a few days, producing a Z-type track in their color-color diagram (CCD) and the hardness-intensity diagram (HID) \citep{1989A&A...225...79H, 1989A&A...225...48S}. Three distinct branches that combine to form this track are called the horizontal branch (HB: top-left), normal branch (NB: middle), and flaring branch (FB: bottom-right). These sources are named `Z' sources,  and their spectral
and temporal properties change  systematically along these tracks \citep{2002A&A...386..535D,2003MNRAS.346..933A,2002ApJ...568..878H,2002MNRAS.333..665J}.
A large fraction of low-luminosity NS-LMXBs that show luminosity variations in a slightly larger range ($0.05-0.2$ $L_{Edd}$) on time scales from days to a few months and  trace  `island' and `banana'-type shapes in the CCD and HID are called `atoll' sources \citep{1989A&A...225...79H}.  The orbital period of LMXBs lies in the range of  80 minutes to a few tens of days \citep{2007A&A...469..807L}. There is another class of LMXBs with an orbital period shorter than 80 minutes, having a hydrogen-poor star or a white dwarf as a companion \citep{2023A&A...677A.186A}. These  objects are called ultra-compact X-ray binaries (UCXBs). Currently, there are a total of 20 confirmed UCXBs with an orbital period  $<80$ minutes \citep{2023A&A...677A.186A}.

Multiple approaches have been used to model the X-ray spectra of NS-LMXBs. It is expected that X-ray emission from these sources will have  contributions from the accretion disk, neutron-star surface, and a hot corona surrounding the compact object. Therefore, in one of the approaches, the X-ray spectra of these sources are described as the sum of the multi-color disk (MCD) emission from a standard-thin disk and the Compton up-scattered component from a hot-corona \citep{1984PASJ...36..741M, 1989PASJ...41...97M}. In another approach, the spectra have contributions from the hot surface of the NS and from a hot  corona/inner-flow \citep{1986MNRAS.218..129W}. The emission from the neutron star surface is modeled with a single temperature blackbody (BB), and that from a corona is described by various Comptonized emission models. 

The X-ray spectra of the atoll sources show a significant evolution along the HID. X-ray spectra in the island state are generally hard, with a corona temperature  $>10$ keV and an optical depth $<2$ \citep{2008ApJ...688.1295T, 2001AdSpR..28..307B}. In the banana state, the X-ray spectra are soft, with a Comptonization temperature of $<$ 5 keV and an optical depth in the range of $5-15$ \citep{2002MNRAS.337.1373G, 2008ApJ...688.1295T, 2018MNRAS.477.5437A,2023MNRAS.518..194A}. However, X-ray spectra of Z-sources show less variation and are soft in nature.  The Comptonization component of Z-sources has a temperature  $<2$ keV, and the optical depth is in the range of 5-15  \citep{2000ApJ...544L.119D, 2002A&A...386..535D,2003MNRAS.346..933A, 2006ChJAS...6a.257I, 2025PASA...42...52A}.  X-ray spectra of Z and atoll sources have also been described using a combination of MCD, BB, and constrained broken power-law components \citep{2007ApJ...667.1073L, 2009ApJ...696.1257L}. The emission from the corona can also be reflected from the accretion disk, producing a broad iron line in the range of 6.4-6.7 keV and a 'Compton-hump' in the energy range of $10-40$ keV. Hence, often a relativistic reflection component is also required in the X-ray spectra of low-mass X-ray binaries \citep{2022ApJ...927..112L,2025PASJ...77S.117L, 2025ApJ...994..132S}. 

In this work, we investigate the spectral evolution of six NS-LMXBs: Cyg X-2, 4U 1820-30, 4U 0614+0914, Ser X-1, GX 9+1, and 4U 1735-44, using data from the X-ray SPECtroscopy and Timing  (\textit{XSPECT}) payload on-board \textit{XPoSat}. \textit{XPoSat} is India’s first dedicated X-ray spectro-polarimetry mission and carries two co-aligned instruments: the POLarimeter Instrument in X-rays (\textit{POLIX}; \cite{2024cosp...45.1485P}) and XSPECT \citep{2025JATIS..11c5001V}. \textit{POLIX} is a Thomson scattering based X-ray polarimeter operating in the 8-30 keV energy range, while XSPECT is a soft X-ray spectrometer sensitive in the $0.8-15$ keV band. \textit{XSPECT} consists of 16 Swept Charge Devices (SCDs) arranged in four quads with two different FoVs: seven SCDs are equipped with 3$^\circ$ $\times$  3$^\circ$ collimators, while 8 devices have 2$^\circ$ $\times$ 2$^\circ$ collimators. The remaining detector is shielded with a 0.5 mm tantalum sheet to block X-rays in the \textit{XSPECT} band of interest and monitor the charged-particle-induced background. \textit{XSPECT} provides an effective area of approximately 30 cm$^2$ at 6 keV. Further details of the instrument and its calibration are presented in \citet{2025JATIS..11c5001V}  and \citet{2025JATIS..11d4007C}, respectively.

The long exposure times required for statistically significant X-ray polarimetric measurements  naturally result in extended observations of bright X-ray sources by \textit{XPoSat}, typically spanning several days to weeks. This provides a valuable opportunity for \textit{XSPECT} to monitor these sources over long periods and study their spectro-temporal evolution. In addition, the high count-rate handling capability of \textit{XSPECT} ($<$1\% pile-up up to $\sim$ 60 Crab) makes it particularly suitable for tracking spectral state evolution in bright NS-LMXBs. Recently, \textit{XSPECT} observations have enabled detailed soft X-ray spectral studies of the brightest persistent X-ray source Sco X-1 across its complete Z-track \citep{2025MNRAS.543.3754S}, while a superburst from 4U 1608-52 was monitored throughout its evolution, allowing detailed time-resolved studies of the burst behavior \citep{2026MNRAS.549ag956C}. In this work, we have selected one Z-source, Cyg X-2, and 5 atoll sources to investigate the spectral evolution across different accretion states in NS-LMXBs. The long-duration \textit{XSPECT} observations allow us to track the movement of these sources across different spectral states and carry out a comprehensive study of the corresponding changes in their accretion geometry and coronal properties.
\begin{table*}
\caption{Observation log.}
\label{tab:obs-log}
\begin{tabular}{llll}
\hline
Object &  Start UT & End UT & Exposure time (in ks) \\
\hline
Cyg X-2 & 2025-11-03 00:42:59 & 2025-11-11 22:47:02 & 169.9\\
4U 1820-30 & 2025-04-17 00:21:08  & 2025-04-20 22:46:28 &  56.9\\
& 2025-04-28 00:46:21 &2025-05-03 23:48:38  & 121.1\\
4U 0614+091 & 2025-11-28 00:35:23 & 2025-12-07 23:12:21 & 209\\
Ser x-1 & 2025-05-24 01:15:36 & 2025-06-02 23:57:35 & 219.7\\
GX 9+1 & 2025-05-04 01:09:24 & 2025-05-08 23:49:52 & 107\\
 & 2025-05-10 22:24:43& 2025-05-13 17:22:02 & 65.4\\
4U 1735-44 & 2025-07-08 01:25:41 & 2025-07-13 22:48:23 & 140.7\\
 &2025-07-21 00:46:31 & 2025-07-27 23:59:59 & 139.3\\
\hline
\end{tabular}
\end{table*}
\subsection{Cyg X-2}
Cyg X-2 is an NS-LMXB that traces a Z-type track in its CCD and HID \citep{1989A&A...225...79H}. The
orbital period of Cyg X-2  is 9.84 days and hosts a neutron star with
mass~ $\sim$ 1.7 $M_\odot$ \citep{2010MNRAS.401.2517C}. The distance to the source has been estimated to be 7.2 kpc \citep{1999MNRAS.305..132O}. The inclination of the system is $\sim$ 62$^\circ$ \citep{1999MNRAS.305..132O}. 
  The early multi-wavelength  observation of the source revealed that the UV flux is correlated with the position on the Z-track, suggesting that the mass accretion rate increases from HB to FB \citep{1990A&A...235..131H}. It also shows long term intensity variations with a period $\sim$ 78 days caused by either a precessing accretion disk or a precessing neutron star \citep{1996ApJ...473L..45W, 1997A&A...323..399W}. Due to these long term X-ray
intensity variations, the shape of the Z-track as well as the spectro-temporal
properties are affected \citep{1996A&A...311..197K,1997A&A...323..399W}. The source has also shown type I X-ray bursts \citep{1998ApJ...498L.141S}, confirming  the NS nature of the accretor in the source.  The nature and evolution  of broad-band X-ray spectra along the Z-track  have been investigated using \textit{BeppoSAX} and \textit{BeppoSAX+RXTE} data \citep{2002ApJ...567.1091P,2002A&A...386..535D}. \cite{2002A&A...386..535D} described the X-ray spectra of the source with a model composed of a MCD component (\textit{diskbb} in XSPEC: \cite{1989PASJ...41...97M}) and Comptonized emission (\textit{compTT} in XSPEC:\cite{1994ApJ...434..570T}). They also found emission lines at $\sim$ 1 keV and $\sim$ 6.7 keV. A non-thermal component extending beyond 30 keV was also observed. \citet{2002ApJ...567.1091P} described joint \textit{RXTE/BeppoSAX}  with two different approaches (\textit{DISKBB+compTT, BB+compTT}). The X-ray spectra of the source have also been modeled with a combination of two Comptonization components \citep{2009A&A...498..509F}. The source exhibited X-ray dips in the FB during \textit{NuSTAR} observations. The source spectra during the dip and non-dip periods were described using a model consisting of emission from  MCD, a Comptonized component, and relativistic reflection components \citep{2018MNRAS.474.2064M}. The emission line at $\sim$ 1 keV has also been observed during the \textit{NICER} observations \citep{2025ApJ...978...75S}.
\subsection{4U 1820-30}
4U 1820-30 is a UCXB with an 11.4 minute orbital period \citep{1987ApJ...312L..17S, 2023A&A...677A.186A}, located in the globular cluster NGC 6624. The companion in 4U 1820-30 is a helium white dwarf star in the mass range 0.06-0.08 $M_\odot$ \citep{1987ApJ...322..842R,1987ApJ...312L..17S}. The distance to the system is constrained to be 8.4 kpc \citep{2004MNRAS.354..815V}. The neutron star nature of the compact object in 4U 1820-30 was confirmed by the observation of  type-I X-ray bursts \citep{1976ApJ...205L.127G}.  Long term \textit{RXTE} observations of the source revealed a complete atoll track consisting of `island' and `banana' branches \citep{2000ApJ...542.1000B}. They  modeled the source spectra using a model composed of a cutoff power-law (CPL) plus a single temperature blackbody (BB), and CPL plus accretion disk emission (\textit{diskbb}). \citet{2000ApJ...542.1000B} also  tried a combination of \textit{compTT}  and BB components.  Recently, \textit{AstroSat} observed this source in the soft state, and the spectra were described using  either a combination of \textit{diskbb}, \textit{blackbody}, and the Comptonization model \citep{2026JHEAp..5000494G} or a sum of \textit{diskbb} and Comptonized emission \citep{2026ApJ..1002...51D}. The source exhibited absorption line features  of Ne and O in the \textit{Chandra} grating spectra \citep{2008ApJ...677.1233C}. Several  emission and absorption features were observed during photospheric radius expansion (PRE) bursts  from the source \citep{2025A&A...694A.266B} .  
\subsection{4U 0614+091}
The orbital period of 4U 0614+091 is 51.3 minutes \citep{2008PASP..120..848S},  placing it in the class of  UCXB \citep{2023A&A...677A.186A}. The source is classified as an atoll source \citep{1997ApJ...485L..37M, 1994ApJ...431..826S}. The detection of a thermonuclear burst suggested that the accretor in the system is a neutron star \citep{1992A&A...262L..15B}. The distance to the source  4U 0614+091 has been estimated to be $\sim$ 3.2 kpc based on the PRE burst \citep{2010A&A...514A..65K}.
Simultaneous \textit{NuSTAR} and \textit{NICER} spectra were fitted with a model composed of two thermal components (\textit{diskbb} and \textit{blackbody}), a cutoff power-law component, and a reflection feature \citep{2023ApJ...957...27M}. The source showed an absorption edge at $\sim$0.87 keV  during these observations.

\subsection{Ser X-1}
Ser X-1 is a bright atoll source discovered in 1965 \citep{1965Sci...147..394B}. The detection of type I X-ray bursts suggests a neutron star nature for the compact source \citep{1976IAUC.2983....1L}.  From the peak flux of the PRE burst, the distance to the source was estimated to be $\sim$ 7.7 kpc \citep{2008ApJS..179..360G}. \citet{2007ApJ...664L.103B} reported a broad and asymmetric iron line in the source using \textit{XMM-Newton data}. A recent observation of the source with \textit{XRISM} has revealed a double peaked structure in the iron line. Fitting this line with the relativistic spectral model suggests a low system inclination of around $\sim$ 5$^\circ$ \citep{2025ApJ...993L..41L}. The \textit{NuSTAR} spectrum of the source was described using a combination of soft disk emission and a Comptonized component \citep{2020MNRAS.494.3177M}. The source also exhibited a broad iron emission line during the \textit{NuSTAR} observation.
\subsection{GX 9+1}
GX 9+1 is a persistent atoll source \citep{1989A&A...225...79H}, located in the direction of the Galactic bulge \citep{1968ApJ...152.1005B} at a distance of 5 kpc \citep{2005A&A...439..575I}. The inclination of the system was constrained to be around 30$^\circ$ using the combined \textit{NuSTAR} and \textit{AstroSat} analysis \citep{2023MNRAS.525.2355T}. It was discovered in 1965 \citep{1967Sci...156..374F}.  Its 0.12-18 keV \textit{BeppoSAX} spectrum was described by a model composed of \textit{blackbody} and Comptonized emission \citep{2005A&A...439..575I}. The spectral modeling of  the 0.12-18 keV  \textit{BeppoSAX} spectrum required several absorption edges \citep{2005A&A...439..575I}.
\subsection{4U 1735-44}
4U 1735-44 is an X-ray burster  classified as an atoll source \citep{1989A&A...225...48S}. The optical photometry of the companion, which is a faint blue star, yielded an orbital period of $\sim$ 4.65 hours \citep{1986MNRAS.222P..15C}.  From PRE burst, its distance was determined to be $\sim$ 6.5 kpc \citep{2008ApJS..179..360G}. Recent spectro-polarimetric observations with \textit{IXPE} and \textit{NuSTAR} suggest that the inclination of the source is $\sim$ 40$^\circ$ \citep{2026ApJ..1002..143T}.  During simultaneous \textit{GINGA} and \textit{ROSAT} observations, the source was in the banana state, and the spectra were best described by a combination of Comptonization and blackbody emission \citep{1997ApJ...479..398S}. During the \textit{BeppoSAX} observations, the source was in the banana state, and the source spectrum was fitted with a combination of a multi-color disk component and Comptonized emission \citep{2013A&A...555A..17M}.
\\
\linebreak
In this work, we have carried out a detailed spectral evolution study of six NS-LMXBs using the \textit{XSPECT} data in the $0.8-15$ keV band. We compare their spectral nature by applying the same spectral model in order to understand the mechanism responsible for their evolution along the HID.  We present the observation and data reduction procedure in section 2. The procedure of spectral modeling  and timing analysis is described in section 3. The results are summarized in section 4. Finally, we discuss the results obtained from spectral evolution studies in section 5 and summarize the findings in section 6.
\begin{figure*}[htb!]
         \includegraphics[width=0.48\textwidth]{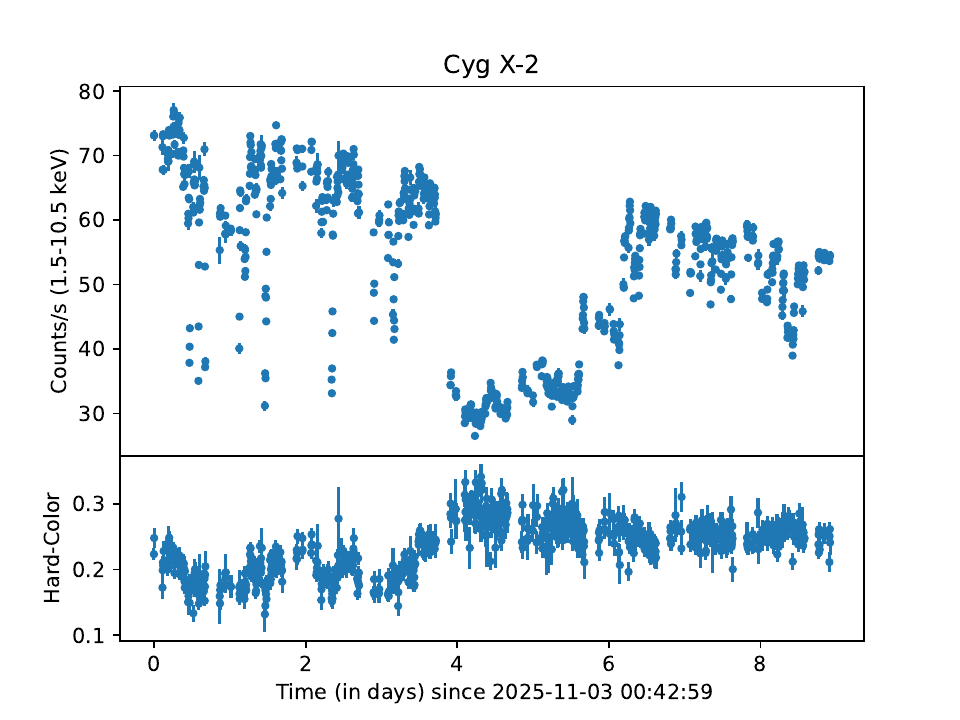}
         \includegraphics[width=0.48\textwidth]{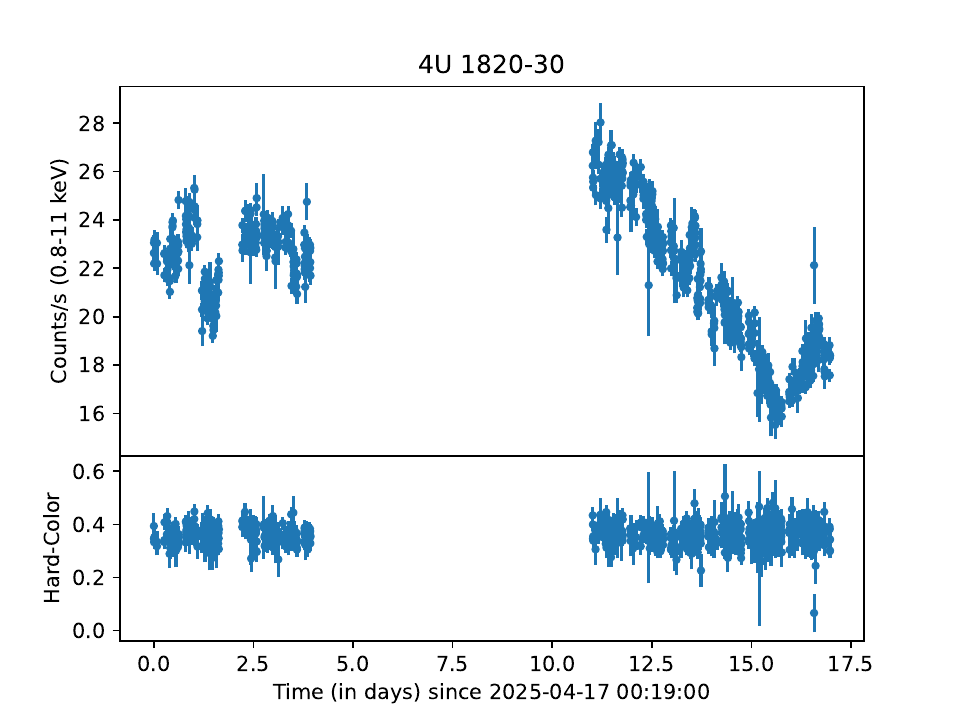}
         \includegraphics[width=0.48\textwidth]{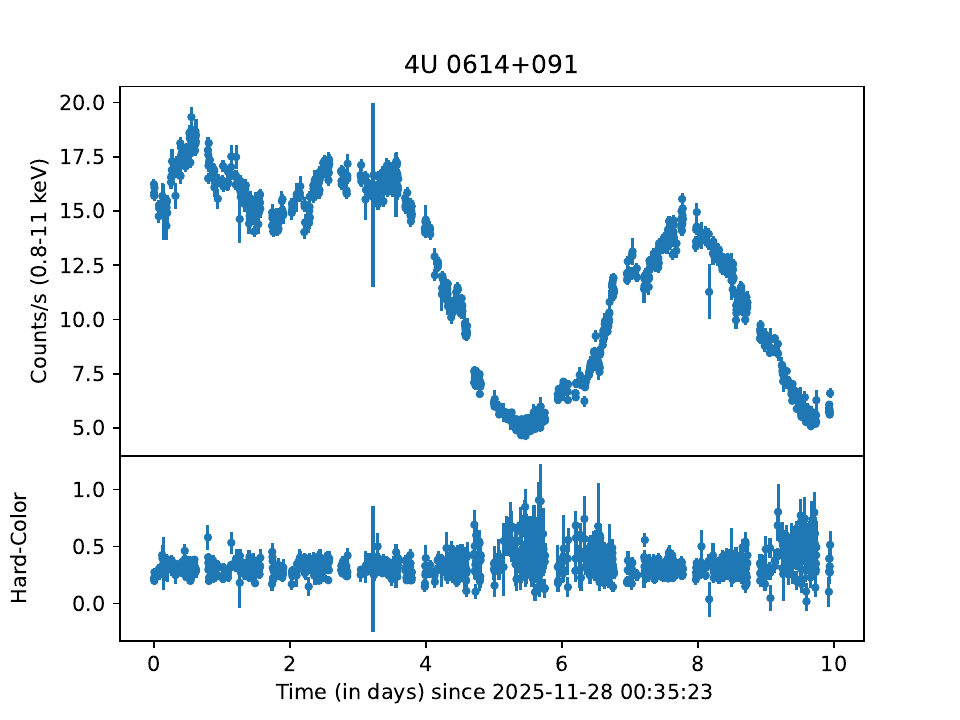}
         \includegraphics[width=0.48\textwidth]{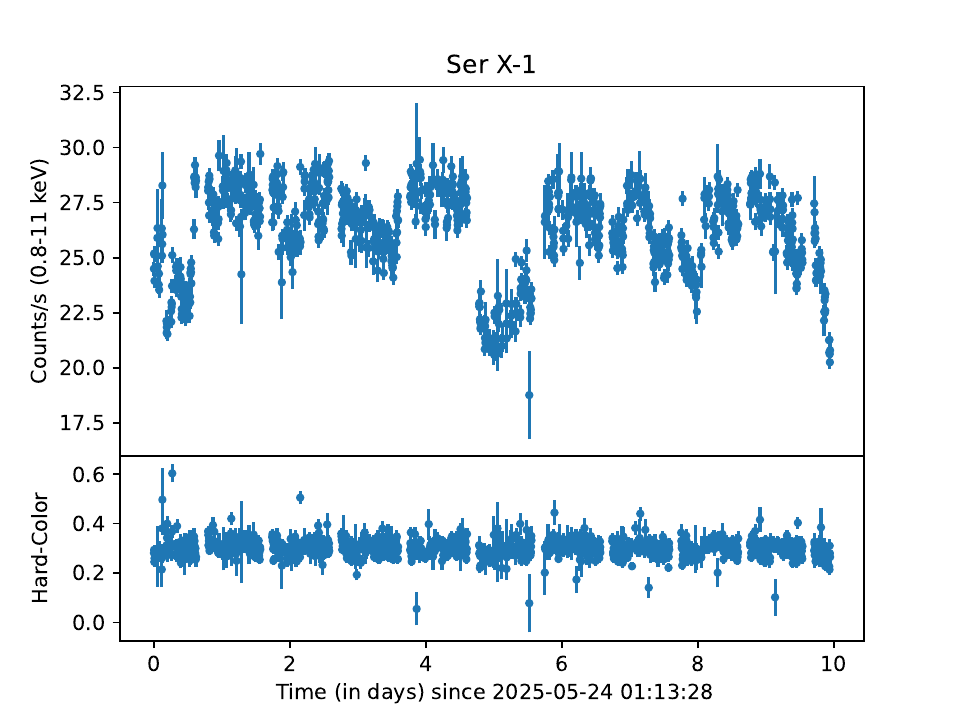}
         \includegraphics[width=0.48\textwidth]{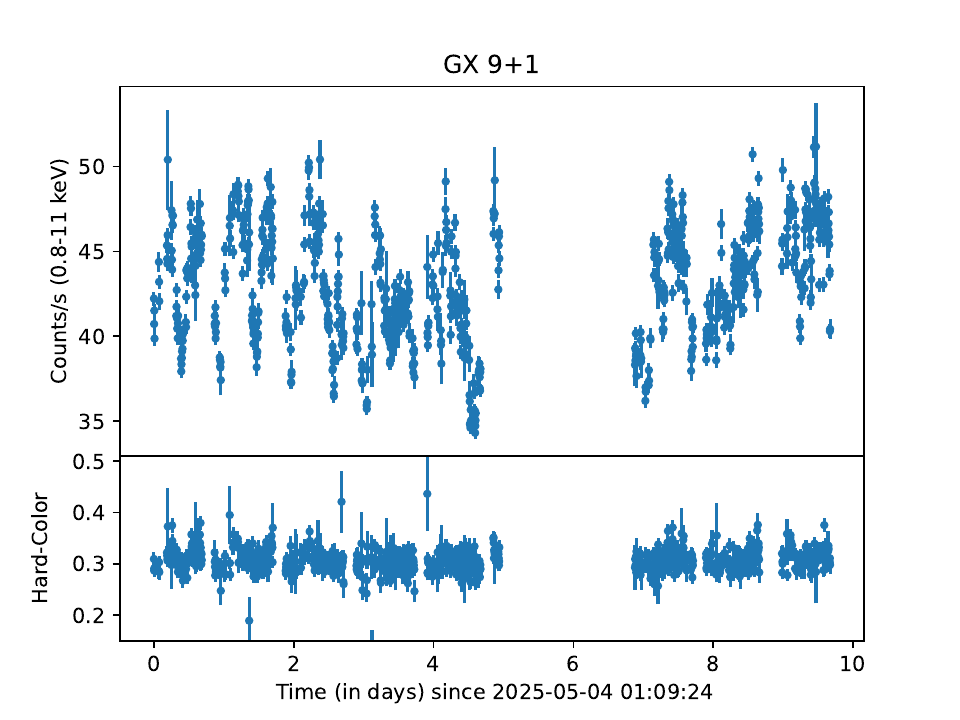}
         \includegraphics[width=0.48\textwidth]{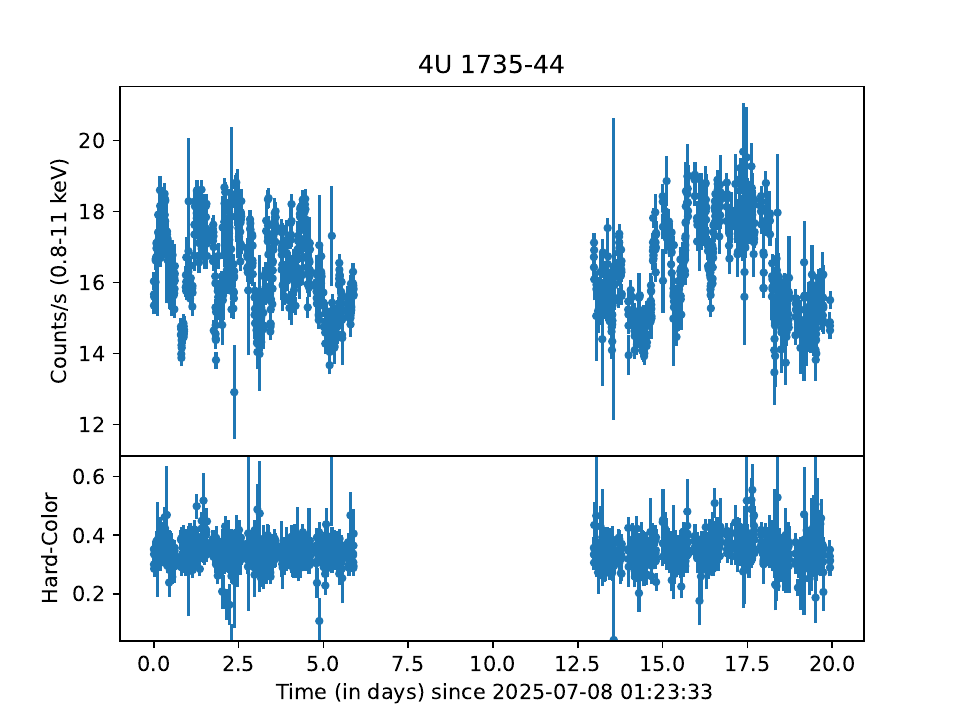}
        \caption{Lightcurves (top panel of each sub-figure) and hard color variations (bottom-panel of each subfigure) as function of time of six LMXBs}
        \label{fig:light}
     \end{figure*}

     \begin{figure*}
         \includegraphics[width=0.48\textwidth]{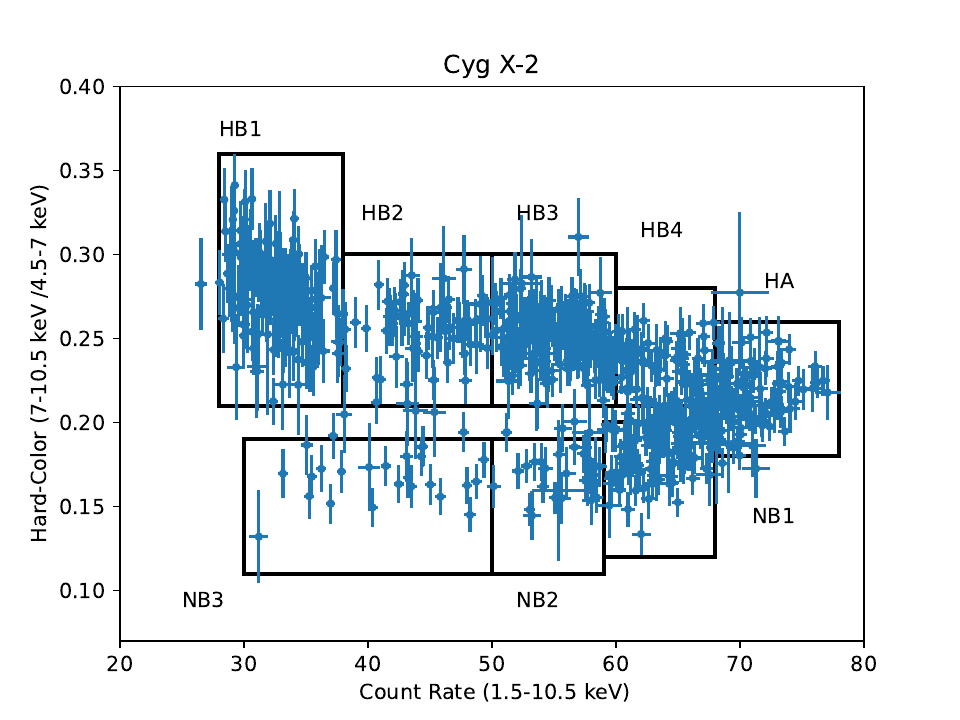}
         \includegraphics[width=0.48\textwidth]{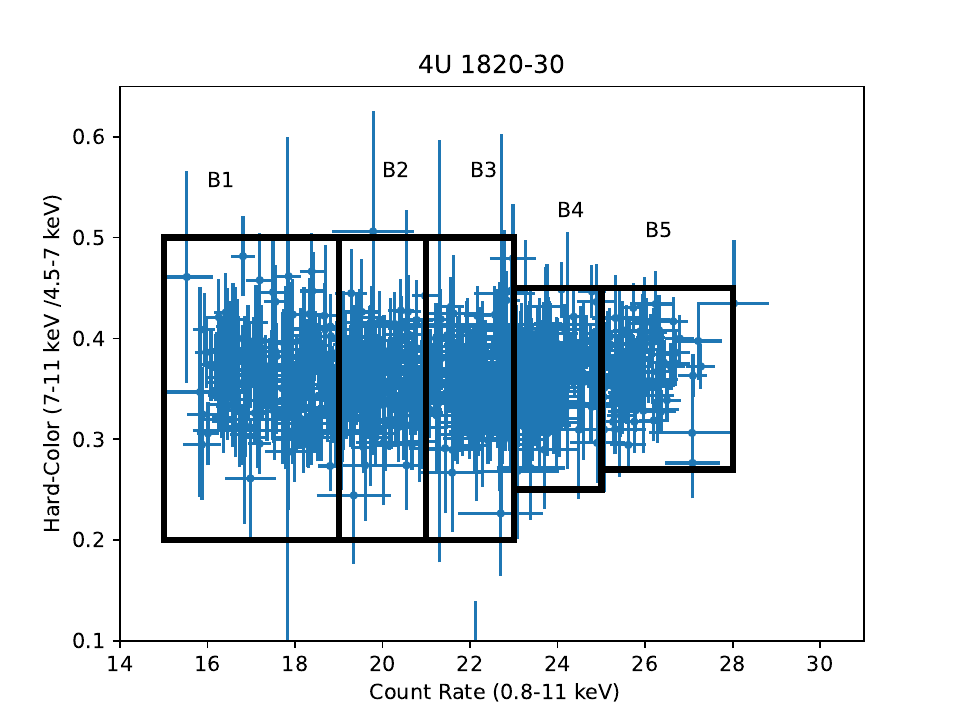}
         \includegraphics[width=0.48\textwidth]{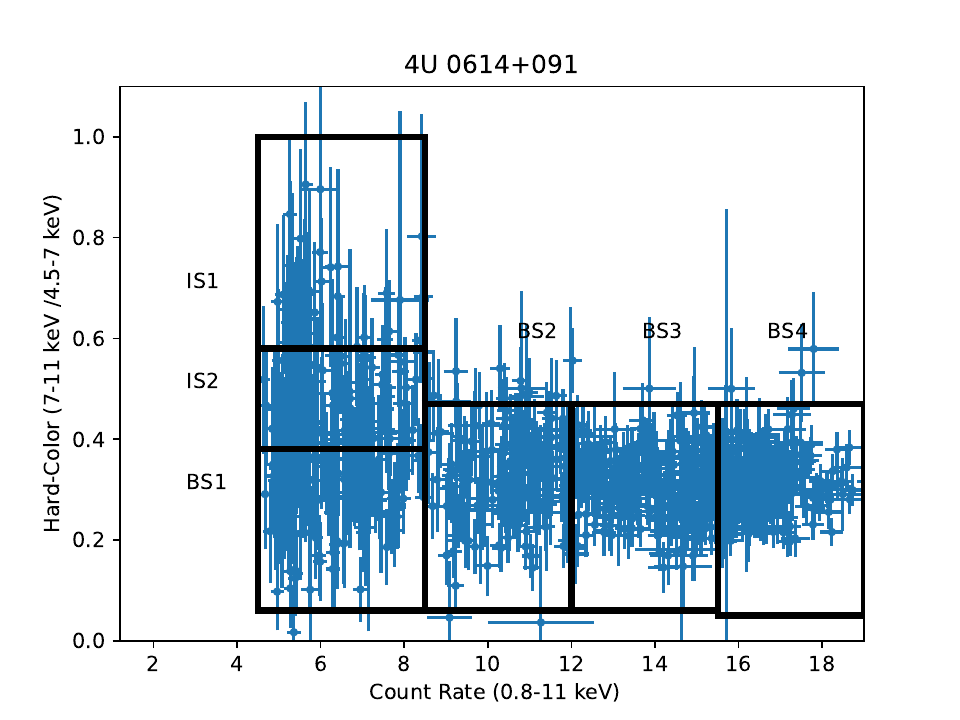}
         \includegraphics[width=0.48\textwidth]{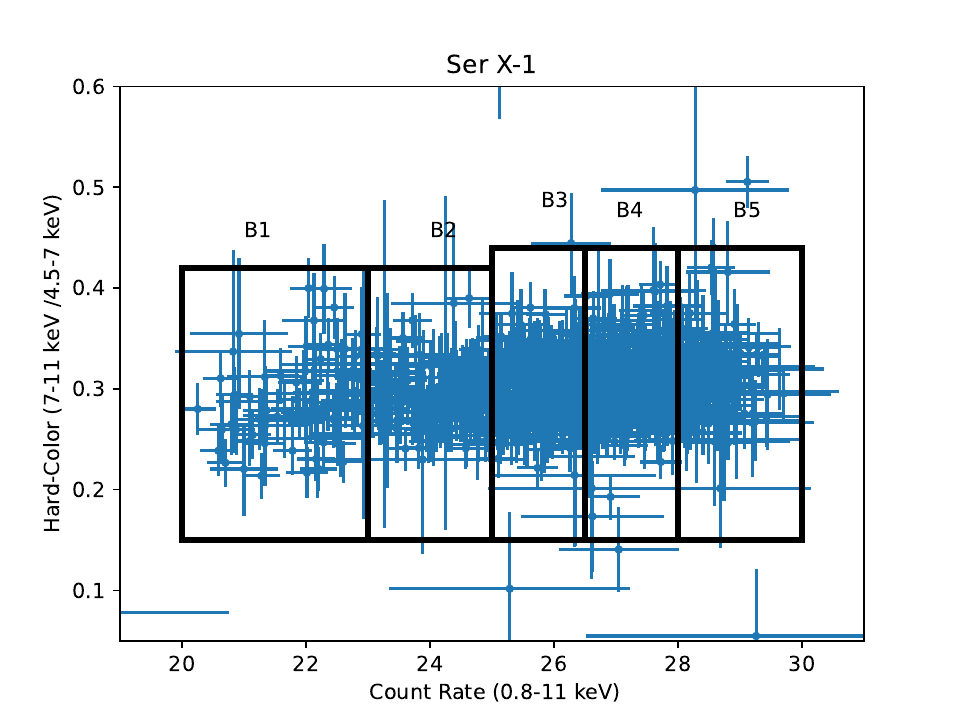}
         \includegraphics[width=0.48\textwidth]{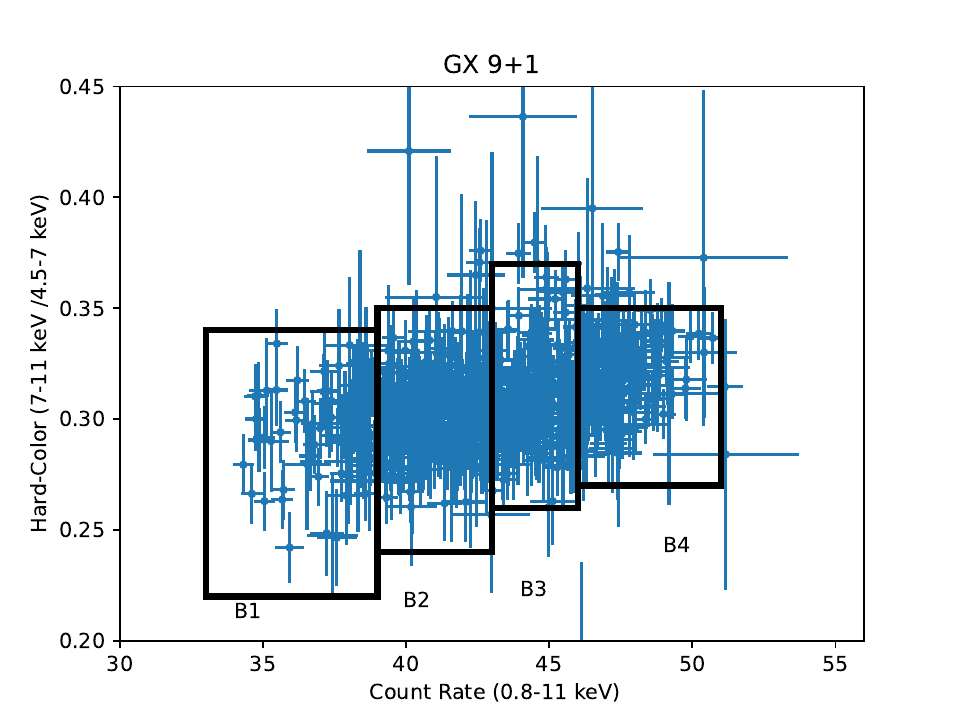}
         \includegraphics[width=0.48\textwidth]{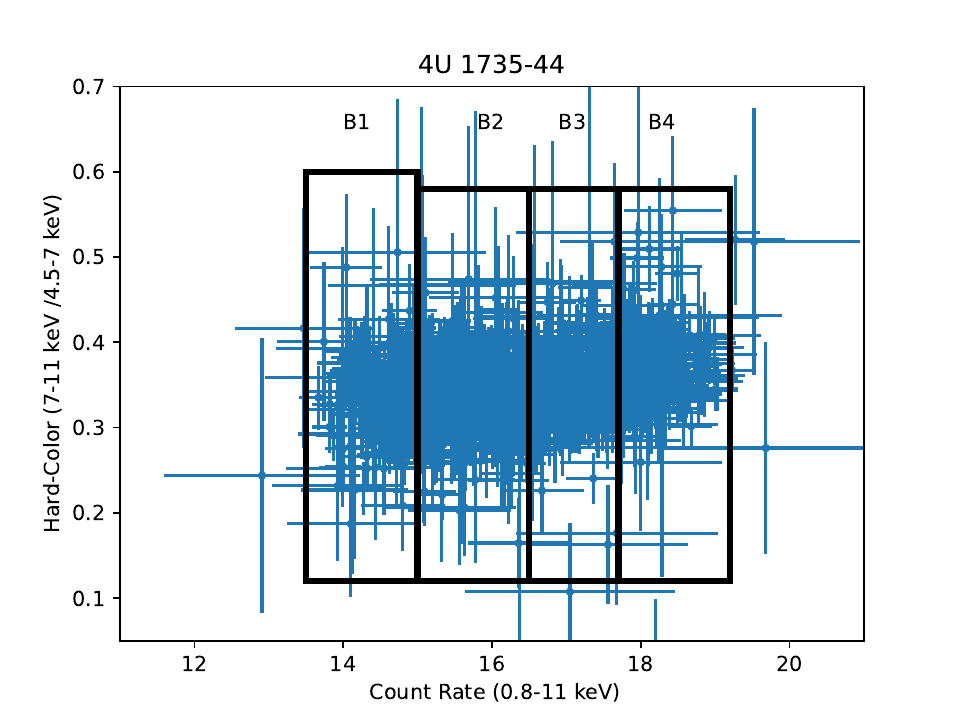}
     \caption{HIDs of NS-LMXBs studied in this work. Boxes represent the selection regions used to generate the X-ray spectra to investigate the spectral evolution. The used time bin size to generate the HIDs is 256 s.}
     \label{fig:hid}
     \end{figure*}
\begin{figure*}
\centering
\includegraphics[width=0.5\textwidth]{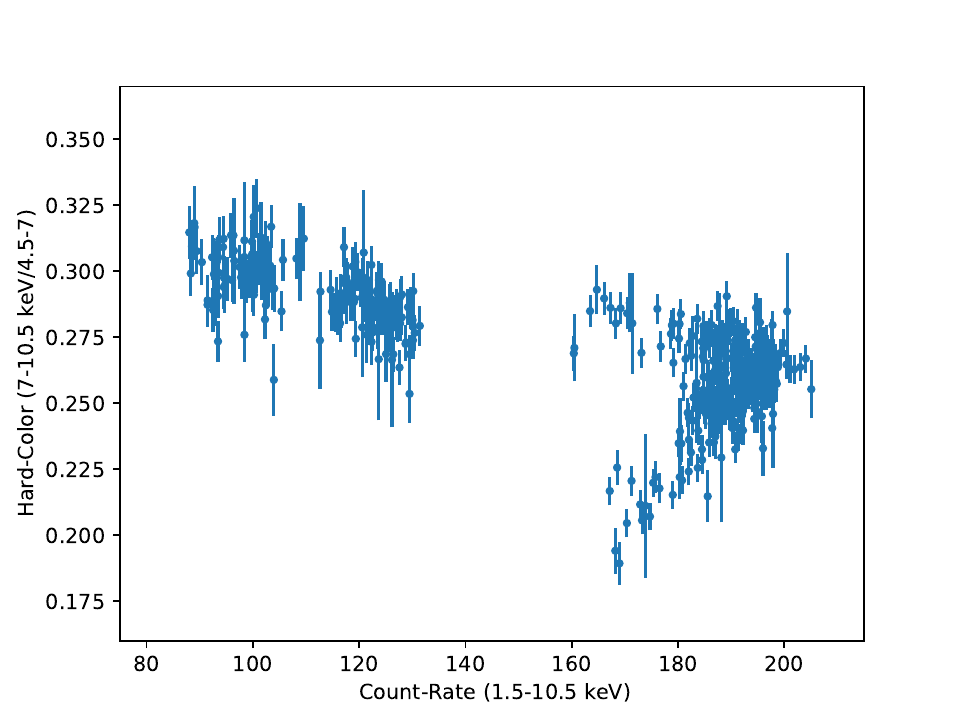}
\caption{Cyg X-2 HID constructed using data obtained from medium energy concentrators (MECS2 and MECS3) on-board \textit{BeppoSAX}.}
\label{fig:hidbeppo}
\end{figure*}
     
\section{Observations and Data Reduction}
We proposed long duration observations of six NS-LMXBs: Cyg X-2, 4U 1820-30, 4U 0614+091, Ser X-1, GX 9+1 and 4U 1735-44 with \textit{XSPECT} to capture the X-ray variabilities  and changes in emission processes  in these sources. The observation log is shown in Table \ref{tab:obs-log}.  The \textit{XSPECT} data reduction software
 \texttt{xspect\_pipeline\_l1l2} version 3.1.0\footnote[1]{\href{https://pradan1.issdc.gov.in/x01}{XSPECT software is available at https://pradan1.issdc.gov.in/x01/}} is used to reduce the \textit{XSPECT} data and  create standard products for spectral and temporal analysis. 
Using the task \texttt{xspl2screen}, standard filtering is applied, and level-2 files are generated from level 1 event files. The screening criteria used to generate the time tagged level 2 event files are described in \citet{2025JATIS..11d4007C}. The day wise filtered event files were merged using the task \texttt{xspevtmerge}, and particle flare events were checked using \texttt{the xspfilterflares} task. We create energy dependent lightcurves using the task \texttt{xspl2lcgen}. \texttt{xspl2lcgen} also generates the background lightcurves.  The source and background spectra were produced using the task \texttt{xspl2specgen}.  This task also generates appropriate auxiliary response files. We used the response matrix file X01\_XPC \_rmf \_V3.0.fits which is available in PRADAN\footnote[2]{\href{https://pradan1.issdc.gov.in/x01/}{https://pradan1.issdc.gov.in/x01/}}.
\section{Data analysis}
\subsection{Lightcurves and HID}
We generated the background subtracted light curves in the energy bands $0.8-11$ keV, $4.5-7$ keV, $7-11$ keV, $7-10.5$ keV, and $1.5-10.5$ keV. To compare the Cyg X-2 HID with that of the previous \textit{BeppoSAX} observations \citep{2002A&A...386..535D}, we calculated  the hard colors using $7.0-10.5$ and $4.5-7$ keV energy ranges and intensity in the 1.5-10.5 keV band.  We also created the HID for  \textit{BeppoSAX} observations obtained  on 1996 July 23 (Obs1) and 1997 Oct 26-28 (Obs2) to compare it with\textit{XSPECT}. These datasets have been used by \citet{2002A&A...386..535D}. We used   the $7-11$ keV and $4.5-7$ keV energy bands to calculate the hard color, and the 0.8-11 keV band to define the intensity for the other five sources.  We noticed  excess  count rates  in the SCD4 light curve of 4U 1820-30 and 4U 1735-44 due to possible optical contamination near satellite eclipse ingress and egress. Since this SCD shares memory with other detectors in QUAD1, we did not consider this QUAD for spectral analysis, as well as for generating the HID and light curve for these two sources. 
\subsection{Spectral Analysis}
To investigate the changes in the X-ray spectral properties along the
HID, we break the HID into  4-8 segments based on the evolution of the
hard color or intensity. Cyg X-2 HID was divided into 8 segments. HB was
divided into 4 parts, HB1, HB2, HB3, and HB4. We also created a section
joining the HB and NB called the hard apex (HA). The NB was divided
into three segments (NB1-NB3). The HID of 4U 0614+091 was divided into
six segments (IS1-IS2 and BS1-BS4). HIDs of Ser X-1 and 4U 1820-30
were split into 5 segments (B1-B5). HIDs of GX 9+1 and 4U 1735-44
were broken into 4 segments (B1-B4). For each segment, we extracted
two  source spectra corresponding to the 3$^\circ$ $\times$ 3$^\circ$
and 2$^\circ$ $\times$  2$^\circ$ FoV detectors. The  \textit{HEASOFT}
task \texttt{ftgrouppha}  was used to group the spectra with the optimal
binning scheme \citep{2016A&A...587A.151K} such that each bin has a
minimum signal to noise ratio equal to 3. The background subtracted
spectra of 3$^\circ$ $\times$ 3$^\circ$ and 2$^\circ$ $\times$  2$^\circ$
FoVs were fitted simultaneously in XSPEC version 12.14.1. We included
a 1\% systematic error while fitting the X-ray spectra using the XSPEC
package. We used the gain fit command in XSPEC to apply gain correction
to the spectra of sources Cyg X-2, 4U 0614+091, 4U 1820-30, and 4U
1735-44. A drift was observed in the gain of QUAD1 detectors during the
May 2025 observations; hence, we used the \textit{task xspgainalign} to
apply detector wise gain correction  to the spectra of sources Ser X-1
and GX 9+1. We noticed that the spectra of Cyg X-2 are dominated by the
background at energies $>$ 11 keV, and for the other four atoll sources
(4U 1820-30, Ser X-2, GX 9+1, and 4U 1735-44), we considered spectra
up to 10 keV.  4U 0614+091 shows slightly higher residuals at low-count
rate states, therefore, we used the spectrum of this source up to 9.5 keV.

First, we fit the HB1 spectrum of Cyg X-2 with a combination of the
Comptonized emission model described by \textit{the compTT} component in XSPEC
\citep{1994ApJ...434..570T} and the emission from the MCD (\textit{diskbb}
in XSPEC).  This model was previously adopted to fit the \textit{BeppoSAX}
spectra of this source. We also included two Gaussian lines, one at $\sim$
1 keV and the other at $\sim$ 6.6 keV.  We note that the seed photon
temperature value ($kT_w$ = 1.63$\pm$0.16 keV) is very close to the
temperature of the corona/boundary-layer ($kT_e$ = 1.73$\pm$0.21 keV).
Hence, we tie the seed photon temperature with the inner disk temperature and
proceed with the fit. Similar spectral fit issues were observed for other
segments of the HID. We also note that in some segments, the $kT_W$ is lower than the $kT_{in}$, and
hence in the remaining segments, $kT_W$ and $kT_{in}$ are also tied. A
similar procedure was adopted for the remaining five sources to describe the
continuum spectra. We note that Gaussian emission and/or absorption lines are also required
to improve the fit. The best fit parameters for this model are shown in Table \ref{tab:tab-cospec-cygx2} (Cyg X-2),Table \ref{tab:tab-cospec-1820} (4U 1820-30) Table \ref{tab:tab-cospec-614} (4U 0614+091), Table \ref{tab:tab-cospec-Serx1} (Ser X-1), Table \ref{tab:tab-cospec-gx91} (GX 9+1) and Table \ref{tab:tab-cospec-1735} (4U 1735-44).

Then, we attempted to describe  the source spectra of six NS-LMXBs
using another approach, \textit{diskbb} emission convolved with
\textit{thcomp}. The XSPEC model \textit{thcomp} is a Comptonization
convolution model that can take any seed-photon spectrum and provide
results that closely match the Monte Carlo simulations of Comptonization
processes \citep{2020MNRAS.492.5234Z}. We could describe the spectra
of these sources using this combination, which requires one or two
Gaussian lines. An additional  BB component did  not improve the fit
(F-test chance probability $>$ 10\%). We noticed a residual at 0.9-1.0
keV for Cyg X-2 and, therefore, included a Gaussian line at $\sim$ 1
keV. Another residual was observed at $\sim$ 6.6 keV; hence, we included a
second Gaussian component. An iron line at $\sim$ 6.6 keV is required for
the other four sources, except for 4U 0614+091, which does not show any
evidence of an iron line at this energy. The inclusion of an absorption
feature at $\sim$ 1 keV in the continuum model of 4U 0614+091 and 4U
1820-30 improves the fit significantly.  We calculated the  equivalent
widths of both emission and absorption features and their significance.  We also attempted a
model \textit{thcomp} convolved with \textit{bbodyrad} , which resulted
in large blackbody normalization ($N_{BB}$ $>$ 8000), and hence we did
not continue with this model. We considered the continuum model \textit{Tbabs*thcomp*diskbb} plus  Gaussian components and instrument edges as the best fit model for the data of 6 LMXBs because the $\chi^2$-statistics is slightly better compared to the model that uses \textit{compTT} component to describe the Comptonized emission.

 The interstellar absorption is described by a multiplicative
 model, \textit{TBabs}, in XSPEC \citep{2000ApJ...542..914W}. The
 neutral hydrogen column density ($N_H$) towards the source Cyg X-2
 is 0.2 $\times$ 10$^{22}$ $cm^{-2}$ \citep{2002A&A...386..535D,
 2005A&A...444..187C}. Since we were not able to constrain low energy
 features and disk parameters simultaneously if $N_H$  was left free,
 it was therefore fixed at this value. We fixed the $N_H$ value for
 4U 1820-30 at 0.14 $\times$ 10$^{22}$ $cm^{-2}$, adopting the value
 derived from the HI4PI all-sky survey \citep{2016A&A...594A.116H}. We
 were able to constrain the $N_H$  for three segments (IS1, BS3, and BS4)
 of 4U 0614+091, and for the other three segments, we fixed the $N_H$
 to the average value.  For the other 3 sources, the $N_H$ was left free
 and could be constrained in all the segments. We also need  absorption
 edges at 1.71 keV and 1.48 keV to account for instrument features that
 have not been fully modeled in the response matrix. After fitting the
 spectra, we  calculated the unabsorbed model flux in $0.8-5.0$ keV
 ($F_{soft})$, $5-15.0$ keV ($F_{hard})$, and $0.8-15$ keV ($F_{tot})$
 keV energy bands using the XSPEC model \textit{cflux} in order to study
 the flux evolution.

To describe the narrow iron line, we also used the \textit{relxillNS} model in
combination with the \textit{thcomp*diskbb} model. We tie $kT_{bb}$ of the reflection
component to the electron temperature of the corona ($kT_e$), assuming that coronal photons are being reflected. We fix
the emissivity indices at 3 (default values), the reflection fraction at -1, and the inner and outer radius
of the accretion disk at 15 and 400 (default values), respectively. We fix the
inclination of different sources at literature values. We also fix the iron
abundance and electron number density of the accretion disk ($\log N$) at best fit values. The best fit value of $\log N$ is found to be 15. The spin parameter is fixed at 0.3. We find that the $R_{in}$ of Cyg X-2 and 4U 1820-30 pegs
at 100 $R_{ISCO}$. Therefore,  we fix the $R_{in}$ for Cyg X-2 at 15 $R_{ISCO}$ (average accretion disk radius obtained from \textit{the diskbb} model). $R_{in}$ for 4U 1820-30 is fixed at 20 $R_{ISCO}$. For the sources GX 9+1, Ser X-1 and 4U 1735-44,
we could constrain the $R_{in}$, but the reduced $\chi^2$  was higher
compared to the \textit{thcomp*diskbb+gauss} model. This suggests that the XSPECT energy band used here (0.8-10 keV) does not allow us to model the iron line observed in the source spectra with a fully relativistic reflection model. The best fit parameters of \textit{relxillNS} model are shown in Table \ref{tab:tab-relspec-cygx2} (Cyg X-2) and Table \ref{tab:tab-relspec-all} (for rest of the sources).

\subsection{Timing Analysis}
We created light curves with a 2 ms bin size for each segment of the HID in the full energy band (0.8 - 15 keV). The lightcurves are divided into 16384 bins, providing an interval size of 32.76 s. For these intervals, power density spectra (PDS) are generated. The PDS covers a frequency range of 0.03 Hz to 250 Hz. A geometric frequency re-binning with a factor of 1.3 is applied to the PDS.  We also subtract  the Poisson noise from the PDS.  PDS are normalized according to the squared fractional rms amplitude in units of $(rms/mean)^2/Hz$ \citep{2002ApJ...572..392B}. An analysis of  PDS for these NS-LMXBs revealed no statistically significant narrow QPO like features. 

\section{Results}
\subsection{Lightcurve and HID}
Light curves and HID of all six LMXBs are shown in Figures \ref{fig:light} and \ref{fig:hid}, respectively. Cyg X-2
exhibited significant variations in intensity and hard colors, tracing a pronounced HB and NB in the HID. The \textit{BeppoSAX} HID of Cyg X-2  is shown in Figure \ref{fig:hidbeppo}.  4U 1820-30 and Ser X-1  showed
variations in count rates, however, the hard-color remained almost constant during this period. 4U 0614+091 showed pronounced count rate variations on a timescale of 10 days, and the hard color values also varied with intensity. The source exhibited bimodal behavior in HID, where hard color values for the first two segments, IS1 and IS2, are higher compared to the other segments. The sources GX 9+1 and 4U 1735-44 showed a slight increase in the hard color with an increase in the count rate, similar to what is seen in the banana state. 
\subsection{Spectral nature}
\begin{figure*}
    \centering
    \includegraphics[width=0.7\textwidth]{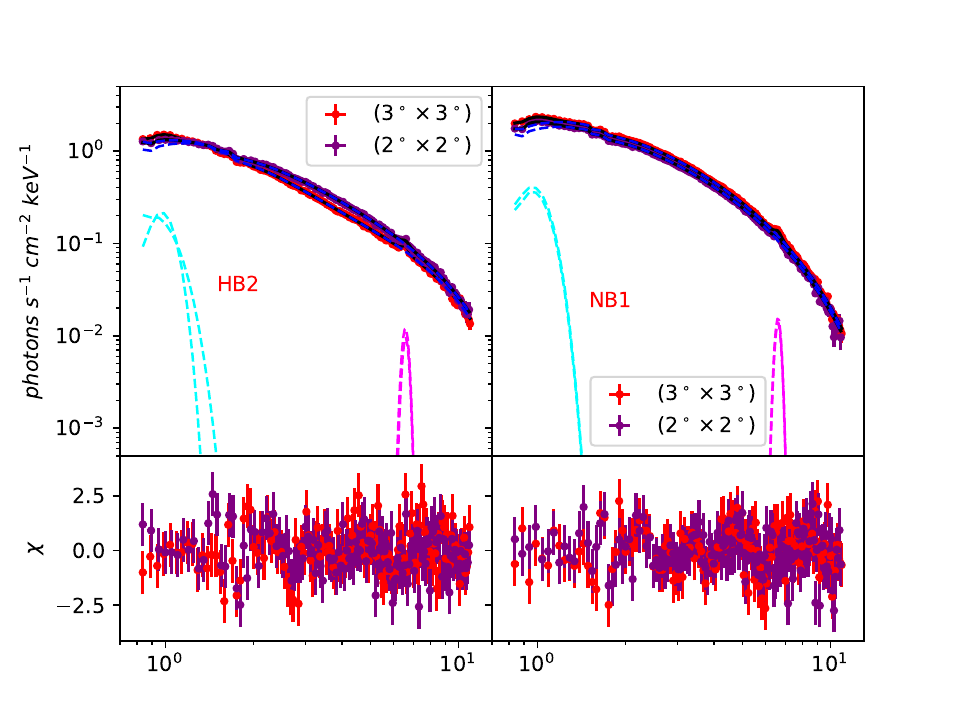}
    \caption{The unfolded spectrum of Cyg X-2 using model tbabs*edge*edge*cons*(thcomp*diskbb+gauss+gauss) (top-panel) and residual (bottom-panel). Individual model components are also shown.}
    \label{fig:spec_uf_cygx2}
    \end{figure*}

\begin{figure*}
    \centering
    \includegraphics[width=0.48\textwidth]{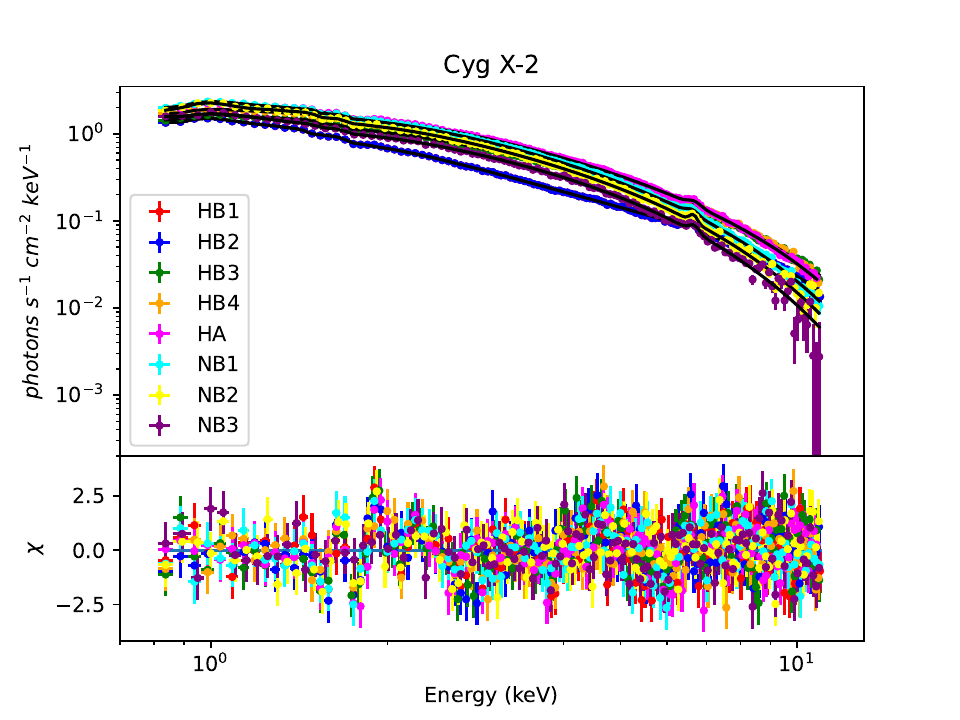}
    \includegraphics[width=0.48\textwidth]{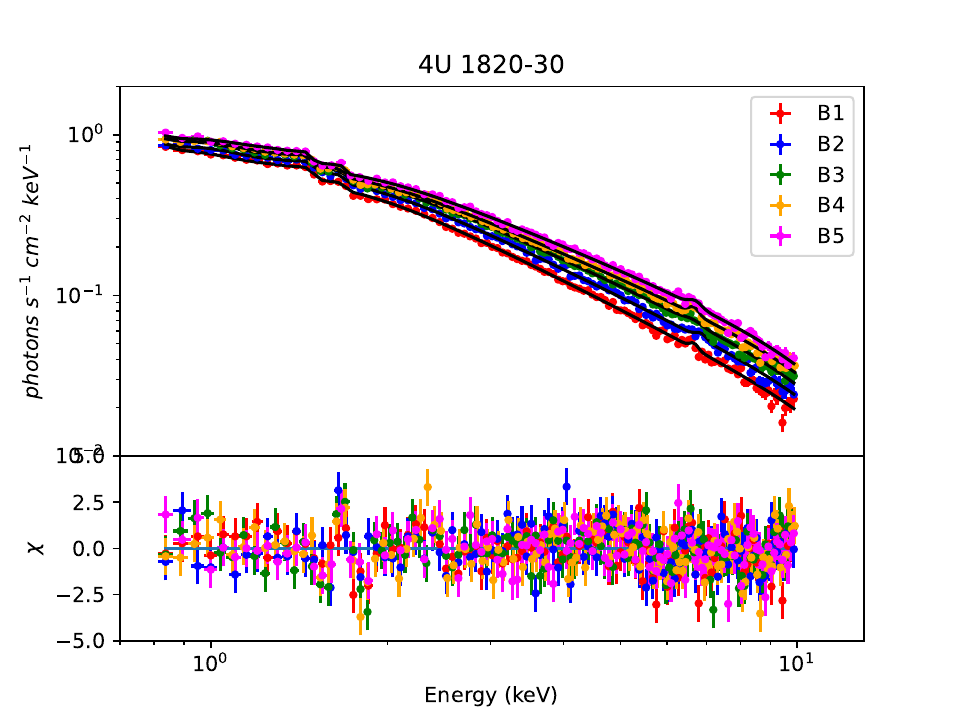}
    \includegraphics[width=0.48\textwidth]{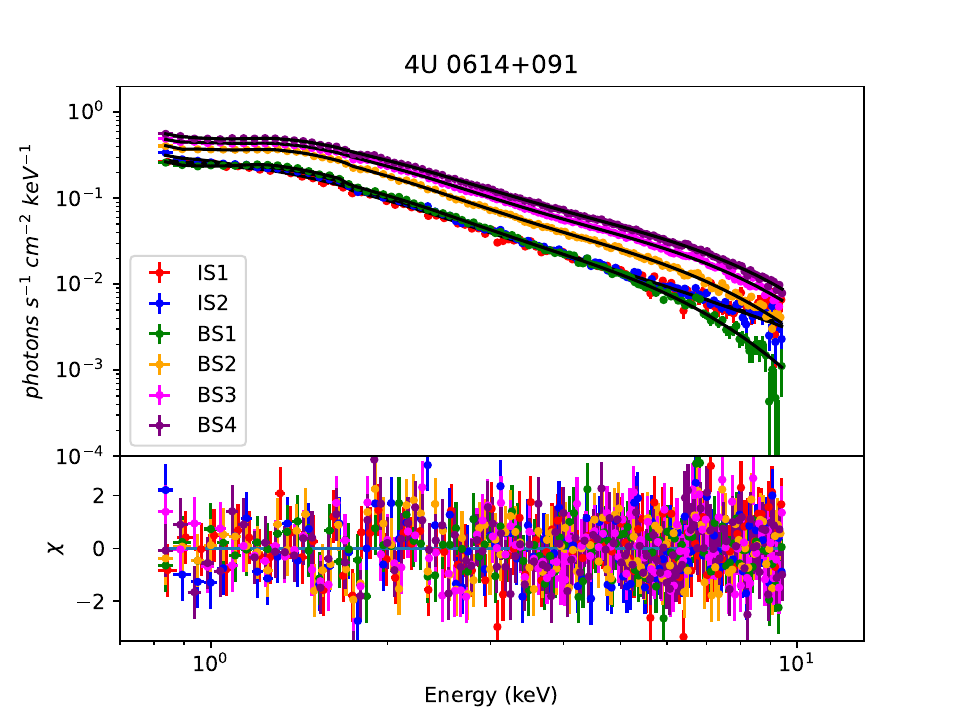}
    \includegraphics[width=0.48\textwidth]{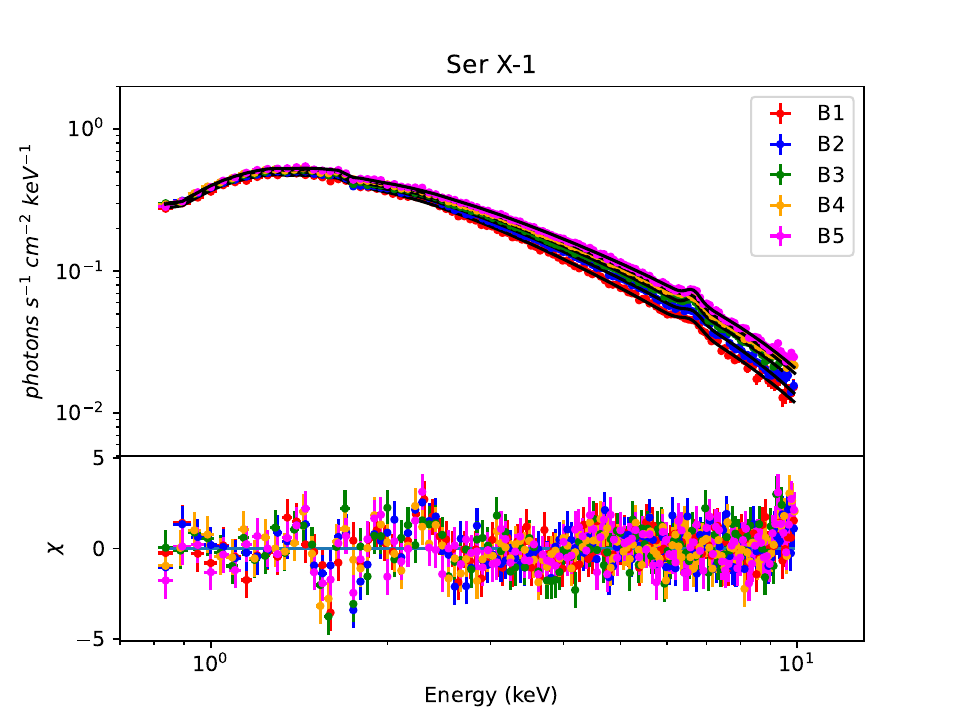}
    \includegraphics[width=0.48\textwidth]{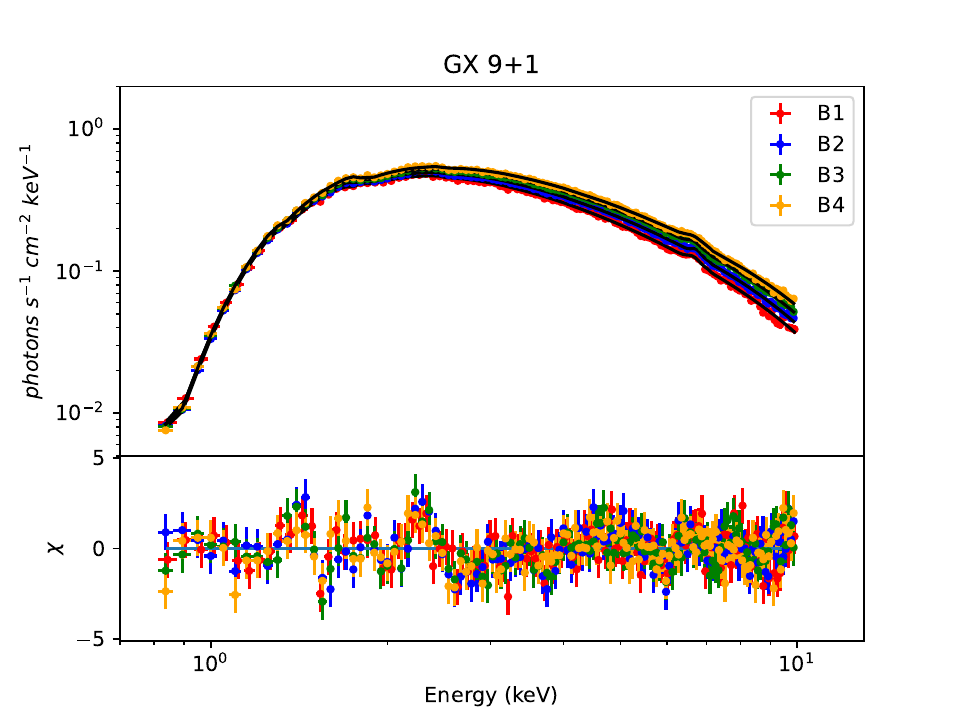}
    \includegraphics[width=0.48\textwidth]{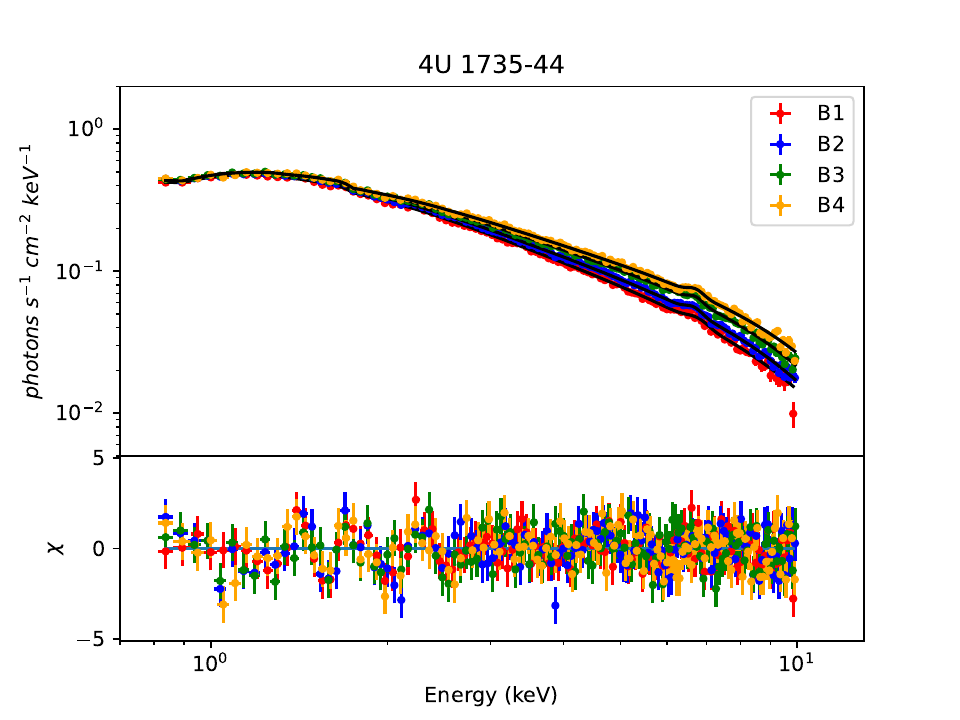}
    \caption{The figure shows the unfolded X-ray spectra (top-panel of each figure) of NS-LMXBs, Cyg X-2, 4U 1820-30, 4U0614+091, Ser X-1, GX 9+1 and 4U 1735-44 and the residuals in units of sigma (bottom-panel of each figure).}
    \label{fig:spec-evol-lmxb}
\end{figure*}

\begin{figure*}
    \centering
    \includegraphics[width=0.48\textwidth]{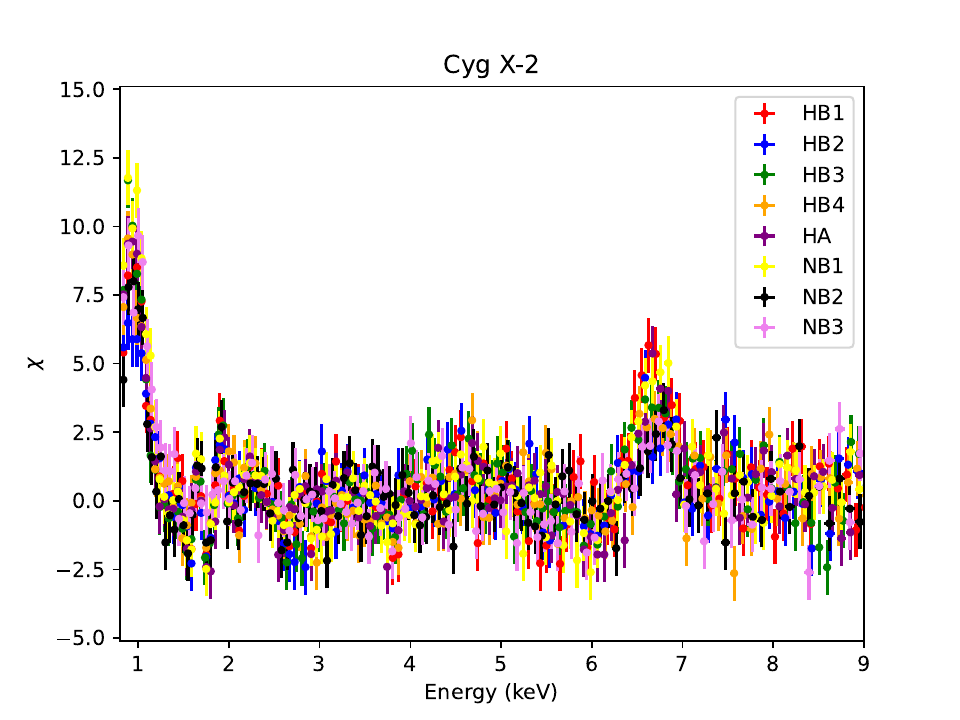}
    \includegraphics[width=0.48\textwidth]{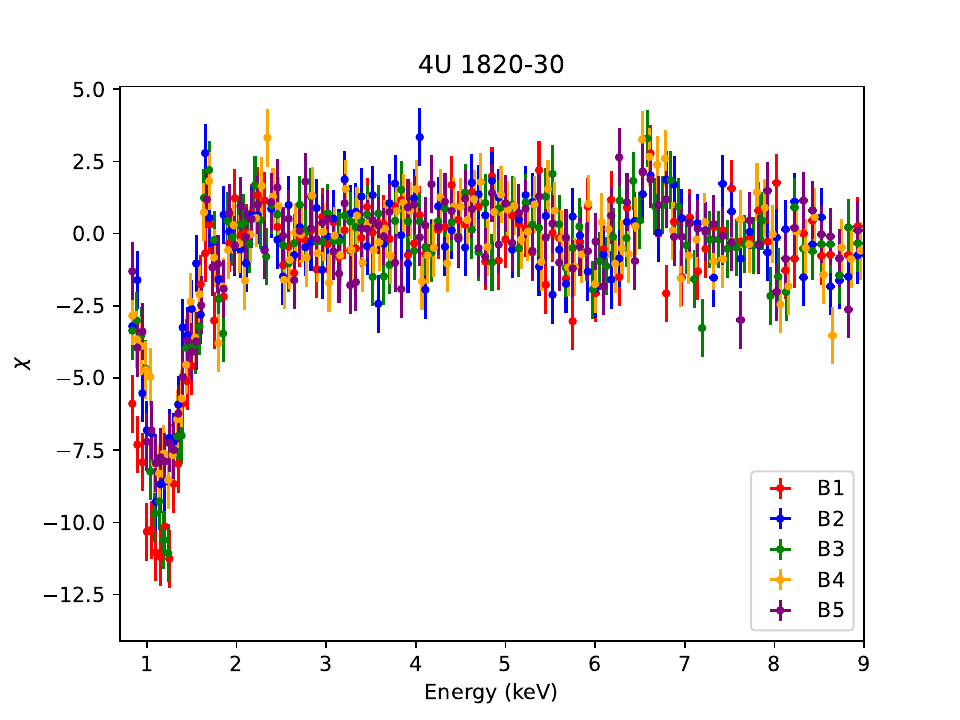}
    \includegraphics[width=0.48\textwidth]{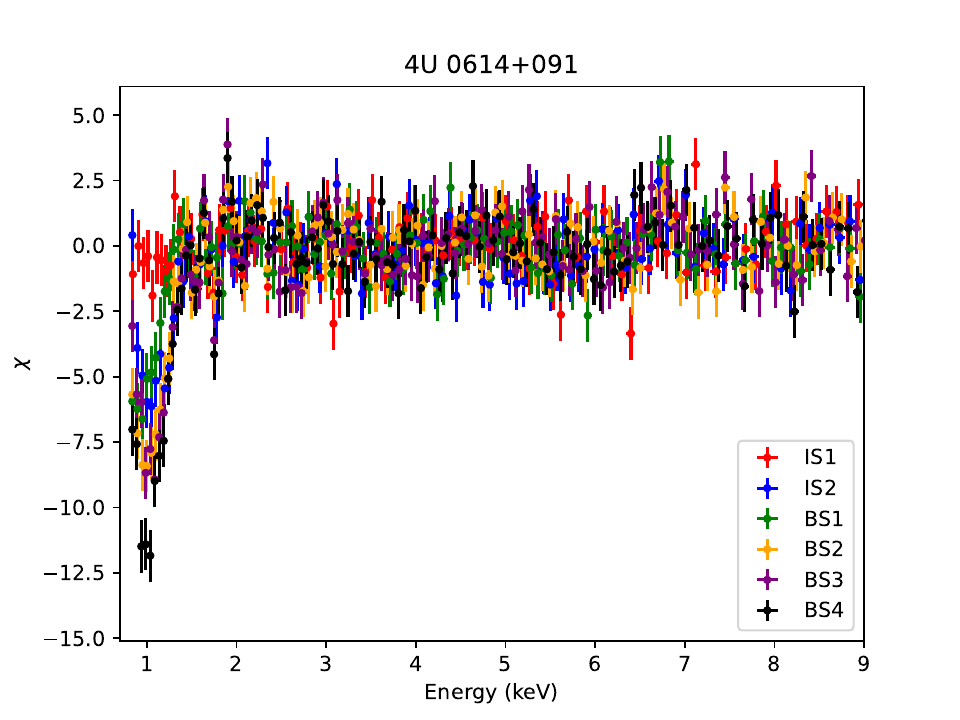}
    \includegraphics[width=0.48\textwidth]{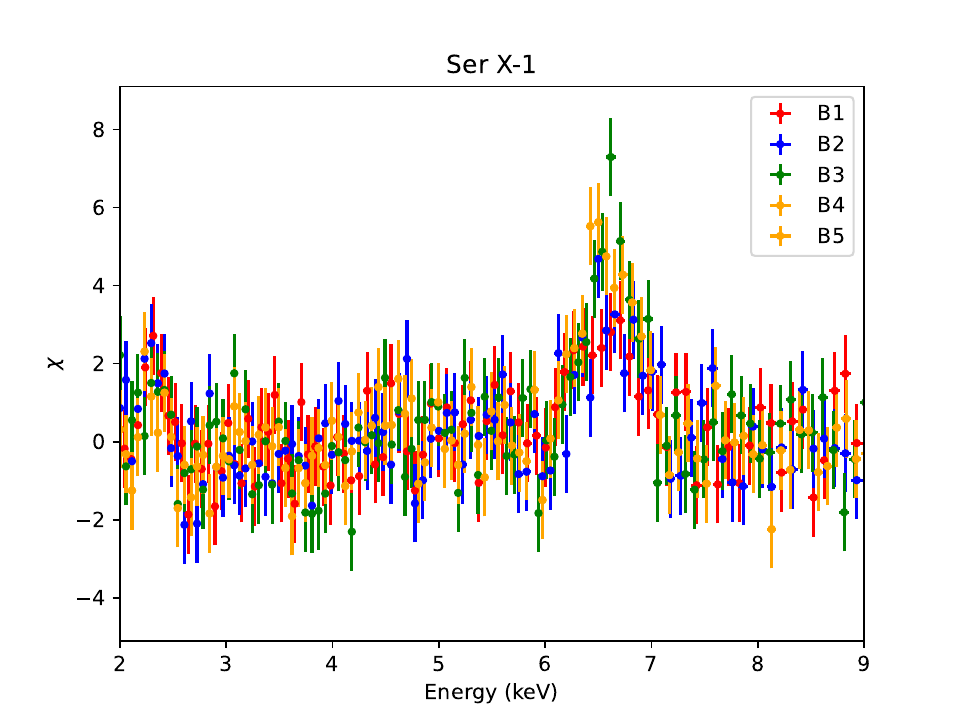}
    \includegraphics[width=0.48\textwidth]{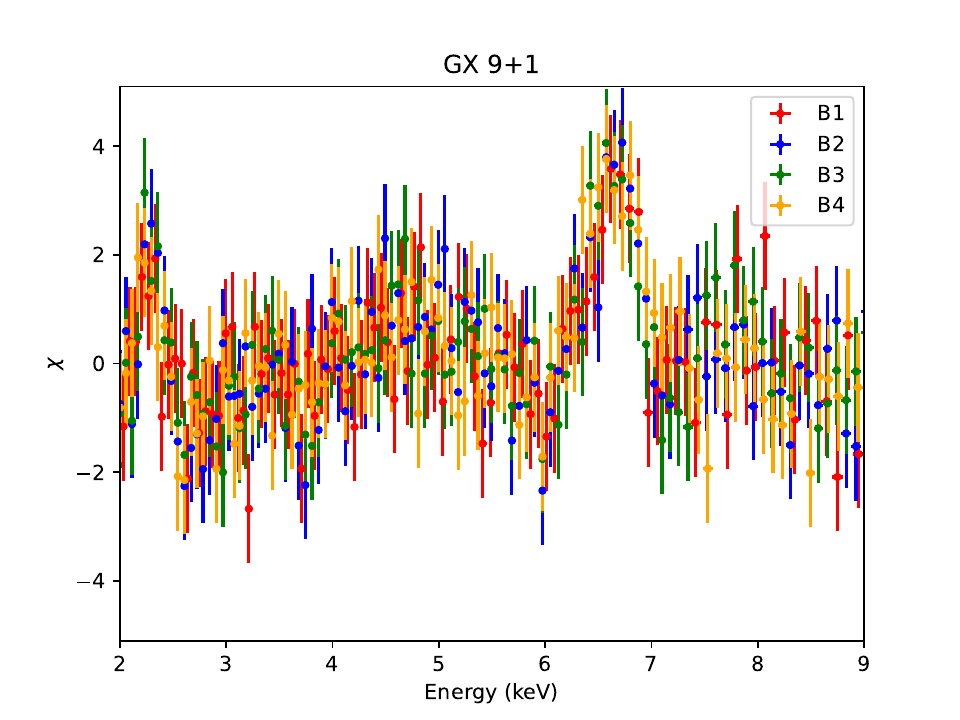}
    \includegraphics[width=0.48\textwidth]{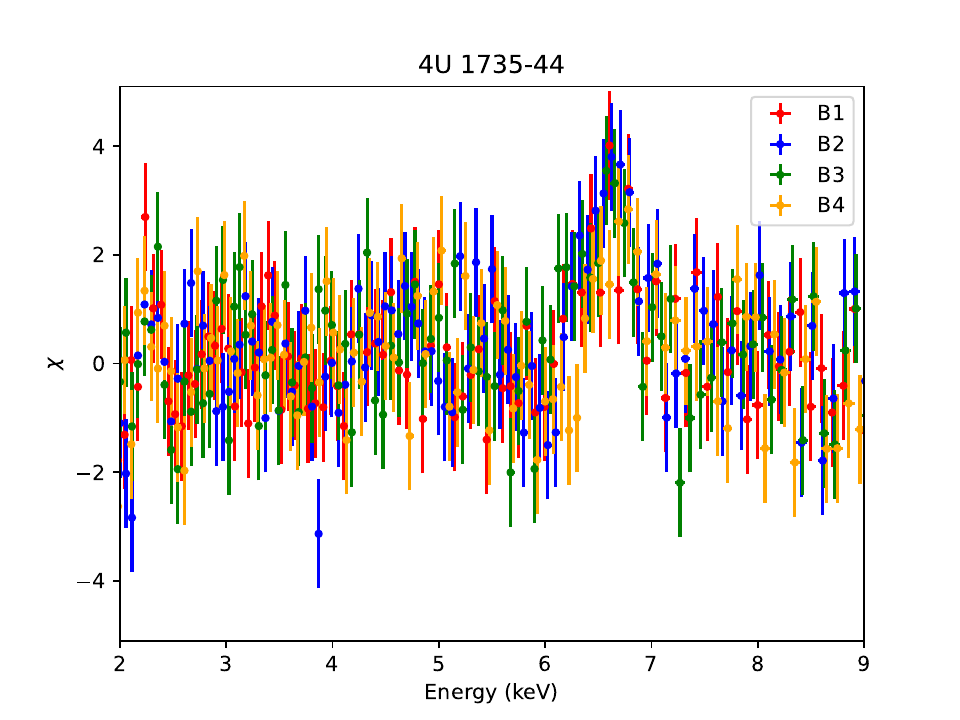}
    \caption{The figure shows the residuals after removing the Gaussian components for Cyg X-2, 4U 1820-30, 4U0614+091, Ser X-1, GX 9+1 and 4U 1735-44.  The residuals are in units of sigma.}
    \label{fig:res-evol-lmxb}
\end{figure*}

\begin{figure*}[htb!]
         \includegraphics[width=0.40\textwidth,height=0.42\textwidth]{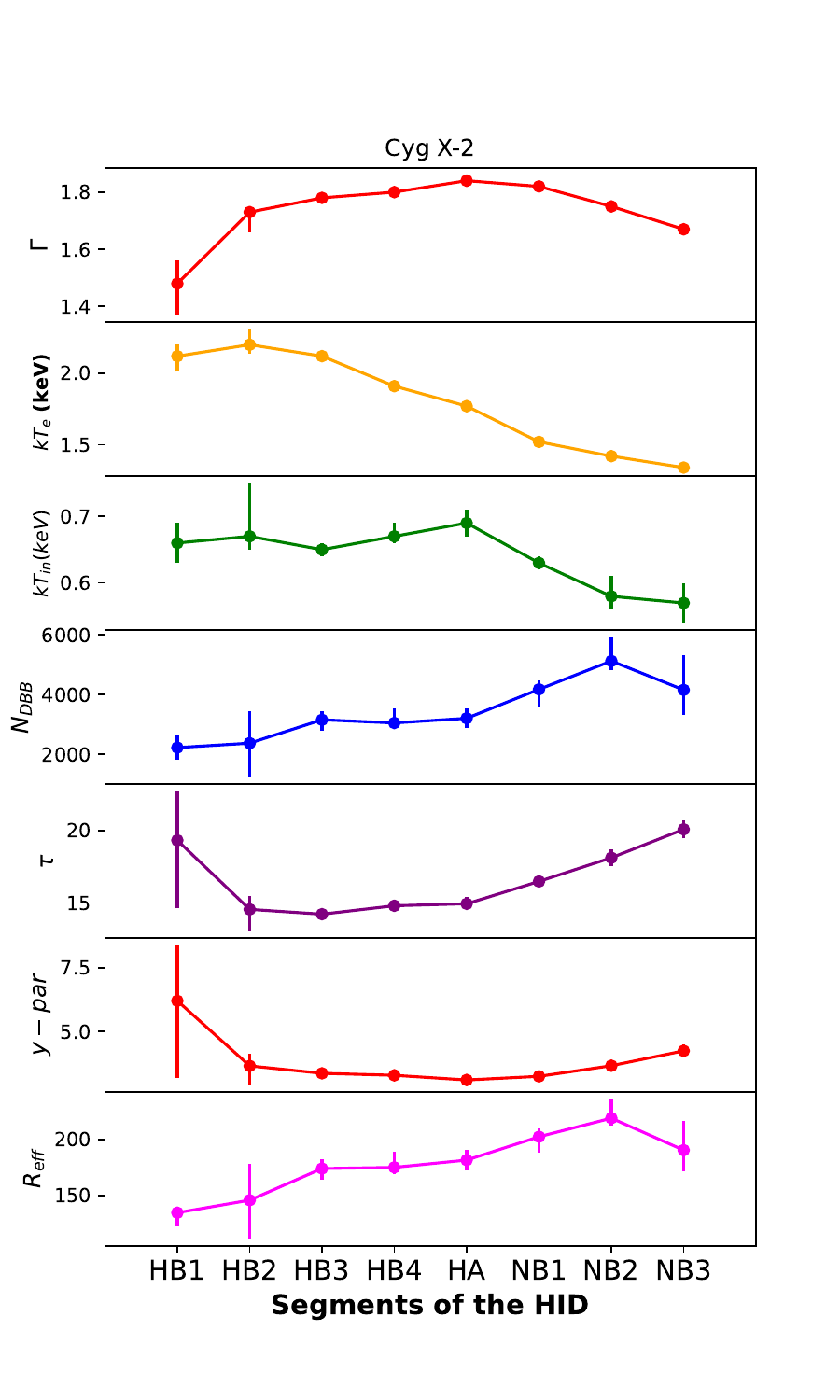}
         \includegraphics[width=0.40\textwidth,height=0.42\textwidth]{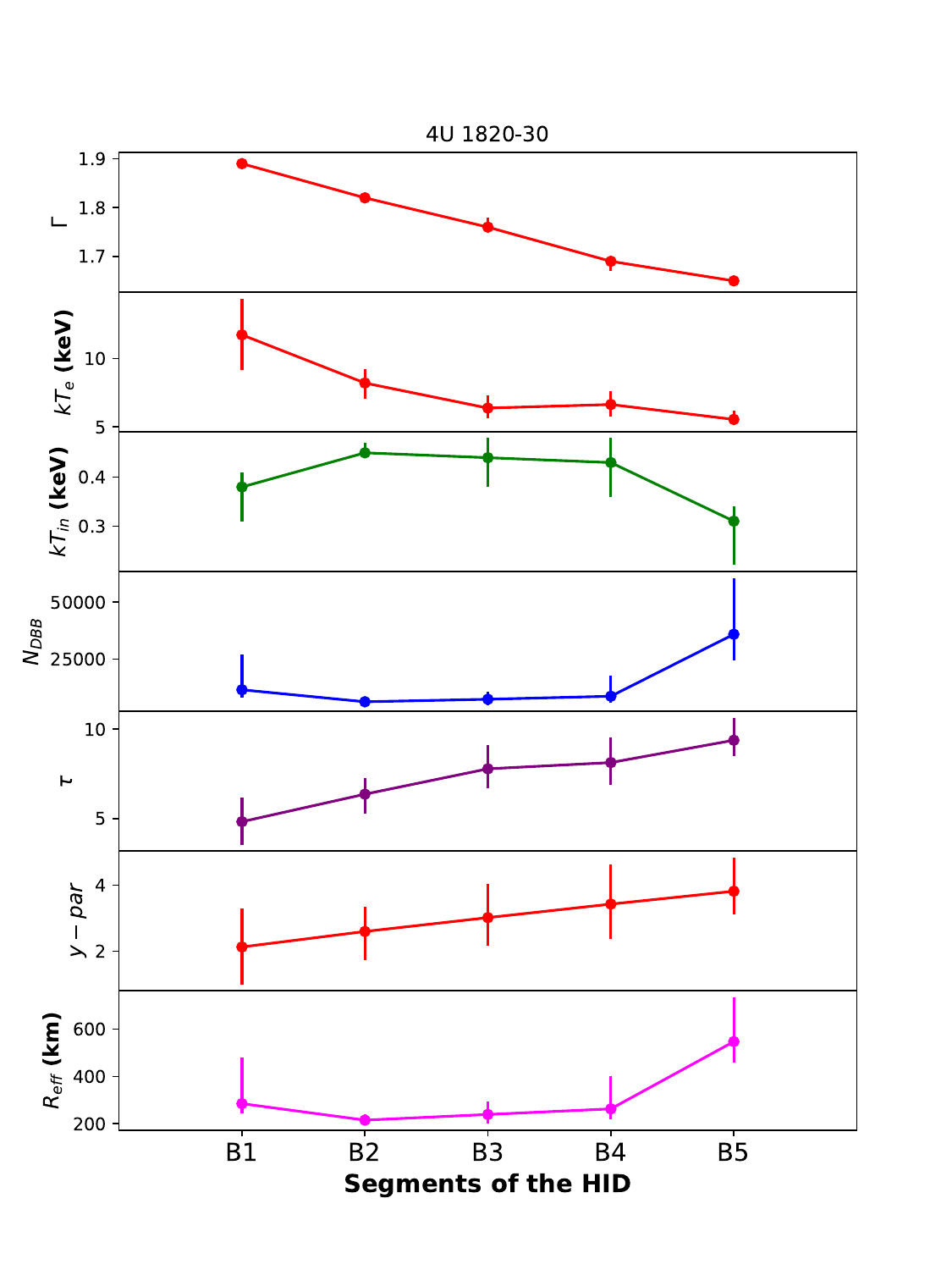}
         \includegraphics[width=0.40\textwidth,height=0.42\textwidth]{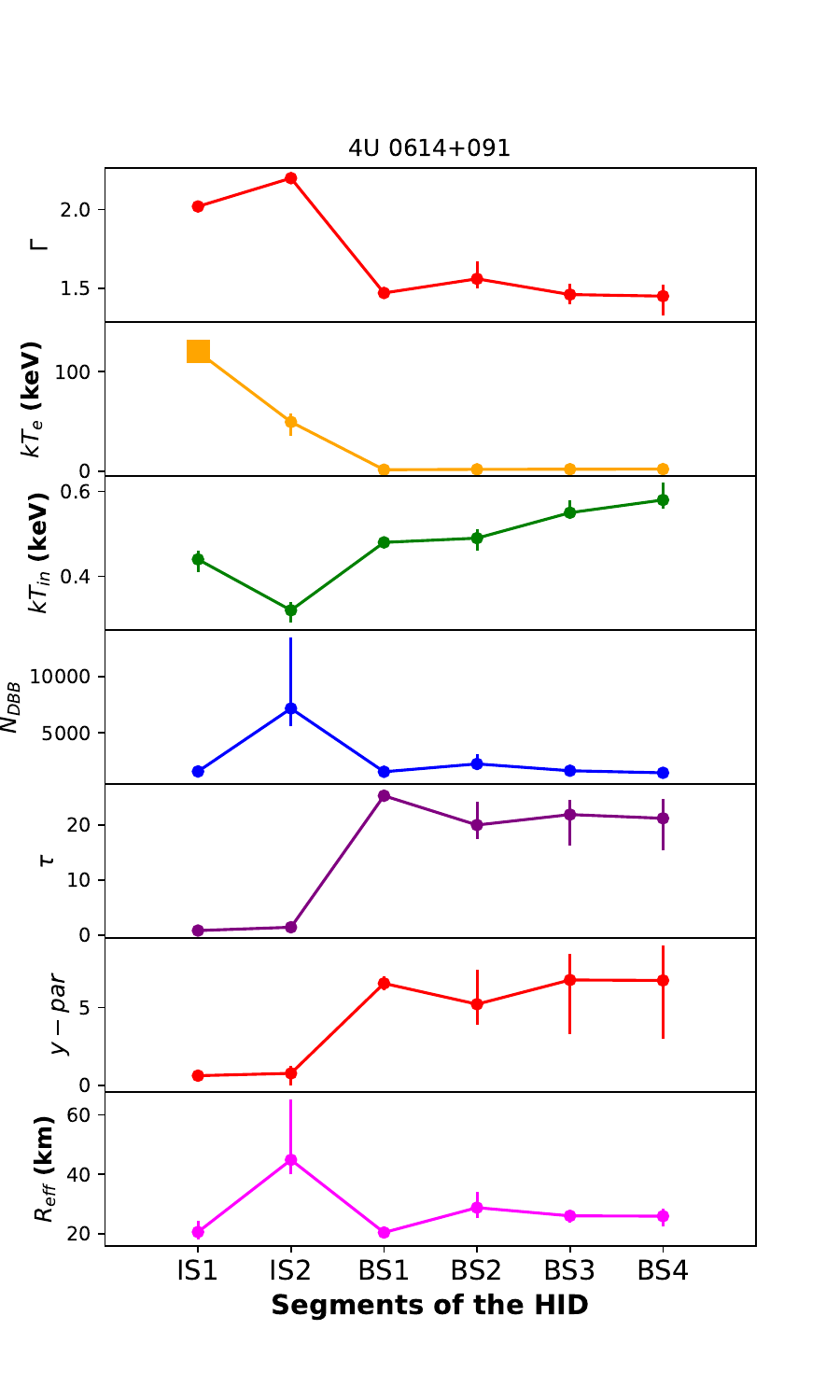}
         \includegraphics[width=0.40\textwidth,height=0.42\textwidth]{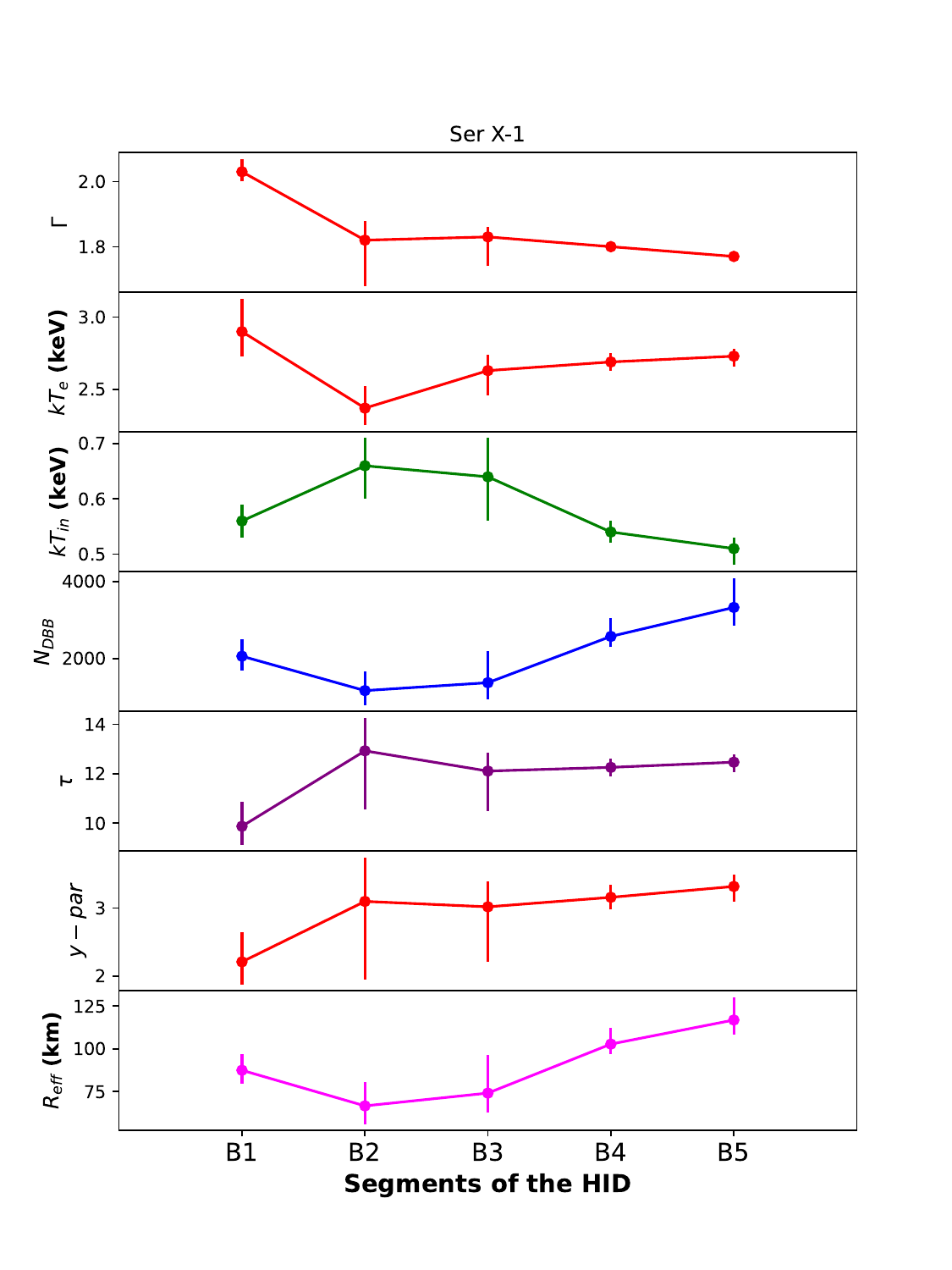}
         \includegraphics[width=0.40\textwidth,height=0.42\textwidth]{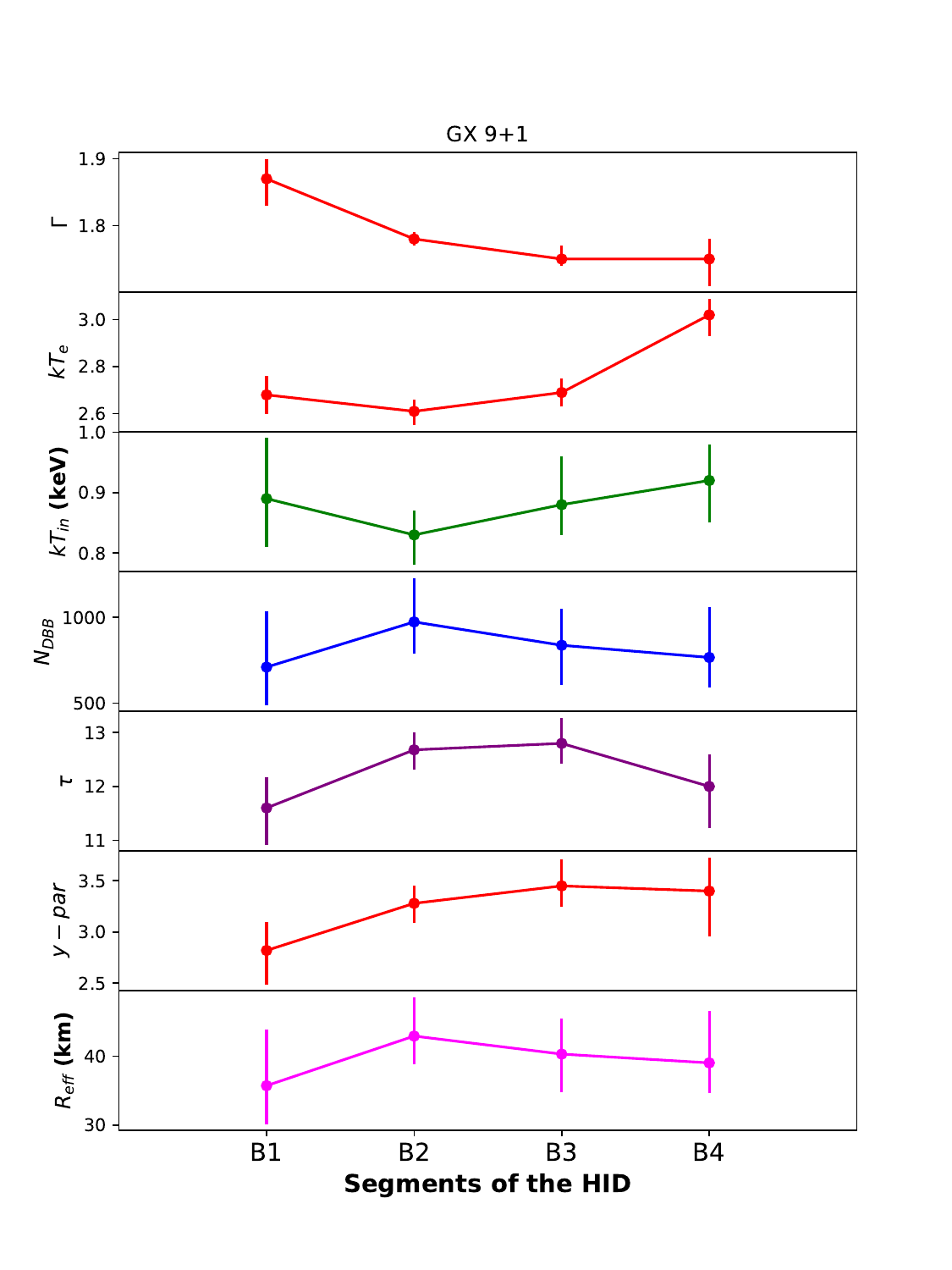}
         \hfill
         \includegraphics[width=0.40\textwidth,height=0.42\textwidth]{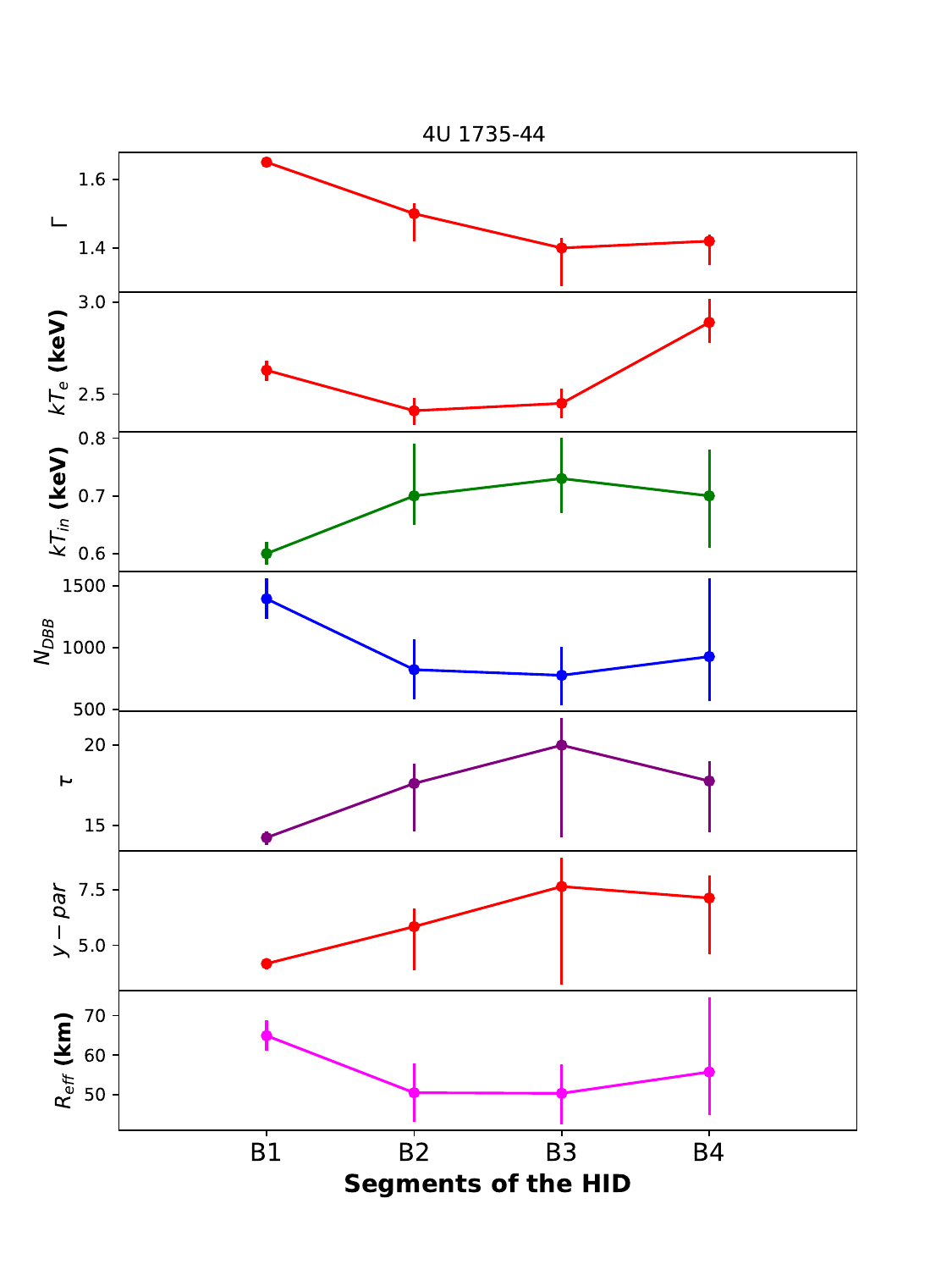}
         \caption{The evolution of spectral parameters along the HID. $kT_e$ at  IS1 segment is fixed at 120 keV for 4U 0614+091 and shown with square symbol.}
      \label{fig:spec_evol_para}
    \end{figure*}

The continuum X-ray spectra of all six LMXBs are well described by a \textit{diskbb} emission convolved with \textit{thcomp} model. We perform detailed spectral evolution studies of these sources  along the HID. The best fit spectral parameters are shown in Table \ref{tab:tab-spec-cygx2} (Cyg X-2), Table \ref{tab:tab-spec-1820} (4U 1820-30), Table \ref{tab:tab-spec-614} (4U 0614+091), Table \ref{tab:tab-serx1} (Ser X-1), Table \ref{tab:tab-spec-gx9} (GX 9+1), and Table \ref{tab:tab-spec-1735} (4U 1735-44), respectively. We have plotted the unfolded spectra of Cyg X-2, showing model components along with residuals in Figure \ref{fig:spec_uf_cygx2}. A comparison between the unfolded X-ray spectra (3$^\circ \times 3^\circ$ detectors)  for different sections of these sources is shown in Figure \ref{fig:spec-evol-lmxb}. To show the significance of absorption and emission lines, we have plotted the residuals after removing these Gaussian components (see Figure \ref{fig:res-evol-lmxb}).  The evolution of best-fit and derived spectral parameters is depicted in Figure \ref{fig:spec_evol_para}. The evolution of flux in the energy band $0.8-15$ keV ($F_{tot}$), flux in the energy band $0.8-5$ keV ($F_{soft})$, flux in the energy band $5.0-15$ keV ($F_{hard}$), and $F_{hard}$/$F_{tot}$ is presented in Figure \ref{flux-evol}. The thermal Comptonization model used here has three spectral parameters: power-law index $\Gamma$, temperature of the corona $kT_e$, and covering fraction. In this model, optical depth ($\tau$)  is not a free parameter. The parameters $\tau$, $kT_e$, and photon index $\Gamma$ are related by the equation,

\begin{equation} 
\Gamma = \left[\frac{9}{4}+\frac{1}{kT_e/m_e c^2(1+\tau/3)}\right]^{1/2}-\frac{1}{2}
\end{equation}
We estimated the optical depth by inverting this equation. $\tau$ depends on $kT_e$ and $\Gamma$, and the errors on $\tau$ are obtained by propagating the errors on $kT_e$ and $\Gamma$.   
The Compton y-parameter gives the degree of Comptonization and is defined by the relation
\begin{equation}
    y=\frac{4kT_e}{m_e c^2} \tau^2,
\end{equation}
The errors on $y$ are obtained by propagating the errors on $kT_e$ and $\tau$.
   In the \textit{diskbb} model, the radius of the inner accretion disk is related to the normalization ($N_{DBB}$) of the disk component by the formula,

\begin{equation}
	R_{DBB} (km) = \left(\sqrt{\frac{N_{DBB}}{\cos\theta}}\right)\left(\frac{D}{10 kpc}\right)
\end{equation}
Where D is the distance to the source and $\theta$ is the system inclination. 

The \textit{diskbb} model assumes a blackbody shape for the local blackbody spectrum. \citet{1995ApJ...445..780S} suggested that the local spectrum can be modified by scattering processes, and to account for this effect, a spectral hardening factor  $f$ was introduced. The effective (or actual) inner disk radius $R_{eff}$ is related to the model disk radius ($R_{in}$) with the relation $R_{eff} = f^2 R_{DBB}$. The errors on $R_{eff}$ are estimated by propagating the errors on the disk normalization.  The spectral hardening factor depends on several parameters and is given by \citep{2019ApJ...874...23D}

\begin{equation}
	\begin{split}
	f=1.48+0.33(\log \dot{M_E}+1) + 0.07(\log\alpha +1) \\
	+0.02(\log(M/M_\odot)-1)
	\end{split}
\end{equation}

where $\dot{M_E}$ represents the mass accretion rate in units of the Eddington mass accretion rate, the viscosity parameter is represented by $\alpha$, and M is the mass of the neutron star. Here, we have used $\alpha=0.1$.  We converted the observed flux in the $0.8 - 15$ keV band to the accretion rate onto a unit area of the neutron star surface using the relation \citep{2008ApJS..179..360G}.
\begin{equation}
	\dot{m} = 6.7 \times 10^3  F_{tot} \left(\frac{D}{10 kpc}\right)^2 ) \left(\frac{M}{1.4 M_\odot}\right)^{-1} \left(\frac{1+z}{1.31} \right) ~g~cm^{-2} ~s^{-1}
\end{equation}
where D is the distance to the source, and M is the mass of the neutron star.

\subsubsection{Cyg X-2}
The photon index $\Gamma$ increases from $\sim$ 1.5 to 1.8 as the source evolves from HB1 to NB1, suggesting a softening of the source spectra (see Table \ref{tab:tab-spec-cygx2}). As it further moves down the NB, $\Gamma$ slightly decreases. Moreover, $kT_e$ remains almost constant ($\sim$ 2.1-2.2 keV) from HB1 to HB3. As the source further moves from segment HB4 to NB3, $kT_e$ is found to decrease systematically. In HB1, the optical depth $\tau$ is $\sim$ 19, and from HB2 to HA, it remains around 14. As the source moves down the NB from HA, the optical depth increases from $\sim$ 14 to $\sim$ 20. The Compton y-parameter is highest in HB1 ($\sim$ 6.2).  In other segments of the HID, the y-parameter lies between 3 and 4. We note that the inner disk temperature $kT_{in}$ does not show significant variation along the HB. $kT_{in} $ is found to decrease along the NB. We used a distance of 7.2 kpc and an inclination of 62$^\circ$ to calculate the inner accretion disk radius. The effective inner disk radius $R_{eff}$ increases from $\sim$ 130 to $\sim$ 220 km as the source evolves from HB1 to NB2. The X-ray flux in the energy band 0.8-15 keV increases from 1.35 $\times$ 10$^{-8}$ ergs/s/cm$^2$ to 2.69 $\times$ 10$^{-8}$ ergs/s/cm$^{2}$, as the source travels from HB1 to HA, which is expected from the shape of the HID. Then, as the source moves from HA to NB3, the flux decreases. The fractional contribution of hard flux to the total flux remains constant in the  HB and then decreases as the source moves from the segment HA to NB3. 
\subsubsection{4U 1820-30}
\begin{figure*}
       \includegraphics[width=0.42\textwidth,height=0.42\textwidth]{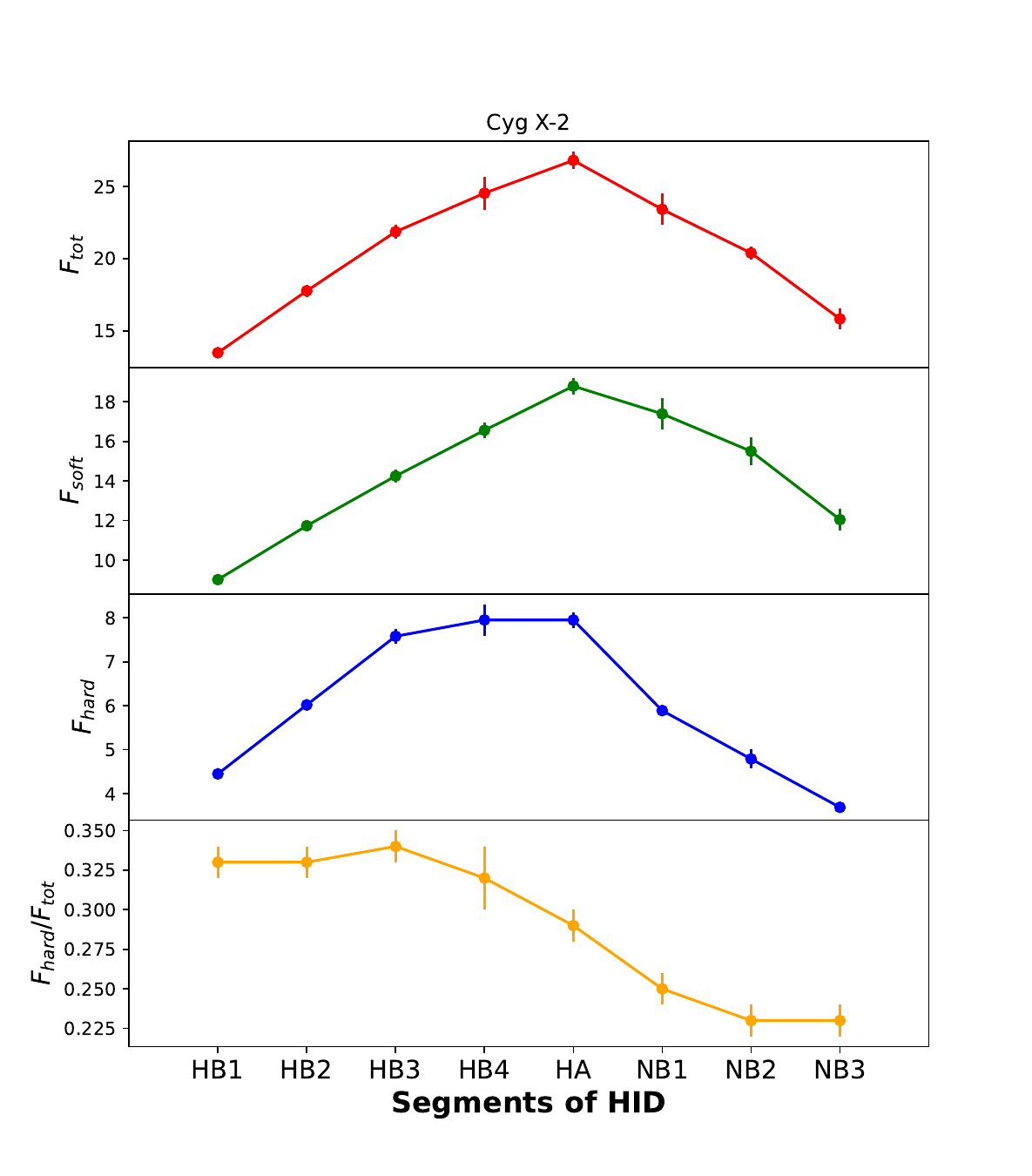}
         \includegraphics[width=0.42\textwidth, height=0.42\textwidth]{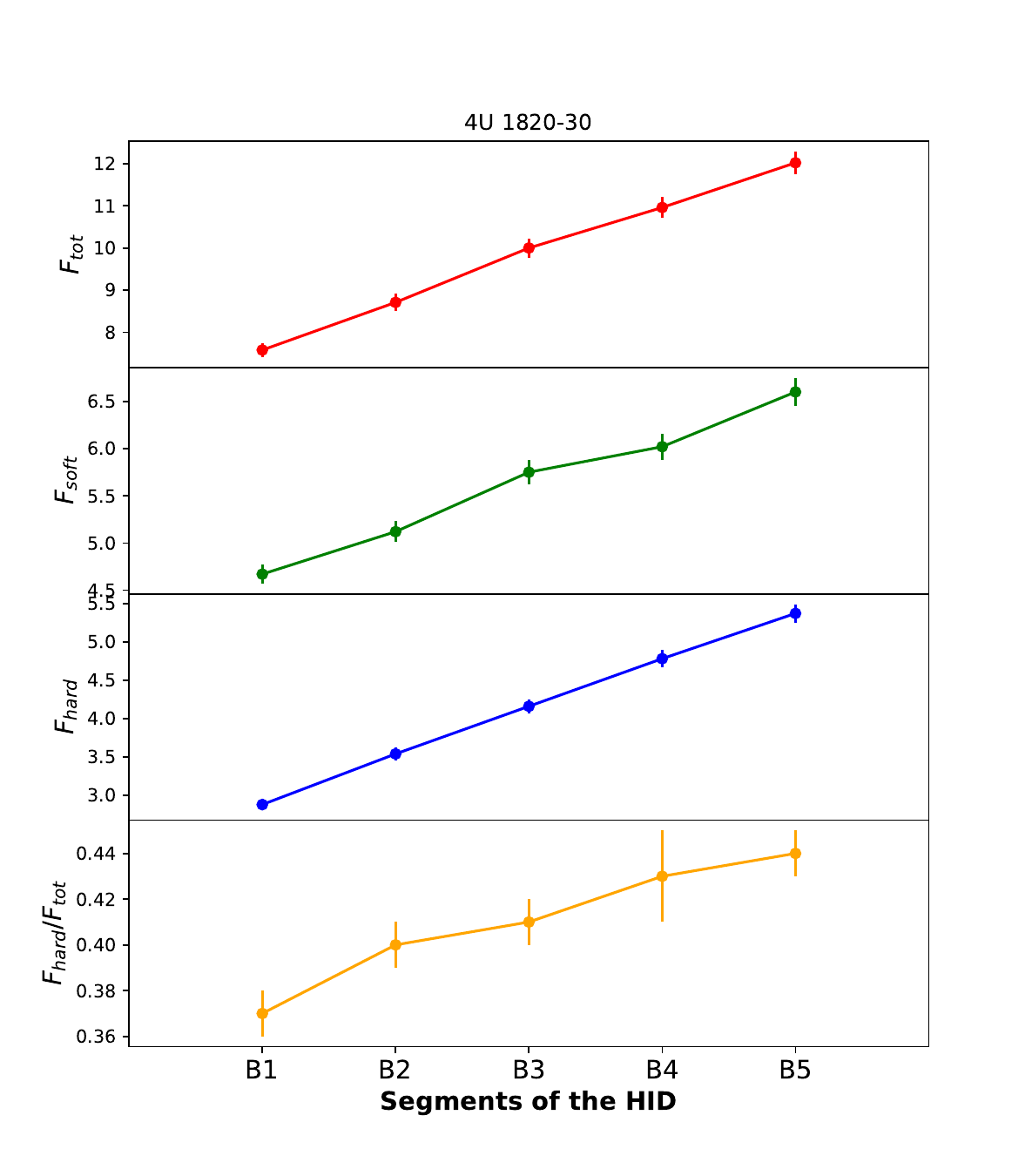}
         \includegraphics[width=0.42\textwidth, height=0.42\textwidth]{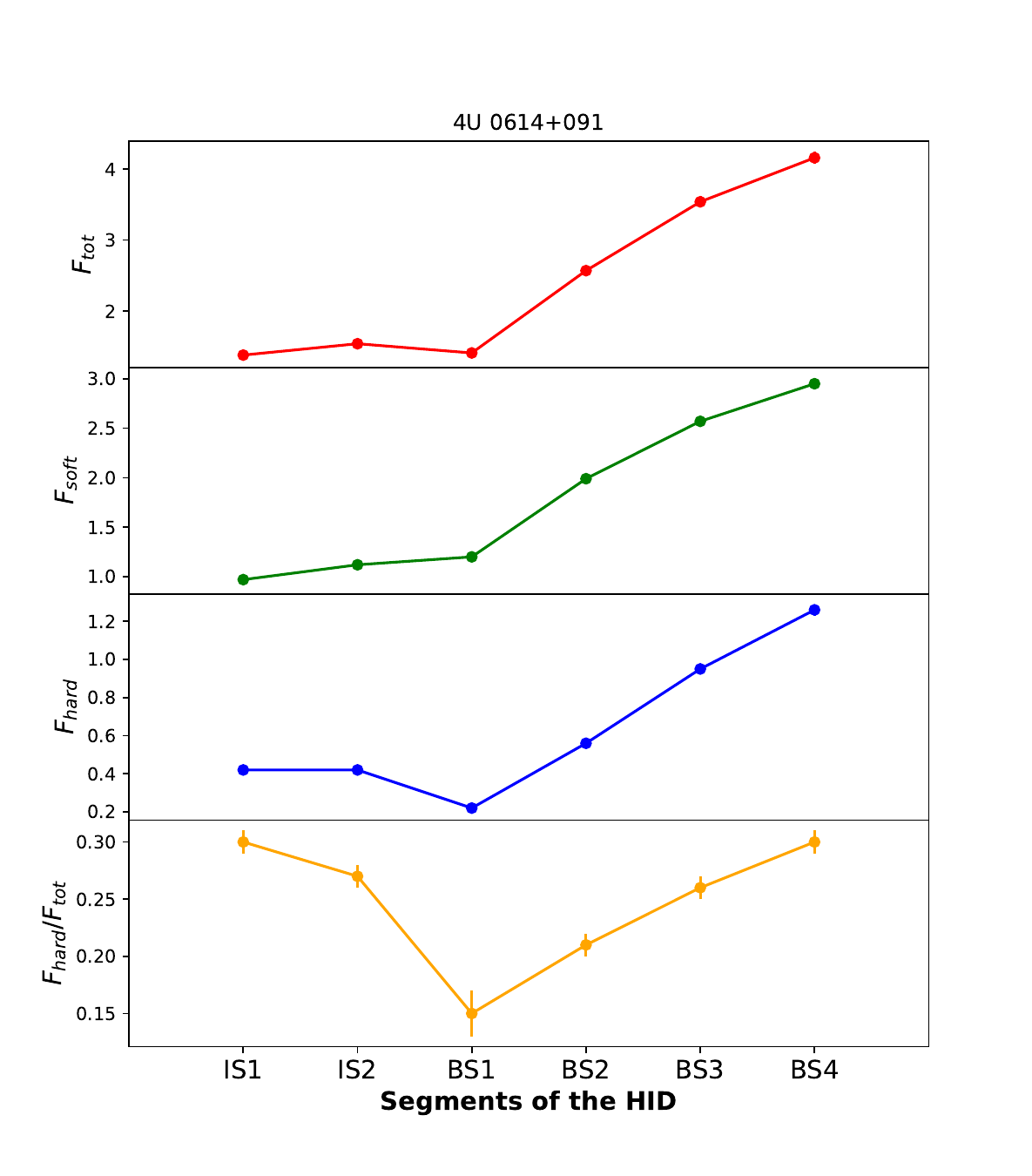}
         \includegraphics[width=0.42\textwidth, height=0.42\textwidth]{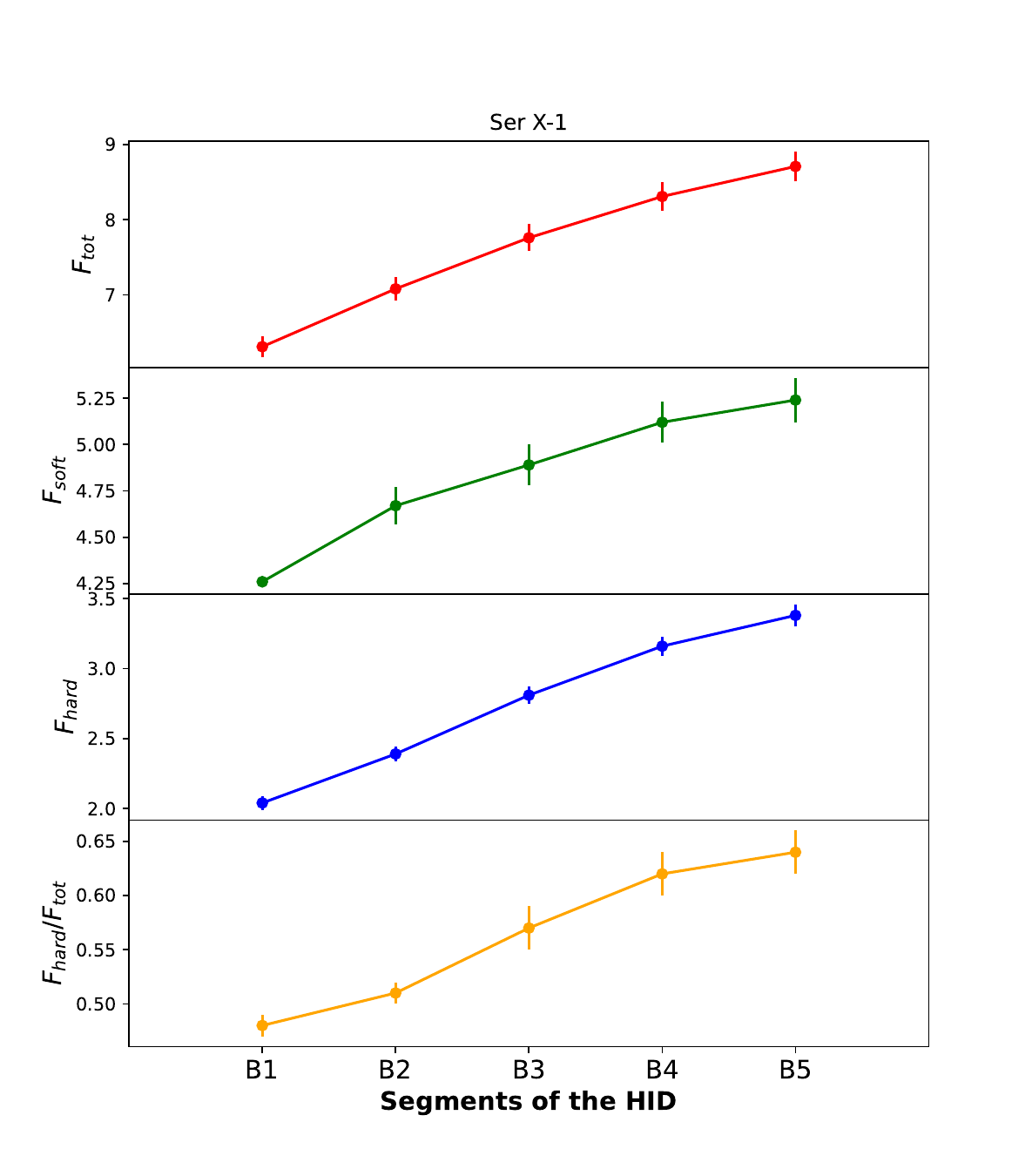}
         \includegraphics[width=0.42\textwidth, height=0.42\textwidth]{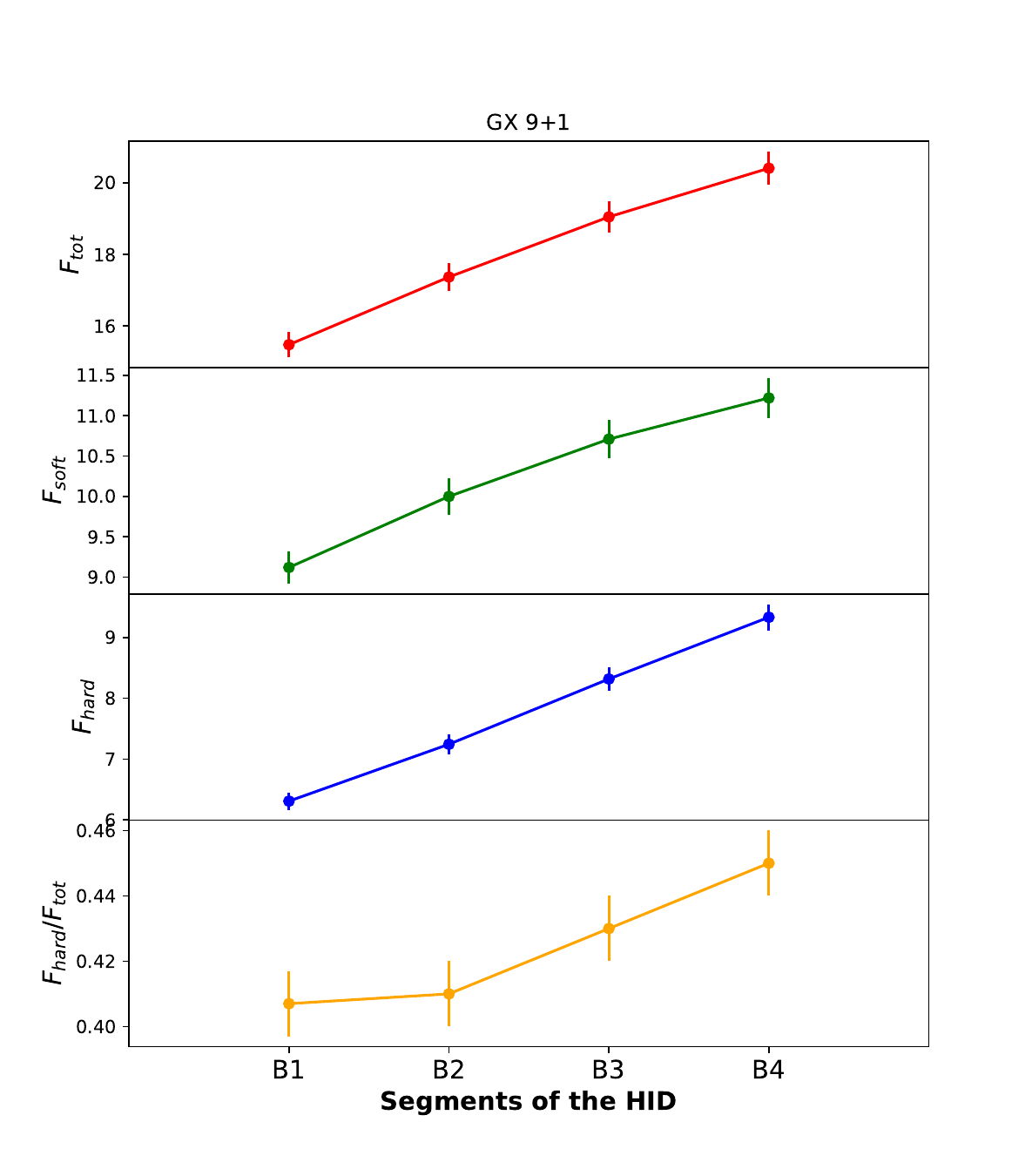}
         \hfill
         \includegraphics[width=0.42\textwidth, height=0.42\textwidth]{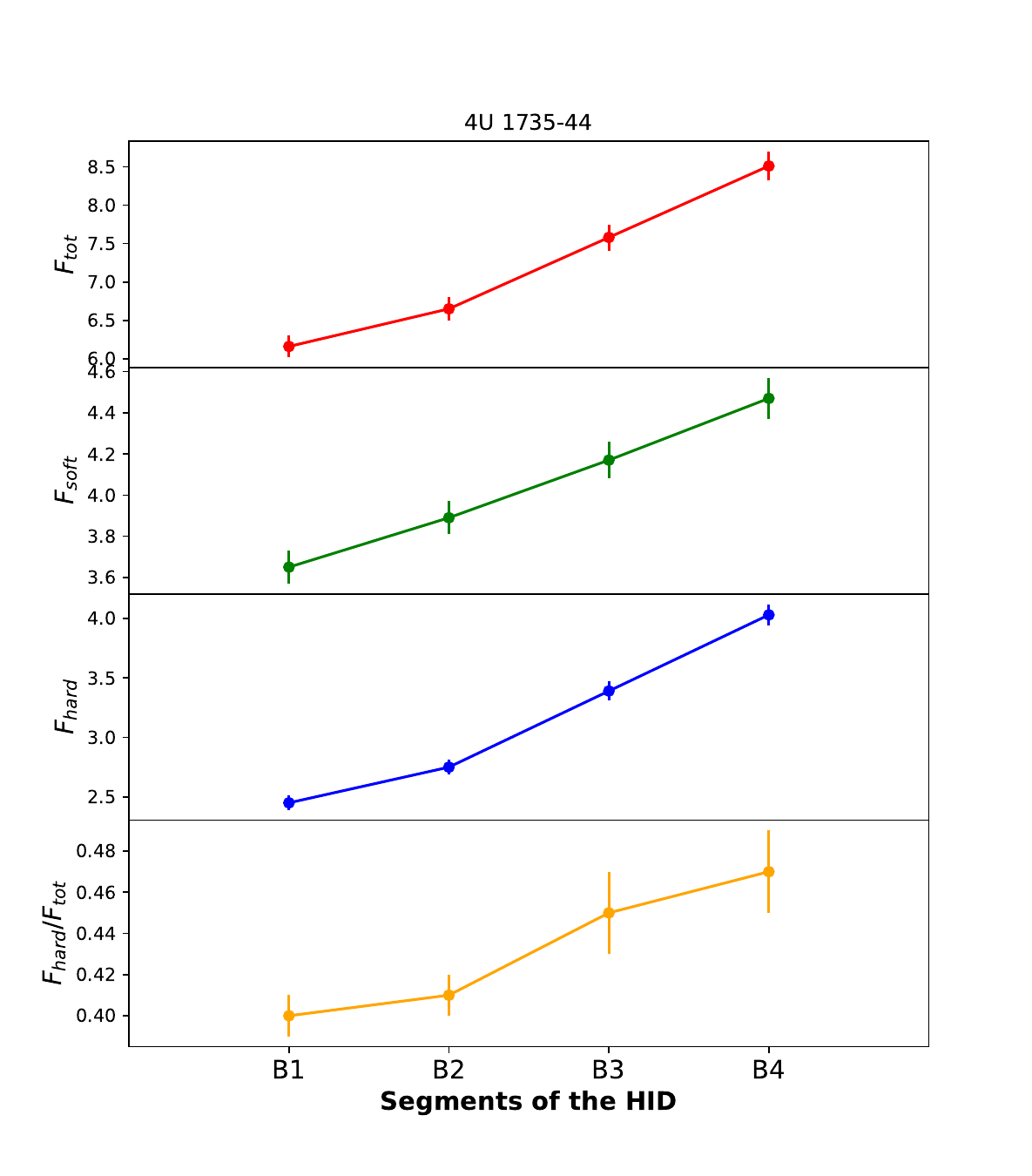}
     \caption{The figure shows evolution of flux in different energy bands across different segments of the HID. The evolution of ratio of hard and total flux is also shown in the figure.}
     \label{flux-evol}
     \end{figure*}

 The photon index $\Gamma$ decreases from $\sim$ 1.9 to 1.6 as the source moves along the HID from B1 to B5, suggesting spectral hardening. However, $kT_e$ decreases from $\sim$ 11.7 keV to $\sim$ 5.5 keV. $\tau$  and Compton $y-par$ increase with an increase in intensity. $R_{eff}$ is computed using a distance of 8.4 kpc and an inclination of 45$^{\circ}$ \citep{2025A&A...697A..83A}, and it was found to be in the range of $\sim$ 285-550 km. The total flux and the contribution of  the hard flux  to the total flux increase along the HID (see Figure \ref{flux-evol}). 
\subsubsection{4U 0614+091}
The electron temperature is higher in the segments IS1 (fixed at the best fit value of 120 keV) and IS2 ($\sim$ 50 keV) compared to the segments BS1-BS4.   $kT_e$ increases from $\sim$ 1.3 to $\sim$ 1.9 keV from BS1 to BS4. The segments IS1 and IS2 correspond to the island state, while the source was in the banana state from BS1 to BS4.  $\Gamma$ is $\sim$ 2.0-2.2 in the island state and $\sim$ 1.4-1.5 in the banana state. We estimate $R_{eff}$ assuming a source distance of 3.2 kpc and a system inclination of 55 degrees \citep{2019ApJ...873...99L}. $R_{eff}$ is found in the range of $\sim$ $20-40$ km. 
\subsubsection{Ser X-1}
The  source was in the soft banana state during the XSPECT observations with $kT_e$ in the range of $\sim$ $2.4-2.7$ keV. However, $\Gamma$ decreases from $\sim$ 2.03 to 1.77  along the HID from B1 to B5. The corona is optically thick with $\tau$  in the range of $10-13$. $R_{eff}$ was calculated assuming a source distance of 7.7 kpc and a system inclination of 5$^\circ$. The inner disk radius is found in the range of $\sim$ $90-120$ km.
\subsubsection{GX 9+1}
GX 9+1 was also in the  soft state during the \textit{XSPECT} observation. $kT_e$ was around 2.7-3 keV and $\tau$ was $\sim$ 12. $\Gamma$ is found to be in the range of $\sim$ 1.75-1.87. $R_{eff}$ was computed assuming a distance of 5 kpc and an inclination  of 30$^\circ$. The disk was truncated at $\sim$ 40 km. 
\subsubsection{4U 1735-44}
The source was in the banana state, and $kT_e$ was in the range of $\sim$ $2.4-2.9$ keV. The value of $\Gamma$ decreases from $\sim$ 1.65 to $\sim$ 1.42 as the source moves along the HID. $\tau$ increases from $\sim$ 14 to $\sim$ 20 as the source evolves from B1 to B3. The disk was truncated at $\sim$ 50-60 km. $R_{eff}$ was calculated using a distance of $\sim$ 6.5 kpc and an inclination of $\sim$ 40$^\circ$.


 \setlength{\tabcolsep}{0.5pt} 
\begin{table*}
\renewcommand{\arraystretch}{1.4}
	\centering
	\caption{Best-fit  spectral parameters  of Cyg X-2  across different segments of the HID using model \textit{tbabs*edge*edge*cons*(compTT+diskbb+gauss+gauss)}. The edge energies are 1.72 keV and 1.48 kev. $\tau$, $kT_e$ are optical depth and electron temperature respectively. $kT_{in}$ and $N_{DBB}$ are inner disk temperature and normalization of \textit{diskbb} component respectively. $E_{G1}$ and $E_{G2}$ are line energies, $\sigma_{G1}$ and $\sigma_{G2}$ are the widths of the Gaussian emission lines respectively. $N_{G1}$  and $N_{G2}$ are normalizations of the Gaussian components respectively.} 
    \label{tab:tab-cospec-cygx2}
	 \begin{threeparttable}
    \begin{tabular}{lllllllll} 
		\hline
        Parameters &  \multicolumn{8}{l}{Segments of the HID}\\
        \hline
         &                HB1 & HB2 & HB3 & HB4 & HA & NB1 & NB2 & NB3\\
         \hline   
	    $N_H (\times 10^{22} cm^{-2})$	& 0.27\tnote{1}&   0.20\tnote{1} &  0.20\tnote{1}&   0.20\tnote{1} &  0.20\tnote{1}&   0.20\tnote{1}&   0.20\tnote{1}&   0.20\tnote{1} \\
	    $kT_e$ (keV) & $1.76_{-0.05}^{+0.04}$ &        $1.86_{-0.02}^{+0.02}$ &        $1.79_{-0.01}^{+0.01}$ &        $1.68_{-0.01}^{+0.01}$ &        $1.58_{-0.01}^{+0.01}$ &        $1.43_{-0.01}^{+0.01}$ &        $1.42_{-0.03}^{+0.03}$ &        $1.32_{-0.03}^{+0.07}$ \\
	    $\tau$ & $31.96_{-5.12}^{+13.10}$ &      $19.18_{-0.78}^{+1.17}$ &       $20.13_{-0.42}^{+0.38}$ &       $19.49_{-0.28}^{+0.36}$ &       $20.05_{-0.27}^{+0.32}$ &       $20.59_{-0.28}^{+0.32}$ &       40\tnote{1} &    $26.18_{-1.25}^{+5.19}$ \\
	    $N_{Comp}$  & $0.71_{-0.11}^{+0.09}$ &        $1.62_{-0.26}^{+0.22}$ &        $2.06_{-0.21}^{+0.25}$ &        $3.70_{-0.33}^{+0.25}$ &        $4.04_{-0.35}^{+0.26}$ &        $4.35_{-0.28}^{+0.25}$ &        $0.69_{-0.08}^{+0.08}$ &        $1.82_{-0.92}^{+0.66}$ \\
	    $kT_{in}$ (keV) & $0.7156_{-0.05}^{+0.06}$ &      $0.57_{-0.07}^{+0.09}$ &        $0.61_{-0.07}^{+0.07}$ &        $0.41_{-0.03}^{+0.05}$ &        $0.46_{-0.03}^{+0.05}$ &        $0.44_{-0.02}^{+0.03}$ &        $1.11_{-0.03}^{+0.03}$ &        $0.71_{-0.16}^{+0.42}$ \\
	    $N_{DBB}$ & $1422_{-306}^{+344}$ &  $2159_{-709}^{+655}$ &  $1940_{-442}^{+571}$ &  $2846_{-1639}^{+640}$ & $3883_{-237}^{+142}$ &  $4679_{-360}^{+203}$ &  $497_{-37}^{+42}$ &     $1376_{-688}^{+980}$ \\
	    $E_{G1}$ (keV) & $0.94_{-0.01}^{+0.01}$ &        0.93$^{+0.02}_{-0.02}$ &  0.97$^{+0.01}_{-0.02}$ &  $0.92_{-0.10}^{+0.10}$ &       0.93$^{+0.01}_{-0.01}$ &       0.94$^{0.02}_{-0.02}$ & $0.97_{-0.01}^{+0.01}$ &      $0.94_{-0.06}^{+0.03}$ \\
	    $\sigma_{G1}$ (keV) & $0.11_{-0.01}^{+0.01}$ &        0.12\tnote{1} &        $0.07_{-0.01}^{+0.01}$ &        $0.14_{-0.01}^{+0.01}$ &        0.10\tnote{1} &        0.11\tnote{1} &        $0.07_{-0.01}^{+0.01}$ &        $0.14_{-0.03}^{+0.05}$ \\
	    $N_{G1}$ & $0.16_{-0.01}^{+0.02}$ &        $0.07_{-0.02}^{+0.02}$ &        $0.05_{-0.01}^{+0.02}$ &        $0.23_{-0.06}^{+0.05}$ &        $0.14_{-0.03}^{+0.03}$ &        $0.19_{-0.03}^{+0.03}$ &        $0.10_{-0.01}^{+0.02}$ &        $0.13_{-0.03}^{+0.07}$ \\
	    $E_{G2}$ (keV) & $6.60_{-0.02}^{+0.02}$ &        $6.60_{-0.04}^{+0.04}$ &        $6.62_{-0.03}^{+0.03}$ &        $6.60_{-0.03}^{+0.03}$ &        $6.64_{-0.03}^{+0.02}$ &        $6.62_{-0.02}^{+0.02}$ &        $6.65_{-0.02}^{+0.02}$ &        $6.62_{-0.03}^{+0.03}$ \\
	    $\sigma_{G2}$ (keV) & $0.16_{-0.02}^{+0.02}$ &        $0.15_{-0.03}^{+0.03}$ &        $0.16_{-0.03}^{+0.03}$ &        $0.11_{-0.03}^{+0.03}$ &        $0.14_{-0.02}^{+0.02}$ &        $0.14_{-0.02}^{+0.02}$ &        $0.10_{-0.03}^{+0.03}$ &        $0.13_{-0.03}^{+0.03}$ \\
	    $N_{G2} (\times 10^{-3})$ & $4.4_{-0.5}^{+0.5}$ &   $3.8_{-0.7}^{+0.8}$ &   $3.8_{-0.6}^{+0.7}$ &   $3.5_{-0.6}^{+0.7}$ &   $5.7_{-0.7}^{+0.7}$ &   $5.0_{-0.6}^{+0.6}$ &   $4.9_{-0.9}^{+0.9}$ &   $4.7_{-0.9}^{+0.9}$ \\

\hline
\hline
	    $\chi^2/dof$ & 271/266 & 261/256 & 288/275 & 320/262 & 301/264 & 265/265 & 232/238 & 255/234\\
\hline
\end{tabular}
 \end{threeparttable}
\begin{tablenotes}
   \item[1] \textsuperscript{1}Parameter is frozen to the best fit value. 
    \end{tablenotes}
\end{table*}

 \begin{table*}
\renewcommand{\arraystretch}{1.5}
	\centering
	\caption{Best-fit  spectral parameters  of 4U 1820-30  across different segments of the HID using model \textit{tbabs*edge*edge*cons*(compTT+diskbb+gauss+gauss)}.}
    \label{tab:tab-cospec-1820}
	 \begin{threeparttable}
    \begin{tabular}{llllll} 
		\hline
        Parameters &  \multicolumn{5}{l}{Segments of the HID}\\
        \hline
         &                B1& B2 & B3 & B4 & B5\\
         \hline
         \hline
	  $kT_e$ (keV) & $3.34_{-0.22}^{+0.27}$ &	$3.41_{-0.19}^{+0.23}$ &	$3.01_{-0.11}^{+0.12}$ &	$3.04_{-0.09}^{+0.09}$ &	$2.79_{-0.10}^{+0.10}$ \\
$\tau$ & $11.88_{-0.64}^{+0.67}$ &	$11.77_{-0.53}^{+0.52}$ &	$13.47_{-0.41}^{+0.44}$ &	$13.97_{-0.33}^{+0.39}$ &	$15.28_{-0.49}^{+0.58}$ \\
$N_{comp}$ & $0.62_{-0.03}^{+0.03}$ &	$0.78_{-0.04}^{+0.05}$ &	$0.98_{-0.06}^{+0.08}$ &	$1.06_{-0.06}^{+0.05}$ &	$1.13_{-0.08}^{+0.09}$ \\
$kT_{in}$ (keV) & $0.35_{-0.02}^{+0.03}$ &	$0.32_{-0.02}^{+0.02}$ &	$0.31_{-0.03}^{+0.03}$ &	$0.29_{-0.03}^{+0.03}$ &	$0.32_{-0.05}^{+0.04}$ \\
$N_{DBB}$ & $3607_{-366}^{+255}$ &	$3000_{-1416}^{+438}$ &	$3871_{-2132}^{+719}$ &	$3001_{-3001}^{+1176}$ &	$4268_{-1571}^{+1524}$ \\
$E_{G1}$ (keV) & $6.59_{-0.04}^{+0.04}$ &	$6.80_{-0.05}^{+0.04}$ &	$6.77_{-0.05}^{+0.05}$ &	$6.66_{-0.02}^{+0.03}$ &	$6.70_{-0.04}^{+0.05}$ \\
$\sigma_{G1}$ (keV) & $0.09_{-0.04}^{+0.04}$ &	$0.15_{-0.03}^{+0.05}$ &	0.10\tnote{1}&	$0.12_{-0.03}^{+0.03}$ &	$0.14_{-0.06}^{+0.09}$ \\
$N_{G1} (\times 10^{-3})$ & $1.0_{-0.3}^{+0.3}$ &	$1.6_{-0.4}^{+0.4}$ &	$1.0_{-0.3}^{+0.3}$ &	$2.4_{-0.4}^{+0.4}$ &	$2.4_{-0.7}^{+0.9}$ \\
$E_{G2}$ (keV) & $1.17_{-0.01}^{+0.01}$ &	$1.21_{-0.01}^{+0.01}$ &	$1.17_{-0.02}^{+0.02}$ &	$1.19_{-0.03}^{+0.02}$ &	$1.18_{-0.08}^{+0.04}$ \\
$\sigma_{G2}$ (keV) & 0.20\tnote{1} &	0.18\tnote{1} &	$0.21_{-0.02}^{+0.02}$ &	$0.21_{-0.02}^{+0.03}$ &	$0.24_{-0.04}^{+0.07}$ \\
$N_{G2}$ & $-0.08_{-0.01}^{+0.01}$ &	$-0.09_{-0.01}^{+0.015}$ &	$-0.12_{-0.03}^{+0.02}$ &	$-0.11_{-0.03}^{+0.02}$ &	$-0.12_{-0.08}^{+0.03}$ \\
\hline
	  $\chi^2/dof$ & 244/235 & 279/235 & 248/241 & 262/240 & 206/233\\
\hline
\hline
\end{tabular}
 \end{threeparttable}

\begin{tablenotes}
    \item[1] \textsuperscript{1}Parameter is frozen to the best fit value. 
    \end{tablenotes}

\end{table*}
 \begin{table*}
\renewcommand{\arraystretch}{1.4}
	\centering
	\caption{Best-fit  spectral parameters  of 4U 0614+091 across different segments of the HID using model tbabs*edge*cons*(compTT+diskbb+gauss). }
    \label{tab:tab-cospec-614}
	 \begin{threeparttable}
    \begin{tabular}{lllllll} 
		\hline
        Parameters &  \multicolumn{6}{l}{Segments of the HID}\\
        \hline
         &                IS1 & IS2 & BS1 & BS2 & BS3 & BS4\\
         \hline
         \hline
	    $N_{H} (\times 10^{22} cm^{-2})$ &	 $0.15_{-0.02}^{+0.03}$ &        $0.13_{-0.07}^{+0.05}$ &        $0.14_{-0.01}^{+0.02}$ &        $0.20_{-0.07}^{+0.04}$ &        $0.22_{-0.03}^{+0.03}$ &        $0.28_{-0.02}^{+0.02}$ \\
	    $kT_e$ (keV) & 50\tnote{1} &  50\tnote{1} &  $1.42^{+0.03}_{-0.02}$ &        1.64$^{+0.09}_{-0.10}$&        1.61$^{+0.06}_{-0.03}$ &        1.61$^{+0.06}_{-0.07}$ \\
	    $\tau$ & $1.56_{-0.06}^{+0.18}$ &        $1.32_{-0.04}^{+0.05}$ &        30\tnote{1} &  $23.01_{-3.04}^{+7.46}$ &       $29.39_{-2.64}^{+7.14}$ &       $28.27_{-3.92}^{+10.26}$ \\
	    $N_{comp}$ & $0.007_{-0.001}^{+0.002}$ &     $0.010_{-0.001}^{+0.002}$ &     $0.124_{-0.006}^{+0.007}$ &     $0.233_{-0.047}^{+0.031}$ &     $0.251_{-0.043}^{+0.040}$ &     $0.329_{-0.071}^{+0.044}$ \\
	    $kT_{in} (keV)$ & $0.37_{-0.05}^{+0.05}$ &        $0.31_{-0.03}^{+0.03}$ &        $0.52_{-0.01}^{+0.01}$ &        $0.48_{-0.04}^{+0.06}$ &        $0.56_{-0.04}^{+0.05}$ &        $0.56_{-0.04}^{+0.05}$ \\
	    $N_{DBB}$ & $1521_{-518}^{+1012}$ & $2785_{-876}^{+1582}$ & $698_{-82}^{+110}$ &     $1577_{-582}^{+355}$ &  $1179_{-318}^{+216}$ &  $1483_{-432}^{+404}$ \\
	    $E_{G1}$ (keV) & $1.10$ &        $1.04_{-0.10}^{+0.05}$ &        0.99$^{+0.04}_{-0.02}$ &        $1.02_{-0.08}^{+0.04}$ &        $1.02_{-0.05}^{+0.04}$ &        1.07$^{+0.02}_{-0.03}$ \\
	    $\sigma_{G1}$ (keV) & 0.10\tnote{1} &        $0.17_{-0.04}^{+0.05}$ &        0.13\tnote{1} &        $0.16_{-0.03}^{+0.04}$ &        $0.18_{-0.03}^{+0.03}$ &        $0.14_{-0.02}^{+0.01}$ \\
	    $N_{G1}$ & $-0.003_{-0.002}^{+0.002}$ &    $-0.018_{-0.020}^{+0.008}$ &    $-0.012_{-0.003}^{+0.003}$ &    $-0.028_{-0.032}^{+0.011}$ &    $-0.038_{-0.026}^{+0.013}$ &    $-0.027_{-0.007}^{+0.010}$ \\
        \hline
        $\chi^2/dof$ & 214/196 & 238/207 &241/209 & 230/221 & 285/229 & 294/232\\
        \hline
\end{tabular}
 \end{threeparttable}

\begin{tablenotes}
    \item[1] \textsuperscript{1}Parameter is frozen to the best fit value. 
    \end{tablenotes}

\end{table*}
\begin{table*}
\renewcommand{\arraystretch}{1.4}
	\centering
	\caption{Best-fit  spectral parameters  of Ser X-1 for different segments of the HID using model \textit{tbabs*edge*cons*(compTT+diskbb+gauss)}.} 
    \label{tab:tab-cospec-Serx1}
	 \begin{threeparttable}
    \begin{tabular}{llllll} 
		\hline
        Parameters &  \multicolumn{4}{l}{Segments of the HID}\\
        \hline
	    &                B1 & B2 & B3 & B4  & B5\\
	    $N_{H} (\times 10^{22} cm^{-2})$ & 0.39\tnote{1} &        0.39\tnote{1} &        $0.38_{-0.05}^{+0.03}$ &        $0.43_{-0.01}^{+0.01}$ &        $0.45_{-0.01}^{+0.01}$ \\
	    $kT_e$ (keV) & $2.06_{-0.04}^{+0.04}$ &        $1.98_{-0.02}^{+0.02}$ &        $2.07_{-0.04}^{+0.04}$ &        $1.94_{-0.02}^{+0.02}$ &        $1.95_{-0.03}^{+0.03}$ \\
	    $\tau$ & $15.47_{-0.32}^{+0.32}$ &       $16.92_{-0.25}^{+0.25}$ &       $16.87_{-0.58}^{+0.89}$ &       $23.91_{-1.91}^{+2.21}$ &       $23.76_{-2.35}^{+3.29}$ \\
	    $N_{Comp}$ & $0.78_{-0.03}^{+0.03}$ &        $0.84_{-0.03}^{+0.03}$ &        $0.85_{-0.10}^{+0.08}$ &        $0.49_{-0.06}^{+0.07}$ &        $0.54_{-0.08}^{+0.10}$ \\
	    $kT_{in}$ (keV) & $0.46_{-0.11}^{+0.11}$ &       $0.48_{-0.01}^{+0.01}$ &        $0.48_{-0.05}^{+0.07}$ &        $0.84_{-0.08}^{+0.08}$ &        $0.81_{-0.10}^{+0.09}$ \\
	    $N_{DBB}$ & $1460_{-88}^{+82}$ &   $1447_{-90}^{+84}$ &    $1361_{-287}^{+69}$ &   $416_{-100}^{+140}$ &   $476_{-133}^{+1237}$ \\
	    $E_{G1}$ (keV) & $6.60_{-0.04}^{+0.04}$ &        $6.63_{-0.03}^{+0.03}$ &        $6.62_{-0.02}^{+0.02}$ &        $6.60_{-0.02}^{+0.02}$ &        $6.63_{-0.02}^{+0.02}$ \\
	    $\sigma_{G1}$ (keV) & $0.21_{-0.04}^{+0.04}$ &        $0.20_{-0.03}^{+0.03}$ &        $0.14_{-0.02}^{+0.02}$ &        $0.21_{-0.02}^{+0.02}$ &        $0.15_{-0.04}^{+0.04}$ \\
	    $N_{G1}$ ($\times 10^{-3})$ & $2.8_{-0.5}^{+0.5}$ &   $2.5_{-0.4}^{+0.4}$ &   $2.8_{-0.3}^{+0.3}$ &   $3.2_{-0.3}^{+0.3}$ &   $2.9_{-0.4}^{+0.4}$ \\
 \hline
	    $\chi^2/dof$ &	    199/230 & 265/241 & 302/248 & 310/253 & 320/245 \\
 \hline
 \hline
\end{tabular}
\end{threeparttable}

\begin{tablenotes}
    \item[1] \textsuperscript{1}Parameter is frozen to the best fit value. 
    \end{tablenotes}

\end{table*}
\begin{table*}
\renewcommand{\arraystretch}{1.4}
	\centering
	\caption{Best-fit  spectral parameters  of GX 9+1 obtained by fitting the spectra of  the different segments of the HID using model \textit{tbabs*edge*cons*(compTT+diskbb+gauss)}.} 
    \label{tab:tab-cospec-gx91}
	 \begin{threeparttable}
    \begin{tabular}{lllll} 
		\hline
        Parameters &  \multicolumn{4}{l}{Segments of the HID}\\
        \hline
         &                B1 & B2 & B3 & B4 \\
	    $N_H  (\times 10^{22} cm^{-2})$ &	 $1.59_{-0.02}^{+0.02}$ &        $1.65_{-0.01}^{+0.01}$ &        $1.63_{-0.01}^{+0.01}$ &        $1.64_{-0.01}^{+0.01}$ \\
	    $kT_e$ (keV) & $2.10_{-0.21}^{+0.07}$ &        $2.04_{-0.03}^{+0.04}$ &        $2.11_{-0.03}^{+0.03}$ &        $2.20_{-0.04}^{+0.05}$ \\
	    $\tau$ & $20.33_{-1.16}^{+3.12}$ &       $21.51_{-0.60}^{+0.87}$ &       $21.07_{-0.63}^{+0.67}$ &       $20.68_{-0.76}^{+0.81}$ \\
	    $N_{comp}$ & $0.80_{-0.29}^{+0.30}$ &        $1.01_{-0.14}^{+0.11}$ &        $1.04_{-0.13}^{+0.15}$ &        $1.06_{-0.14}^{+0.15}$ \\
	    $kT_{in}$ (keV) & $1.06_{-0.21}^{+0.30}$ &        $0.99_{-0.08}^{+0.11}$ &        $1.06_{-0.10}^{+0.10}$ &        $1.07_{-0.11}^{+0.12}$ \\
	    $N_{DBB}$ & $326_{-170}^{+289}$ &   $426_{-116}^{+119}$ &   $359_{-87}^{+133}$ &    $360_{-98}^{+136}$ \\
	    $E_{G1}$ (keV) & $6.65_{-0.03}^{+0.04}$ &        $6.72_{-0.02}^{+0.02}$ &        $6.65_{-0.02}^{+0.02}$ &        $6.66_{-0.03}^{+0.03}$ \\
	    $\sigma_{G1}$ (keV) & $0.15_{-0.04}^{+0.03}$ &        $0.11_{-0.02}^{+0.02}$ &        $0.14_{-0.02}^{+0.02}$ &        $0.20_{-0.03}^{+0.03}$ \\
	    $N_{G1} (\times 10^{-3})$ & $3.3_{-0.6}^{+0.6}$ &   $3.0_{-0.4}^{+0.4}$ &   $3.6_{-0.5}^{+0.5}$ &   $5.1_{-0.7}^{+0.8}$ \\
\hline
	    $\chi^2/dof$ & 247/240  & 291/257 & 308/257 & 247/256\\
\hline
\hline
\end{tabular}
\end{threeparttable}

\begin{tablenotes}
    \item[f] 
    \end{tablenotes}

\end{table*}

\begin{table*}
\renewcommand{\arraystretch}{1.4}
	\centering
	\caption{Best-fit  spectral parameters  of 4U 1735-44 across different segments of the HID using model \textit{tbabs*edge*cons*(compTT+diskbb+gauss)}.} 
    \label{tab:tab-cospec-1735}
	 \begin{threeparttable}
    \begin{tabular}{lllll} 
		\hline
        Parameters &  \multicolumn{4}{l}{Segments of the HID}\\
        \hline
         &                B1 & B2 & B3 & B4 \\
	    $N_{H} (\times 10^{22} cm^{-2})$ &	 $0.24_{-0.01}^{+0.01}$ &        $0.25_{-0.01}^{+0.01}$ &        0.25\tnote{1}& 0.30\tnote{1} \\
	    $kT_{in}$ (keV) & $0.88_{-0.02}^{+0.02}$ &        $0.89_{-0.02}^{+0.02}$ &        $0.56_{-0.04}^{+0.06}$ &        $0.45_{-0.03}^{+0.03}$ \\
	    $N_{DBB}$ & $271_{-22}^{+24}$ &     $265_{-17}^{+18}$ &     $960_{-242}^{+210}$ &   $1686_{-241}^{+242}$ \\
	    $kT_e$ (keV) & $1.91_{-0.02}^{+0.02}$ &        $1.93_{-0.01}^{+0.01}$ &        $2.10_{-0.03}^{+0.02}$ &        $2.15_{-0.02}^{+0.02}$ \\
	    $\tau$ & 30\tnote{1} &  30\tnote{1} &  $21.43_{-0.62}^{+1.04}$ &       $19.80_{-0.35}^{+0.42}$ \\
	    $N_{comp}$ & $0.32_{-0.01}^{+0.01}$ &        $0.36_{-0.01}^{+0.01}$ &        $0.63_{-0.05}^{+0.03}$ &        $0.80_{-0.04}^{+0.04}$ \\
	    $E_{G1}$ (keV) & $6.68_{-0.03}^{+0.02}$ &        $6.66_{-0.02}^{+0.02}$ &        $6.70_{-0.02}^{+0.02}$ &        $6.52_{-0.03}^{+0.03}$ \\
	    $\sigma_{G1}$ (keV) & $0.22^{+0.10}_{-0.15}$ &        $0.21^{+0.02}_{-0.02}$ &        $0.20{+0.03}_{-0.03}$ &        $0.19_{-0.04}^{+0.04}$ \\
	    $N_{G1} (\times 10^{-3}$)  & $2.1_{-0.7}^{+0.7}$ &   $2.4_{-0.2}^{+0.2}$ &   $2.7_{-0.3}^{+0.3}$ &   $2.8_{-0.5}^{+0.5}$ \\
\hline
	    $\chi^2/dof$ & 228/239 & 310/254 & 299/251 & 286/244 \\
\hline
\hline
\end{tabular}
\end{threeparttable}

\begin{tablenotes}
    \item[1] \textsuperscript{1}Parameter is frozen to the best fit value. 
    \end{tablenotes}

\end{table*}
\begin{table*}
\renewcommand{\arraystretch}{1.4}
	\centering
	\caption{Best-fit  spectral parameters of Cyg X-2 across different segments of the HID using model \textit{tbabs*edge*edge*cons*(thcomp*diskbb+gauss+gauss)}. The edge energies are 1.72 keV and 1.48 kev. $\Gamma$, $kT_e$ are photon index and electron temperature respectively. $kT_{in}$ and $N_{DBB}$ are inner disk temperature and normalization of \textit{diskbb} component respectively. $E_{G1}$ and $E_{G2}$ are line energies, $\sigma_{G1}$ and $\sigma_{G2}$ are the widths of the Gaussian lines respectively. $N_{G1}$  and $N_{G2}$ are normalizations of the Gaussian components respectively. $\tau$, $y-par$ and $R_{eff}$ are optical depth, Compton y-parameter and effective inner disk radius respectively. Fluxes are given in the units of 10$^{-9}$ ergs $s^{-1}$ cm$^{-2}$.}
    \label{tab:tab-spec-cygx2}
	 \begin{threeparttable}
    \begin{tabular}{lllllllll} 
		\hline
        Parameters &  \multicolumn{8}{l}{Segments of the HID}\\
        \hline
         &                HB1 & HB2 & HB3 & HB4 & HA & NB1 & NB2  & NB3\\
         \hline
         \hline
$\Gamma$ &1.48$^{+0.08}_{-0.11}$ &1.73$^{+0.02}_{-0.07}$ & 1.78$^{+0.01}_{-0.02}$ & 1.80$^{+0.01}_{-0.02}$ &1.84$^{+0.02}_{-0.02}$ &1.82$^{+0.01}_{-0.01}$ &1.75$^{+0.02}_{-0.02}$ & 1.67$^{+0.02}_{-0.02}$\\
$kT_e$ (keV) & 2.12$^{+0.08}_{-0.10}$ &2.20$^{+0.11}_{-0.06}$ &2.12$^{+0.01}_{-0.01}$ &1.91$^{+0.03}_{-0.01}$ &1.77$^{+0.03}_{-0.01}$ &1.52$^{+0.01}_{-0.01}$ &1.42$^{+0.02}_{-0.02}$ &1.34$^{+0.01}_{-0.01}$ \\
$Cov_Frac$ &0.45$^{+0.06}_{-0.07}$ &0.80$^{+0.03}_{-0.11}$ &0.95\tnote{1}& 0.95\tnote{1}& 0.95\tnote{1}& 0.95\tnote{1}& 0.95\tnote{1} & 0.95\tnote{1}\\
$kT_{in}$ (keV) &0.66$^{+0.03}_{-0.03}$ &0.67$^{+0.15}_{-0.02}$ & 0.65$^{+0.01}_{-0.01}$&0.67$^{+0.02}_{-0.01}$ &0.69$^{+0.02}_{-0.02}$ &0.63$^{+0.01}_{-0.01}$ &0.58$^{+0.03}_{-0.02}$ & 0.57$^{+0.03}_{-0.03}$\\
$N_{DBB}$ &2220$^{+440}_{-400}$ &2370$^{+1065}_{-1130}$ &3150$^{+300}_{355}$ &3050$^{+210}_{-490}$ &3200$^{+320}_{-330}$ &4180$^{+290}_{580}$ & 5120$^{+805}_{-310}$ & 4160$^{+1153}_{-830}$ \\
$E_{G1}$ (keV) &6.67$^{+0.01}_{-0.01}$&6.59$^{+0.03}_{-0.03}$ &6.62$^{+0.02}_{-0.04}$ &6.67$^{+0.02}_{-0.02}$ &6.64$^{+0.02}_{-0.02}$ &6.61$^{+0.02}_{-0.01}$ & 6.65$^{+0.02}_{-0.02}$ & 6.62$^{+0.02}_{-0.03}$\\
$\sigma_{G1}$(kev)&0.16$^{+0.01}_{-0.01}$ &0.14$^{+0.02}_{-0.02}$ &0.16$^{+0.04}_{-0.01}$ & 0.12$^{+0.02}_{-0.02}$&0.14$^{+0.02}_{-0.02}$ &0.14$^{+0.02}_{-0.02}$ &0.09$^{+0.01}_{-0.01}$ & 0.13$^{+0.03}_{-0.02}$\\
$N_{G1}$ ($\times 10^{-3})$ &4.51$^{+0.42}_{-0.42}$ &3.81$^{+0.63}_{-0.63}$ & 3.71$^{+0.41}_{-0.81}$&3.85$^{+0.61}_{-0.61}$ & 6.14$^{+0.72}_{-0.81}$ &5.31$^{+0.61}_{-0.31}$ &4.65$^{+0.81}_{-0.79}$ & 4.38$^{+0.68}_{-0.84}$ \\
EW1 (eV)& 56.3$^{+5.2}_{-5.2}$ & 47.6$^{+7.8}_{-7.8}$ & 28.5$^{+3.1}_{6.2}$ & 25.3$^{+4.1}_{-4.1}$ & 40.7$^{+4.7}_{-5.3}$  & 44.2$^{+5.0}_{2.5}$ &46.9$^{+8.1}_{-7.9}$& 57.8$^{+8.9}_{-11.0}$\\
Significance (in $\sigma$)&  10.21  & 5.06   &   7.42  &  5.24 &  8.25 & 9.44 &  5.53  &  4.80 \\ 
$E_{G2}$ (keV) &0.95$^{+0.01-}_{-0.01}$ &0.83$^{+0.06}_{-0.08}$ &0.93$^{+0.01}_{-0.01}$ &0.89$^{+0.02}_{-0.04}$ 
&0.94$^{+0.01}_{-0.01}$ & 0.94$^{+0.01}_{-0.01}$ &0.96$^{+0.01}_{-0.01}$  & 0.88$^{+0.04}_{-0.04}$\\
$\sigma_{G2}$ (keV) &0.11$^{+0.01}_{-0.01}$&0.18$^{+0.04}_{-0.01}$ &0.11$^{+0.01}_{-0.01}$ & 0.14$^{+0.02}_{-0.02}$ &0.10$^{+0.01}_{-0.01}$&0.12$^{+0.01}_{-0.01}$ &0.10$^{+0.01}_{-0.01}$ &0.18$^{+0.06}_{-0.03}$ \\
$N_{G2}$    &0.09$^{+0.01}_{-0.01}$& 0.19$^{+0.14}_{-0.07}$ &0.12$^{+0.01}_{-0.01}$ &0.18$^{+0.05}_{-0.02}$ & 0.16$^{+0.02}_{-0.01}$&0.20$^{+0.02}_{-0.02}$ & 0.17$^{+0.02}_{-0.02}$ & 0.31$^{+0.17}_{-0.09}$\\
EW2 (eV) & 66.2$^{+7.8}_{-7.8}$ & 140.7$^{+107.1}_{-53.5}$ & 89.5$^{7.4}_{-7.4}$ & 121$^{+3.7}_{-12.8}$ & 87.8$^{+10.2}_{-10.2}$ & 94.0$^{+10.8}_{-10.8}$ & 237.5$^{+121.7}_{-65.6}$\\
Significance (in $\sigma$) & 11.85 &  6.39 & 14.14 & 11.58 & 12.97 &  14.49 & 10.23 & 6.88 \\
\hline
$\tau$ & 19.33$^{+3.42}_{-4.70}$ & 14.55$^{+0.92}_{-1.49}$ & 14.21$^{+0.21}_{-0.21}$ & 14.79$^{+0.32}_{-0.38}$ & 14.93$^{+0.46}_{-0.37}$ & 16.48$^{+0.23}_{0.23}$ & 18.12$^{+0.57}_{-0.57}$ & 20.09$^{+0.63}_{-0.63}$ \\
$y-para$ & 6.20$^{+2.19}_{-3.01}$ & 3.65$^{+0.46}_{-0.75}$ & 3.35$^{+0.09}_{-0.09}$ & 3.27$^{+0.14}_{-0.17}$ & 3.09$^{+0.19}_{-0.15}$ & 3.23$^{+0.09}_{-0.09}$ & 3.65$^{+0.23}_{-0.23}$ & 4.23$^{+0.26}_{-0.26}$\\
$R_{eff}$ (km) & 134.36$^{+3.53}_{-12.14}$ & 145.61$^{+32.70}_{-34.82}$ & 174.02$^{+8.30}_{-9.79}$ & 175.16$^{+13.96}_{-6.03}$ & 181.61$^{+9.06}_{-9.37}$ & 202.56$^{+7.14}_{-14.09}$ & 219.25$^{+17.21}_{-6.26}$ & 190.52$^{+26.42}_{-19.02}$ \\
$F_{tot}$ & 13.50$\pm$0.31 & 17.78$\pm$0.40 & 21.87$\pm$0.50 & 24.54$\pm$1.13 & 26.81$\pm$0.62 & 23.42$\pm$1.07 & 20.40$\pm$0.47 & 15.84$\pm$  0.73 \\
$F_{soft}$ & 9.02$\pm$0.20 & 11.75$\pm$0.27 & 14.25$\pm$0.32 & 16.56$\pm$0.38 & 18.79$\pm$0.43 & 17.39$\pm$0.80 & 15.50$\pm$0.71 & 12.05$\pm$0.71 \\
$F_{hard}$ & 4.45$\pm$0.10 & 6.02$\pm$0.14 & 7.58$\pm$0.17& 7.94$\pm$0.18 & 7.95$\pm$0.18 & 5.89$\pm$0.05 & 4.79$\pm$0.22 & 3.69$\pm$0.07 \\
$\dot{m}$ ($\times$ 10$^4$ g cm$^{-2}$ s$^{-1}$) &3.85$\pm$0.08 & 5.08$\pm$0.11 & 6.25$\pm$0.14 & 7.02$\pm$0.32 & 7.69$\pm$0.17 & 6.70$\pm$0.30 & 5.84$\pm$0.13 & 4.53$\pm$0.20 \\
\hline
$\chi^2/dof$ & 273/266 & 258/255 & 282/275 & 315/263 & 296/264 & 261/265 & 234/239 & 255/235 \\
\hline
\end{tabular}
 \end{threeparttable}

\begin{tablenotes}
    \item[1] \textsuperscript{1}Parameter is frozen to the best fit value. 
    \end{tablenotes}

\end{table*}
\setlength{\tabcolsep}{1.5pt}
\begin{table*}
\renewcommand{\arraystretch}{1.4}
 \begin{threeparttable}
\centering
		\caption{Best-fit spectral parameters obtained by modeling the spectra of 4U 1820-30 using model \textit{tbabs*edge*edge*cons*(thcomp*diskbb+gauss+gauss)} across different segments of the HID. The edge energies are 1.71 keV and 1.48 keV.}
        \label{tab:tab-spec-1820}
	\begin{tabular}{llllll} 
		\hline
        Parameters &  \multicolumn{5}{l}{Segments of the HID}\\
        \hline
         &                B1 & B2 & B3 & B4 & B5\\
         \hline

$\Gamma$ & $1.88_{-0.01}^{+0.01}$ &	$1.82_{-0.01}^{+0.01}$ &	$1.76_{-0.01}^{+0.02}$ &	$1.68_{-0.01}^{+0.01}$ &	$1.65_{-0.01}^{+0.01}$ \\
$kT_e$ (keV) & $11.72_{-2.55}^{+2.65}$ &	$8.20_{-1.16}^{+0.98}$ &	$6.37_{-0.74}^{+0.90}$ &	$6.63_{-0.84}^{+0.98}$ &	$5.54_{-0.43}^{+0.64}$ \\
CF & 0.93\tnote{1} &	0.9\tnote{1} &	$0.89_{-0.02}^{+0.02}$ &	$0.91_{-0.05}^{+0.02}$ &	1\tnote{1} \\
$kT_{in}$ (keV) & $0.38_{-0.07}^{+0.03}$ &	$0.45_{-0.01}^{+0.02}$ &	$0.44_{-0.06}^{+0.04}$ &	$0.43_{-0.07}^{+0.05}$ &	$0.31_{-0.02}^{+0.03}$ \\
$N_{DBB}$ $(\times 10^3)$ &$11.53_{-3.39}^{+15.64}$ &	$6.27_{-0.94}^{+1.44}$ &	$7.38_{-2.45}^{+3.45}$ &	$8,69_{-3.01}^{+9.22}$ &	$35,89_{-11.52}^{+24.75}$ \\
$E_{G1}$ (keV) & $1.08_{-0.03}^{+0.04}$ &	$1.16_{-0.02}^{+0.02}$ &	$1.15_{-0.02}^{+0.02}$ &	$1.17_{-0.04}^{+0.03}$  & $1.12_{-0.03}^{+0.02}$ \\
$\sigma_{G1}$ (keV) & $0.24_{-0.02}^{+0.04}$ &	$0.18_{-0.02}^{+0.02}$ &	$0.19_{-0.02}^{+0.01}$ &	$0.19_{-0.03}^{+0.03}$ &	$0.24_{-0.03}^{+0.03}$ \\
$N_{G1}$ & $-0.13_{-0.05}^{+0.03}$ &	$-0.07_{-0.02}^{+0.01}$ &	$-0.09_{-0.01}^{+0.01}$ &	$-0.08_{-0.04}^{+0.02}$ &	$-0.11_{-0.03}^{+0.03}$ \\
EW1 (eV) & -150.9$^{+34.8}_{-58.1}$& -84.3$^{+12.3}_{-24.6}$ & -99.7$^{+11.4}_{-11.4}$ & -88.5$^{+23.1}_{-46.2}$ & -112.6$^{+29.1}_{-29.1}$ \\
Significance ($\sigma$)  &  9.82      &         10.03  &       14.47  &   9.88 &   8.13 \\

$E_{G2}$ (keV) & $6.67^{+0.06}_{-0.04}$ &	$6.85_{-0.05}^{+0.05}$ &	$6.63_{-0.08}^{+0.06}$ &	$6.66_{-0.03}^{+0.03}$ &	$6.69_{-0.02}^{+0.04}$ \\
$\sigma_{G2}$ (keV) & $0.10_{-0.05}^{+0.05}$ &	$0.14_{-0.03}^{+0.05}$ &	$0.22_{-0.05}^{+0.04}$ &	$0.12_{-0.03}^{+0.03}$ &	$0.15_{-0.06}^{+0.09}$ \\
$N_{G2}(\times 10^{-3})$& $0.9_{-0.3}^{+0.3}$ &	$1.5_{-0.4}^{+0.4}$ &	$1.5_{-0.4}^{+0.4}$ &	$2.3_{-0.4}^{+0.4}$ &	$2.5_{-0.7}^{+0.9}$ \\
EW2 (eV) & 20.7$^{+6.9}_{-6.9}$ & 30.0$^{8.0}_{-8.0}$ & 24.5$^{+6.5}_{-6.5}$ & 33.5$^{+5.8}_{-5.8}$ & 31.9$^{+11.5}_{8.8}$ \\
Significance (in $\sigma)$ &   2.97       &         3.61  &   3.12        &        5.44   &   4.54\\
\hline
$\tau$ & $4.82^{+1.33}_{-1.28}$ &  $6.36^{+0.91}_{-1.08}$ &  $7.78^{+1.32}_{-1.08}$ & $8.13^{+1.42}_{-1.24}$ & $9.38^{+1.27}_{-0.88}$\\
$y-par$ & $2.13^{+1.18}_{-1.13}$ & $2.6^{+0.74}_{-0.88}$ & $3.02^{+1.03}_{-0.84}$ & $3.43^{+1.20}_{-1.05}$ & $3.82^{+1.03}_{-0.71}$ \\
$R_{eff}$ (km) & $285.03^{+193.34}_{-41.94}$ & $215.38^{+24.75}_{-16.11}$ & $239.34^{+56.09}_{-39.78}$ & $262.95^{+139.38}_{-45.47}$ & $546.98^{+ 188.57}_{-87.81}$ \\
$F_{tot}$ & 7.58 $\pm$ 0.17 & 8.71 $\pm$ 0.2 & 10.01 $\pm$ 0.23 & 10.93$\pm$0.25 & 12.02 $\pm$ 0.27\\
$F_{soft}$ & 4.68$\pm$0.1 & 5.14$\pm$0.11 & 5.78$\pm$0.13 & 6.12$\pm$0.14 & 6.64$\pm$0.15\\
$F_{hard}$ & 2.89 $\pm$.07 & 3.56$\pm$0.08 & 4.19$\pm$0.09 & 4.79$\pm$0.11 & 5.37$\pm$0.12\\
$\dot{m}$($\times$ 10$^4$ g cm$^{-2}$ s$^{-1}$) & 3.58$\pm$0.08 & 4.11$\pm$0.09 & 4.72$\pm$0.11 & 5.18$\pm$0.11 & 5.68$\pm$0.12\\
$\chi^2/dof$ & 249/236 &  256/235 & 251/241 & 273/240 & 211/234\\
\hline
\end{tabular}
          \end{threeparttable}
             \begin{tablenotes}
    \item[1] \textsuperscript{1}Parameter is frozen to the best fit value.
    \end{tablenotes}
         \end{table*}

\begin{table*}\
\renewcommand{\arraystretch}{1.4}

\centering
		\caption{Best-fit spectral parameters obtained by fitting the X-ray spectra of  4U 0614+091 using model \textit{tbabs*edge*cons*(thcomp*diskbb+gauss)}. The edge energy is 1.72 keV.}
\begin{threeparttable}

	\begin{tabular}{lllllll} 
		\hline
        Parameters &  \multicolumn{6}{l}{Segments of the HID}\\
        \hline
         &                IS1 & IS2 & BS1 & BS2 & BS3 & BS4\\
         \hline
         \hline
$N_H$  $(\times 10^{22}$ cm$^{-2}$) & $0.15_{-0.02}^{+0.02}$ &	0.20\tnote{1} &	0.20\tnote{1} &	$0.24_{-0.08}^{+0.04}$ &	$0.20\tnote{1}$  & $0.18_{-0.03}^{+0.03}$  \\
$\Gamma$ & $2.02_{-0.02}^{+0.02}$ &	$2.19_{-0.01}^{+0.02}$ &	$1.47_{-0.01}^{+0.02}$ &	$1.54_{-0.06}^{+0.11}$ &$1.45_{-0.06}^{+0.07}$  & $1.45_{-0.12}^{+0.07}$  \\
$kT_e$ (keV) & 120\tnote{1} &	$49.36_{-13.82}^{+8.68}$ & $1.31_{-0.02}^{+0.02}$ &	$1.67_{-0.08}^{+0.09}$ &$1.82_{-0.07}^{+0.06}$ & $1.92_{-0.05}^{+0.09}$\\
CF & 0.95\tnote{1} & 0.95\tnote{1} &	0.3\tnote{1} &	$0.34_{-0.05}^{+0.05}$ &	$0.34_{-0.05}^{+0.04}$ & $0.38_{-0.05}^{+0.09}$ \\
$kT_{in}$ (keV) & $0.44_{-0.03}^{+0.02}$ &	$0.32_{-0.02}^{+0.02}$ &	$0.48_{-0.01}^{+0.01}$ &	$0.48_{-0.03}^{+0.02}$ &	$0.55_{-0.01}^{+0.03}$ & $0.58_{-0.02}^{+0.04}$\\
$N_{DBB}$ & $1569_{-359}^{+568}$ &	$7173_{-1580}^{+6357}$ &	$1543_{-126}^{+143}$ &	$2243_{-558}^{+832}$ &	$1634_{-269}^{+220}$ &$1450_{-372}^{+281}$\\
$E_G$ (keV) & 1.1\tnote{1}&	$1.07_{-0.02}^{+0.03}$ &	$0.96_{-0.05}^{+0.03}$ &	$1.01_{-0.12}^{+0.06}$ &	$1.02_{-0.02}^{+0.01}$ & $0.99_{-0.04}^{+0.04}$\\
$\sigma_G$ (keV) & 0.1\tnote{1} &	$0.15_{-0.03}^{+0.02}$ &	$0.15_{-0.02}^{+0.03}$ &	$0.16_{-0.04}^{+0.06}$ &	$0.16_{-0.01}^{+0.01}$ & $0.17_{-0.03}^{+0.04}$\\
$N_G (\times 10^{-2})$ & $-0.4_{-0.2}^{+0.2}$ 	& $-1.9_{-0.5}^{+0.6}$ &	$-3.2_{-1.2}^{+0.7}$ &	$-4.7_{-0.7}^{+1.9}$ &	$-4.3_{-0.7}^{+0.6}$ & $-6.1_{-4.1}^{+1.1}$\\
EW (eV) & -16.6$^{+8.3}_{-8.3}$ & -65.8$^{+21.4}_{-17.8}$ & -107.1$^{+25.4}_{-43.6}$ & -107.3$^{+46.3}_{-17.1}$ & -87.7$^{+12.2}_{-14.3}$ & -100.0$^{+18.6}_{-69.5}$ \\
Significance (in $\sigma$)&  1.91   &       5.53 &    8.14  &     7.71 &       10.59  & 4.87 \\
\hline
$\tau$ & $0.81^{+0.04}_{-0.04}$ & $1.41^{+0.43}_{-0.68}$ &  $25.3^{+0.86}_{-0.86}$ & $19.98^{+4.20}_{-2.51}$ & $21.88^{+2.73}_{-5.62}$ & $21.2^{+3.58}_{-5.86}$\\
$y-par$ & $0.62^{+0.06}_{-0.06}$ & $0.77^{+0.47}_{-0.75}$ & $6.56^{+0.44}_{-0.44}$ & $5.22^{+2.19}_{-1.31}$ & $6.78^{+1.69}_{-3.48}$ & $6.75 ^{+2.28}_{-3.73}$\\
$R_{eff}$ (km) & $20.62^{+3.73}_{-2.35}$ & $44.88^{+20.45}_{4.94}$ & $20.45^{+0.95}_{-0.83}$ & $28.81^{+5.34}_{-3.59}$ & $26.05^{+1.82}_{- 2.18}$ & $25.95^{+2.51}_{-3.33}$ \\
$F_{tot}$ & 1.38$\pm$0.03 &1.54$\pm$0.03 & 1.41$\pm$0.03 & 2.57$\pm$0.05 & 3.54$\pm$0.08 & 4.16$\pm$0.09\\
$F_{soft}$ & 0.97$\pm$0.04 & 1.12$\pm$0.02 & 1.20$\pm$0.02 & 1.99$\pm$0.04 & 2.57$\pm$0.05 & 2.95$\pm$0.06\\
$F_{hard}$ & 0.42$\pm$0.02 & 0.420.02 & 0.22$\pm$0.01 & 0.56$\pm$0.01 & 0.95$\pm$0.02 & 1.26$\pm$0.03\\
$\dot{m}$ ($\times$ 10$^4$ g cm$^{-2}$ s$^{-1}$) & 0.09$\pm$0.01 & 0.10$\pm$0.01 & 0.10$\pm$0.01 & 0.18$\pm$0.01 & 0.24$\pm$0.01 &0.29$\pm$0.01\\
$\chi^2/dof$ & 217/197 & 236/208 & 233/209 & 207/221 & 290/230 & 300/232\\
\hline
    \end{tabular}
        \end{threeparttable}
         \label{tab:tab-spec-614}
              \begin{tablenotes}
    \item[1] \textsuperscript{1} Parameter is frozen
    \end{tablenotes}
    
    \end{table*}
    
    \begin{table*}
\renewcommand{\arraystretch}{1.4}
 \begin{threeparttable}
\centering
		\caption{Best-fit spectral parameters of Ser X-1 using model \textit{tbabs*edge*cons*(thcomp*diskbb+gauss)} across different segments of the HID. The edge energy is 1.73 keV.}
           \label{tab:tab-serx1}
	\begin{tabular}{llllll} 
		\hline
        Parameters &  \multicolumn{5}{l}{Segments of the HID}\\
        \hline
         &                B1 & B2 & B3 & B4 & B5\\
         \hline

$N_H$ $(\times 10^{22} cm^{-2}$) &  $0.39_{-0.01}^{+0.01}$ &	$0.39_{-0.01}^{+0.01}$ &	$0.38_{-0.01}^{+0.01}$ &	$0.38_{-0.01}^{+0.01}$ &	$0.39_{-0.01}^{+0.01}$ \\
$\Gamma$ & $2.03_{-0.03}^{+0.04}$ &	$1.82_{-0.14}^{+0.06}$ &	$1.83_{-0.09}^{+0.03}$ &	$1.79_{-0.01}^{+0.01}$ &	$1.77_{-0.01}^{+0.01}$ \\
$kT_e$ (keV) & $2.90_{-0.17}^{+0.23}$ &	$2.37_{-0.12}^{+0.15}$ &	$2.63_{-0.17}^{+0.11}$ &	$2.68_{-0.06}^{+0.05}$ &	$2.73_{-0.07}^{+0.05}$ \\
CF & 1\tnote{1} &	$0.79_{-0.18}^{+0.08}$ &	$0.88_{-0.16}^{+0.05}$ &	1\tnote{1} &	1\tnote{1}\\
$kT_{in}$ (keV) & $0.56_{-0.03}^{+0.03}$ &	$0.66_{-0.06}^{+0.05}$ &	$0.64_{-0.08}^{+0.07}$ &	$0.54_{-0.02}^{+0.01}$ &	$0.51_{-0.02}^{+0.02}$ \\
$N_{DBB}$ & $2061_{-371}^{+446}$ &	$1166_{-370}^{+495}$ &	$1372_{-430}^{+825}$ &	$2576_{-282}^{+469}$ &	$3330_{-474}^{+769}$ \\
$E_{G1}$ (keV) & $6.59_{-0.04}^{+0.04}$ &	$6.63_{-0.04}^{+0.03}$ &	$6.62_{-0.01}^{+0.02}$ &	$6.60_{-0.02}^{+0.02}$ &	$6.64_{-0.02}^{+0.02}$ \\
$\sigma_{G1}$ (keV) & $0.24_{-0.04}^{+0.03}$ &	$0.22_{-0.04}^{+0.03}$ &	$0.16_{-0.02}^{+0.02}$ &	$0.22_{-0.02}^{+0.02}$ &	$0.17_{-0.03}^{+0.03}$ \\
$N_{G}  (\times 10^{-3})$ &  $3.0_{-0.5}^{+0.5}$ &	$2.2_{-0.5}^{+0.5}$ &	$2.5_{-0.4}^{+0.3}$ &	$02.8_{-0.4}^{+0.4}$ &	$2.2_{-0.5}^{+0.5}$ \\
EW(eV) & 89.8$^{+14.1}_{-14.1}$ & 67.8$^{+11.9}_{-11.9}$ & 68.9$^{+6.3}_{-10.6}$ & 62.9$^{+5.7}_{-5.7}$ & 58.8$^{+7.5}_{-7.5}$ \\
Significance (in $\sigma$) &  5.17 & 6.81 & 10.11  &  10.54   & 7.92 \\
\hline
$\tau$ & $9.87^{+0.99}_{-0.74}$ & $12.93^{+1.35}_{-2.39}$ &  $12.11^{+0.74}_{-1.62}$ & $12.26^{+0.35}_{-0.35}$ & $12.47^{+0.31}_{-0.40}$\\
$y-par$ & $2.21^{+0.44}_{-0.33}$ & $3.10^{+0.65}_{-1.15}$ &  $3.02^{+0.37}_{-0.81}$ & $3.16^{+0.18}_{-0.18}$ & $3.32^{+0.17}_{-0.22}$ \\
$R_{eff}$ (km) & $87.45^{+9.47}_{-7.88}$ & $66.61^{+14.14}_{-10.57}$ & $74.09^{+22.27}_{-11.60}$ & $102.77^{+9.36}_{-5.63}$ &  $116.85^{+13.49}_{-8.32}$\\
$F_{tot}$ & 6.31$\pm$0.14 & 7.08$\pm$0.16 & 7.76$\pm$0.18 & 8.31$\pm$0.19 & 8.71$\pm$0.2\\
$F_{soft}$ & 4.26$\pm$0.01 & 4.67$\pm$0.10 & 4.89$\pm$0.11 & 5.12$\pm$0.11 & 5.24$\pm$0.12\\
$F_{hard}$ & 2.04$\pm$0.05 & 2.39$\pm$0.05 & 2.81$\pm$0.06 & 3.16$\pm$0.07 &3.38$\pm$0.08\\
$\dot{m}$ ($\times$ 10$^4$ g cm$^{-2}$ s$^{-1}$) & 2.50$\pm$0.05 & 2.81$\pm$0.06 & 3.08$\pm$0.07 & 3.30$\pm$0.07 & 3.46$\pm$0.08\\
$\chi^2/dof$ & 198/230 & 272/240 & 286/248 & 301/254 & 305/246\\
\hline
\hline
\end{tabular}
  
        \end{threeparttable}
      
              \begin{tablenotes}
    \item[1] \textsuperscript{1}Parameter is frozen

    \end{tablenotes}
    \end{table*}
   \begin{table*}
\renewcommand{\arraystretch}{1.4}
 \begin{threeparttable}
\centering
		\caption{Best-fit spectral parameters of GX 9+1 using model \textit{tbabs*edge*cons*(thcomp*diskbb+gauss)} across different segments of the HID. Here edge energy is 1.73 keV.}
           \label{tab:tab-spec-gx9}
	\begin{tabular}{lllll} 
		\hline
        Parameters &  \multicolumn{4}{l}{Segments of the HID}\\
        \hline
         &                B1 & B2 & B3 & B4 \\
         \hline
$N_H$ $(\times 10^{22} cm^{-2}$) & $1.48_{-0.01}^{+0.02}$ &	$1.52_{-0.01}^{+0.01}$ &	$1.51_{-0.01}^{+0.01}$ &	$1.52_{-0.02}^{+0.02}$ \\
$\Gamma$ & $1.87_{-0.04}^{+0.02}$ &	$1.78_{-0.01}^{+0.01}$ &	$1.75_{-0.01}^{+0.01}$ &	$1.75_{-0.04}^{+0.03}$ \\
$kT_e$ (keV) & $2.67_{-0.08}^{+0.08}$ &	$2.60_{-0.06}^{+0.05}$ &	$2.69_{-0.06}^{+0.06}$ &	$3.02_{-0.09}^{+0.07}$ \\
CF & 1.0\tnote{1} &	1.0\tnote{1} & 1\tnote{1} & 1\tnote{1}\\
$kT_{in}$ & $0.89_{-0.08}^{+0.09}$ &	$0.83_{-0.05}^{+0.05}$ &	$0.88_{-0.05}^{+0.08}$ &	$0.92_{-0.07}^{+0.06}$ \\
$N_{DBB}$ & $709_{-220}^{+324}$ &	$973_{-183}^{+257}$ &	$836_{-230}^{+213}$ &	$765_{-173}^{+294}$ \\
$E_G$ (keV) & $6.65_{-0.04}^{+0.05}$ &	$6.72_{-0.02}^{+0.03}$ &	$6.64_{-0.03}^{+0.03}$ &	$6.65_{-0.03}^{+0.03}$ \\
$\sigma_G$ (keV)  & $0.15_{-0.05}^{+0.03}$ &	$0.116_{-0.01}^{+0.02}$ &	$0.14_{-0.02}^{+0.03}$ &	$0.20_{-0.02}^{+0.03}$ \\
$N_G (\times 10^{-3})$&$3.2_{-0.7}^{+0.6}$ &	$2.9_{-0.2}^{+0.2}$ &	$3.5_{-0.5}^{+0.5}$ &	$5.0_{-0.7}^{+0.7}$ \\
EW (eV) & 26.5$^{+5.1}_{5.9}$ & 21.7$^{+1.5}_{-1.5}$ & 22.8$^{+3.3}_{-3.2}$ & 30.1$^{+4.2}_{-4.2}$ \\
Significance (in $\sigma$) & 4.90  &    7.15 &    6.59 &  7.58 \\
\hline
$\tau$ & $11.6^{+0.57}_{-0.68}$ & $12.68^{+0.33}_{-0.37}$ &  $12.8^{+0.48}_{-0.37}$ & $12.0^{+0.59}_{-0.78}$ \\
$y-par$ & $2.82^{+0.28}_{-0.33}$ & $3.28^{+0.17}_{-0.19}$ & $3.45^{+0.26}_{-0.20}$ & $3.40^{+0.33}$ \\
$R_{eff}$ (km) & $35.72^{+8.17}_{-5.54}$ & $42.9^{+5.66}_{-4.04}$ & $40.29^{+5.14}_{-5.54}$ & $39.02^{+7.51}_{-4.4}$\\
$F_{tot}$ & 15.48$\pm$0.35 & 17.37$\pm$0.4 & 19.05$\pm$0.43 & 20.41$\pm$0.47\\
$F_{soft}$ & 9.12$\pm$0.2 & 10.02$\pm$0.23 & 10.72$\pm$0.24 & 11.18$\pm$0.25\\
$F_{hard}$ & 6.35$\pm$0.14 & 7.34$\pm$0.17 & 8.33$\pm$ 0.19 & 9.28$\pm$0.21\\
$\dot{m}$ ($\times$ 10$^4$ g cm$^{-2}$ s$^{-1}$) & 2.59$\pm$0.05 & 2.91$\pm$0.07 & 3.19$\pm$0.07 & 3.42$\pm$0.08 \\
$\chi^2/dof$ & 250/241 &  304/258 & 315/258 & 251/257\\
\hline
 \end{tabular}
    \end{threeparttable}
    
              \begin{tablenotes}
    \item[1] \textsuperscript{1} Parameter is frozen

    \end{tablenotes}
    
    \end{table*}
 \begin{table*}
\renewcommand{\arraystretch}{1.4}
 \begin{threeparttable}
\centering
		\caption{Best-fit spectral parameters of 4U 1735-44 using model \textit{tbabs*edge*cons*(thcomp*diskbb+gauss)} across different sections of the HID. Here edge energy is 1.72 keV.}
        \label{tab:tab-spec-1735}
	\begin{tabular}{lllll} 
		\hline
        Parameters &  \multicolumn{4}{l}{Segments of the HID}\\
        \hline
         &                B1 & B2 & B3 & B4 \\
  $N_H$ $(\times 10^{22} cm^{-2})$&   $0.20_{-0.01}^{+0.01}$ &	$0.21_{-0.01}^{+0.01}$ &	$0.22_{-0.01}^{+0.01}$ &	$0.20_{-0.01}^{+0.01}$ \\
$\Gamma$ & $1.65_{-0.01}^{+0.01}$ &	$1.50_{-0.07}^{+0.03}$ &	$1.41_{-0.11}^{+0.03}$ &	$1.42_{-0.06}^{+0.02}$ \\
$kT_e$ (keV) & $2.63_{-0.06}^{+0.05}$ &	$2.42_{-0.07}^{+0.07}$ &	$2.45_{-0.08}^{+0.08}$ &	$2.89_{-0.11}^{+0.12}$ \\
CF& 0.80\tnote{1} &	$0.66_{-0.13}^{+0.06}$ &	$0.64_{-0.10}^{+0.07}$ &	$0.74_{-0.12}^{+0.09}$ \\
$kT_{in}$ (keV) & $0.60_{-0.02}^{+0.02}$ &	$0.70_{-0.05}^{+0.09}$ &	$0.73_{-0.06}^{+0.07}$ &	$0.69_{-0.09}^{+0.08}$ \\
$N_{DBB}$ & $1395_{-160}^{+169}$ &	$822_{-236}^{+242}$ &	$776_{-238}^{+229}$ &	$928_{-361}^{+631}$ \\
$E_G$ (keV) & $6.74_{-0.06}^{+0.07}$ &	$6.65_{-0.03}^{+0.03}$ &	$6.69_{-0.03}^{+0.03}$ &	$6.70_{-0.04}^{+0.04}$ \\
$\sigma_G$ (keV)& $0.27_{-0.10}^{+0.08}$ &	$0.21_{-0.02}^{+0.02}$ &	$0.19_{-0.03}^{+0.03}$ &	$0.19_{-0.04}^{+0.05}$ \\
$N_G$ ($\times 10^{-3}$) & $2.4_{-0.6}^{+0.6}$ &	$2.3_{-0.3}^{+0.2}$ &	$2.4_{-0.4}^{+0.3}$ &	$2.8_{-0.5}^{+0.4}$ \\
EW (eV) & 60.9$^{+15.3}_{-15.3}$ & 49.3$^{+4.3}_{-4.3}$ & 42.6$^{+5.3}_{-7.1}$ & 44.5$^{+6.4}_{-7.9}$ \\
Significance (in $\sigma$)  & 6.05   &   8.42 &  6.81 & 5.56 \\
\hline
$\tau$ & $14.23^{+0.38}_{-0.43}$ & $17.6^{+1.23}_{-2.97}$ & $19.98^{+1.72}_{-5.75}$ & $17.75^{+1.26}_{-3.17}$\\
$y-par$ & $4.17^{+0.22}_{-0.22}$ & $5.84^{+0.82}_{-0.82}$ & $7.65^{+1.32}_{-4.39}$ & 7.13$^{+1.01}_{-2.51}$\\
$R_{eff}$ (km) & $64.94^{+3.94}_{-3.73}$ & $50.51^{+7.45}_{-7.26}$ & $50.37^{+7.43}_{-7.74}$ & $55.76^{+18.96}_{-10.84}$ \\
$F_{tot}$ & 6.16$\pm$0.14 & 6.65$\pm$0.15 & 7.58$\pm$0.17& 8.51$\pm$0.19\\
$F_{soft}$ & 3.65$\pm$0.08 & 3.89$\pm$0.08 & 4.17$\pm$0.09 & 4.47$\pm$0.1\\
$F_{hard}$ & 2.45$\pm$0.06 & 2.75$\pm$0.06 & 3.39$\pm$0.08 & 4.03$\pm$0.09\\
$\dot{m}$ ($\times$ 10$^4$ g cm$^{-2}$ s$^{-1}$) & 1.74$\pm$0.04 & 1.88$\pm$0.04 & 2.14$\pm$0.05 & 2.41$\pm$0.05\\
$\chi^2/dof$ & 227/238 & 284/253 & 274/248 & 295/243\\
\hline
\end{tabular}
    \end{threeparttable}
              \begin{tablenotes}
    \item[1] \textsuperscript{1}Parameter is frozen

    \end{tablenotes}
    
    \end{table*} 
  \begin{table*}
\renewcommand{\arraystretch}{1.4}
	\centering
	\caption{Best-fit  spectral parameters  of Cyg X-2  across different segments of the HID using model \textit{tbabs*edge*edge*cons*(thcomp*diskbb+gauss+relxillNS)}. The parameters of reflection model is given. The inner disk radius is fixed at 15 $R_{ISCO}$, iron abundance ($AF_e$)  is fixed at solar abundance. $R_N$ is the normalization of the reflection component. The Gaussian model used here describe the emission line at $\sim$ 1 keV}
    \label{tab:tab-relspec-cygx2}
    
	 \begin{threeparttable}
    \begin{tabular}{lllllllll} 
		\hline
        Parameters &  \multicolumn{8}{l}{Segments of the HID}\\
        \hline
   &                HB1 & HB2 & HB3 & HB4 & HA & NB1 & NB2 & NB3\\
   \hline
$\xi$\tnote{1} & 2.99&	$2.99$ &	$2.46$ &	$2.46$ &	2.46 &	$2.46$ &	$2.46$ &	$2.46$ \\
$R_{N}$ ( $\times$ 10$^{-3}$) & $3.9_{-0.2}^{+0.2}$ &	$1.9_{-0.5}^{+0.5}$ &	$1.9_{-0.5}^{+0.5}$ &	$1.1_{-0.4}^{+0.1}$ & $2.7_{-0.4}^{+0.8}$ &	$3.9_{-0.4}^{+0.7}$ &	$3.4_{-0.7}^{+1.2}$ &	$3.3_{-1.3}^{+1.4}$\\
$\chi^2/dof$ & 275/268 & 214/257 & 223/277 & 262/265 & 281/266 & 265/267 & 238/241 & 271/237\\
  \hline
\end{tabular}
    \end{threeparttable}
              \begin{tablenotes}
    \item[1] \textsuperscript{1} Parameter is frozen at the best values

    \end{tablenotes}
    
    \end{table*}

    \begin{table*}
\renewcommand{\arraystretch}{1.4}
	\centering
	\caption{Best-fit  spectral parameters  of 4U 1820-30  across different segments of the HID using model \textit{tbabs*edge*edge*cons*(thcomp*diskbb+gauss+relxillNS)}. The Gaussian component represents the absorption line at $\sim$ 1 keV. The best fit parameters using model \textit{tbabs*edge*edge(thcomp*diskbb+relxillNS) } of GX 9+1, Ser X-1 and 4U 1735-44 are also provided in this table.}
    \label{tab:tab-relspec-all}
    
	 \begin{threeparttable}
    \begin{tabular}{llllll} 
		\hline
          Parameters &  \multicolumn{5}{l}{Segments of the HID}\\
        \hline
         &                B1 & B2 & B3 & B4 & B5\\
         \hline
        & \multicolumn{5}{l}{4U 1820-30}\\
 \hline
 $R_{in}\tnote{1} (R_{ISCO}$ & 20 & 20 & 20 & 20 & 35 \\ 
	 $\xi$\tnote{1}& $4.16$ &	$4.42$ &	$4.50$ &	$3.50$ &	$4.4$ \\
$AF_e$\tnote{1} & 1.0 &	$1.0$ & 	$1.0$ &	$1.0$ &	$1.0$ \\

$R_N$ ($\times 10^{-3}$) & $0.5_{-0.3}^{+0.4}$ &	$0.1_{-0.1}^{+0.3}$ &	$1.1_{-1.0}^{+0.6}$ &	$1.9_{-0.7}^{+0.5}$ &	$2.1_{-0.7}^{+1.2}$ \\
$\chi^2/dof$ & 261/237 & 276/236 & 245/242 & 306/241 & 220/235\\
\hline 
        & \multicolumn{5}{l}{Ser X-1}\\
        \hline
    $R_{in} (R_{ISCO})$  &  $6.93^{+3.11}_{-1.62}$ &	$10.74^{+2.4842}_{-2.89}$ &	$14.53^{+8.36}_{-8.18}$ &	$11.82^{+3.55}_{-2.54}$ &	$7.36^{+1.5291}_{-1.58}$ \\
$\xi$\tnote{1}& $3.5$ &	$3.6$  &	$3.8$ &	$3.2$ &	$3.70$ \\
$AF_e$\tnote{1} & $5.0$ &	$5.0$ & $5.0$ &	$5.0$ &	$5.0$ \\
$R_N (\times 10^{-3})$ & $0.5_{-0.1}^{+0.1}$ &	$0.6_{-0.1}^{+0.1}$ &	$0.9_{-0.1}^{+0.1}$ &	$0.4^{+0.1}_{-0.1}$ &	$0.7_{-0.1}^{+0.1}$ \\
212/231 & 288/241 & 369/249 & 343/255 & 368/247\\
  \hline
  \hline 
        & \multicolumn{5}{l}{GX 9+1}\\
        \hline
    $R_{in} (R_{ISCO})$  &  $1.69^{+0.55}_{-0.33}$ &	$1.32^{+0.22}_{-0.20}$ &	$1.20^{+0.10}_{-0.12}$ &	$1.35^{+0.10}_{-0.15}$ \\
$\xi$ \tnote{1}& $1.01$ &	$1.01$ &	$1.01$ &	$1.01$ \\
$AF_e$\tnote{1} & $1.0$ &  $1.0$ &	$1.0$ &	$1.0$ \\
$R_{N} (\times 10^{-3})$ & $3.5_{-0.8}^{+0.9}$ &	$4.3_{-0.5}^{+0.5}$ &	$5.5_{-0.9}^{+0.6}$ &	$7.5_{-0.9}^{+0.7}$ \\
$\chi^2/dof$ & 269/242 & 342/259 & 353/259 & 286/258 \\
\hline   
\hline 
        & \multicolumn{5}{l}{4U 1735-44}\\
        \hline
        $R_{in} (R_{ISCO})$ & $1.35^{+0.32}_{-0.20}$ &	$1.44^{+0.16}_{-0.15}$ &	$1.44^{+0.22}_{-0.17}$ &	$1.43^{+0.22}_{-0.20}$ \\
$\xi$ \tnote{1}& $2.2$ &	$2.0$ &	$2.0$ &	$2.0$ \\
$AF_e$\tnote{1} & $2$ &	$2$ &	$2$ &	$2$ \\
$R_N$ & $1.3_{-0.2}^{+0.3}$ &	$2.6_{-0.2}^{+0.4}$ &	$3.0_{-0.3}^{+0.4}$ &	$2.9_{-0.4}^{+0.3}$ \\
$\chi^2/dof$	& 258/239 & 344/254 & 302/249 & 322/244\\
\hline
\end{tabular}
    \end{threeparttable}
              \begin{tablenotes}
    \item[1] \textsuperscript{1} Parameter is frozen

    \end{tablenotes}
    
    \end{table*}   
\section{Discussion}
\textit{XSPECT} is currently performing
long-duration observations of many X-ray binaries. In this work,
we present  the results of a detailed spectral analysis  of six
NS-LMXBs: Cyg X-2, 4U 1820-30, 4U 0614+091, Ser X-1, GX 9+1 and 4U 1735-44. 
We used a Comptonization convolution model in XSPEC \textit{thcomp} \citep{2020MNRAS.492.5234Z} in combination
with multi-color disk emission (MCD) to describe the X-ray spectra
of all six sources. 
\begin{figure*}[htb!]
     \centering
     \begin{subfigure}[b]{0.48\textwidth}
         \centering
         \includegraphics[width=\textwidth]{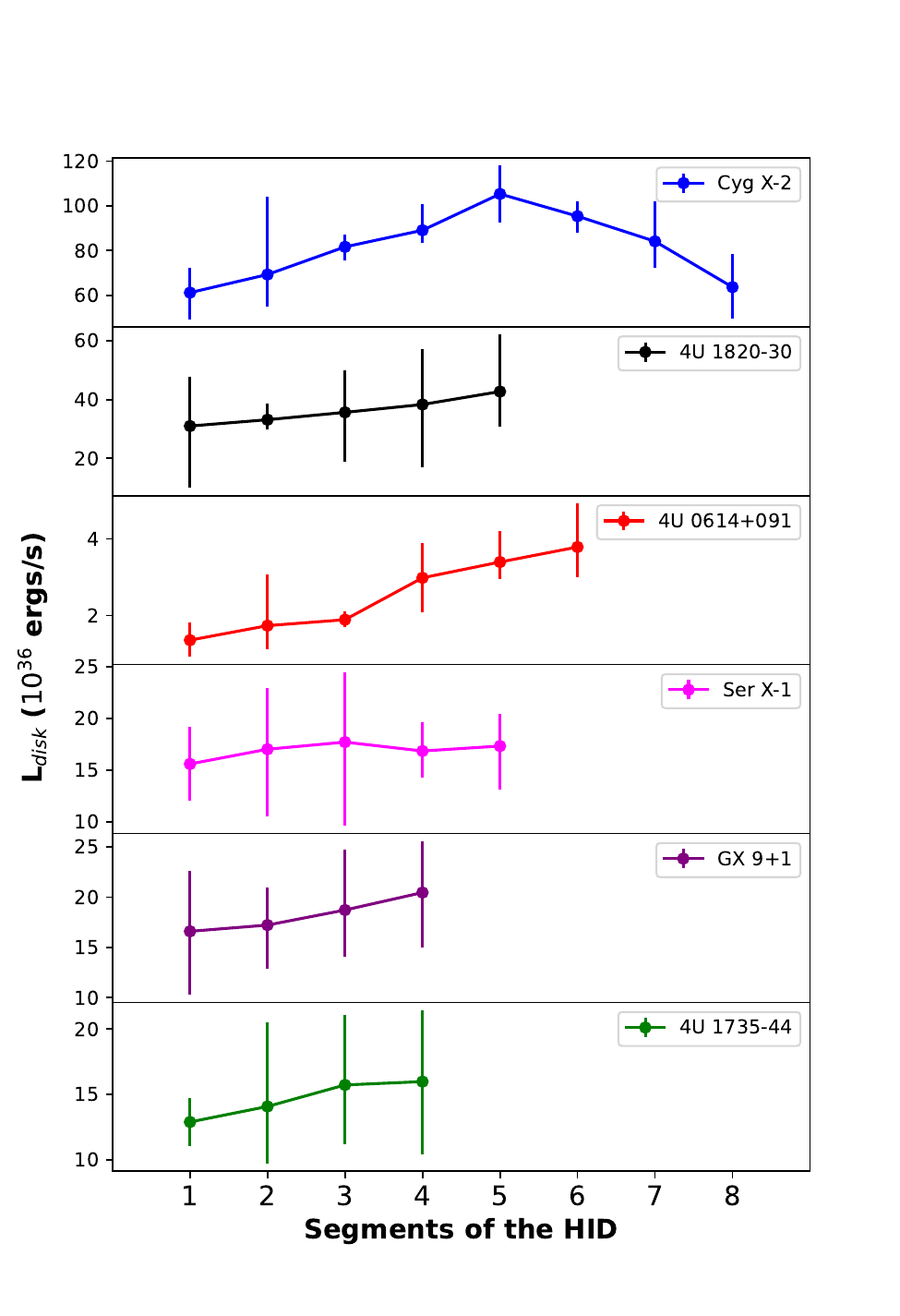}
         \caption{Variation of the integrated disk luminosity for Cyg X-2 and five atoll sources as a function of position on the HID. }
        \label{fig:lseed}
     \end{subfigure}
     \hfill
     \begin{subfigure}[b]{0.48\textwidth}
         \centering
         \includegraphics[width=\textwidth]{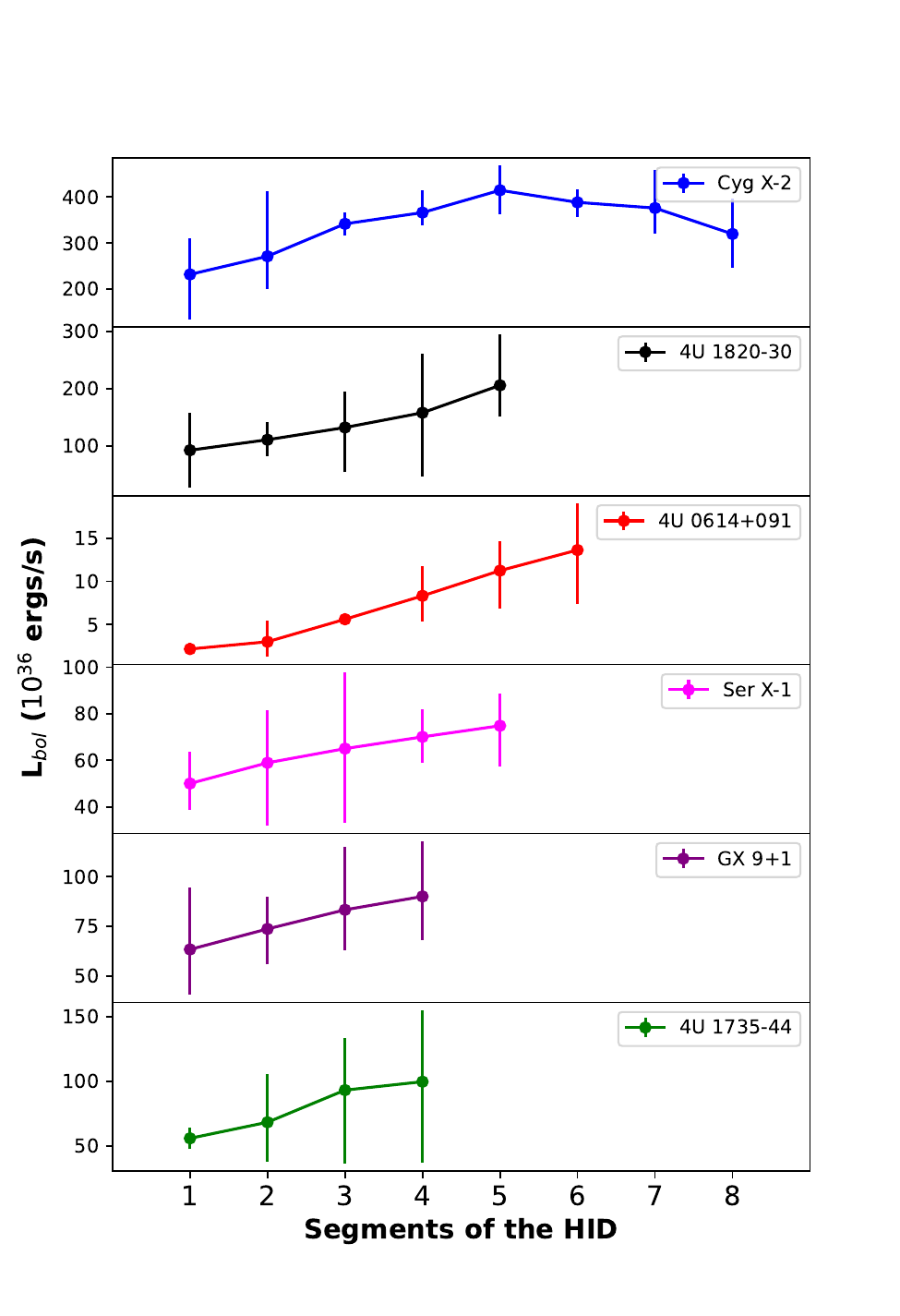}
         \caption{Bolometric luminosity as function of position on the HID.}
         \label{fig:lbol}
     \end{subfigure}
     \caption{The disk luminosity and bolometric luminosity as function position on the HID.}
     \end{figure*}
\subsection{Cyg X-2}

 During our observations, the HID
of Cyg X-2 exhibited a well-developed HB and NB, showing significant evolution in 
both intensity and hard-color (see Figure \ref{fig:hid}). The overall shape of the HID
resembles that observed during the \textit{BeppoSAX} observations (see Figure \ref{fig:hidbeppo}). 
However, the normal branch appears to be more prominent during the present \textit{XSPECT} observations.
 The spectral modeling of Cyg X-2 suggests that the corona is optically thick
 ($\tau \sim 14-20$) and is characterized by a low electron temperature ($kT_e \sim
1.3-2.2 keV$). The inferred accretion disk radius ($R_{eff}$)  is around $130-200$ km, which is approximately a factor of 1.5 larger (after color correction) than that observed during the joint \textit{BeppoSAX} and \textit{RXTE} observations \citep{2002ApJ...567.1091P}. The optical depth $\tau$ is found to be higher, and the electron temperature $kT_e$ is observed to be lower during the XSPECT observations compared to that reported by \citet{2002ApJ...567.1091P}.  Cyg X-2, which exhibits intensity variations on time scales of $\approx$ 78 days \citep{1996ApJ...473L..45W}, causes its spectral nature and the shape of the Z-track to vary with the mass accretion rate \citep{1996A&A...311..197K}. Hence, the observed differences in the spectral parameters  could be attributed to long term variation in the X-ray flux.

The optical depth remains nearly constant in HB, though
the intensity significantly increases along this branch. However, $kT_e$ shows a
 decrease from HB3 to the hard apex HA . We also noticed that the accretion
 disk radius increases from $\sim$ 130 to 180 km along the HB. However, the disk
 temperature $kT_{in}$ does not show a  significant variation, suggesting that the seed
 photon flux is increasing. This is expected if the mass accretion rate is
 regulating the motion of the source along the HB. The covering fraction is
 close to unity from HB3 to HA, suggesting that the corona covers the inner accretion disk. 
 An increase in the $R_{eff}$ indicates a possible increase in the size of the Comptonizing region. A decrease in the height of the corona due to enhanced cooling and an increase in its lateral extent can explain the constancy of the optical depth along the HB. \cite{2019MNRAS.490.1350B} also noted in their study of the black hole source MAXI J1820+070  that during the spectral softening, the height of the corona decreased. The \textit{RXTE+BeppoSAX} and \textit{BeppoSAX} observations showed that in the HB, the Comptonized component did not evolve significantly, and the inner accretion disk radius  decreased along the HB \citep{2002ApJ...567.1091P,2002A&A...386..535D}. However, they found that the disk temperature increased  along the HB.
 
 As the source moves from HB to the NB and further down in the NB, $\tau$ increases and $kT_e$ decreases. Probably, a fraction of matter is removed from the accretion disk and fed into the corona, causing an increase in the optical depth. The joint \textit{RXTE/BeppoSAX} observations showed that $\tau$ slightly decreases and $kT_e$ slightly increases along the NB \citep{2002ApJ...567.1091P}. However, when we use the same model (\textit{compTT+diskbb}) to describe the X-ray spectra of the NB, the optical depth remains nearly constant (except at HB1 and NB2 where it is higher) and $kT_e$ decreases. This may be due to  the fact that we have used the seed photon source as the accretion disk.
 
 We also studied the evolution of the X-ray flux of the source. The flux increases along the HB and is highest in the HB-NB vertex (HA) and then decreases along the NB. The evolution of $F_{hard}$/$F_{tot}$ indicates that the source spectra are soft in the NB. The decrease in intensity along the NB can be explained if a  fraction  of the corona is not visible to the observer in this branch.

We also observe an iron line in the Cyg X-2 spectra at energies $6.6-6.7$ keV, suggesting the presence of ionized reflection. An emission line at $\sim$ 0.9-1.0 keV is seen in all segments of the HID. A low energy emission line at $\sim$ 1 keV has previously been reported in GX 349+2 \citep{2001ApJ...554...49D} and during a previous \textit{BeppoSAX} observation of Cyg X-2 \citep{2002A&A...386..535D}. The observed low energy emission line  can be attributed to a blend of narrow transition lines of  ionized  Fe, O, and other high Z elements \citep{2002A&A...386..535D,2001ApJ...554...49D}.

\subsection{4U 1820-30}
The hard color of the source 4U 1820-30 does not show any significant variation
, though the intensity increases from 15 counts/s to 30 counts/s.  However, the
spectral analysis indicates that the overall shape of the spectra is changing
along the HID. $kT_e$ is found in the range of $\sim$ $5.5-11$ keV and shows a decreasing trend from B1 to B5, suggesting coronal cooling with increasing intensity. $kT_e$ around 5-10 keV has been previously observed close to the lower island and the lower-banana state in the HID \citep{2000ApJ...542.1000B, 2013ApJ...767..160T}. The covering fraction is close to unity, and the accretion disk is truncated at $\sim$  280-550 km, which suggests a large corona covering the inner part of the accretion disk. \citet{2000ApJ...542.1000B} found an inner accretion disk radius of $\approx$ 120 km (after color correction, assuming an 8.4 kpc distance and correcting for inclination) in the lower island state (similar to our observation). The inferred accretion disk radius is $\sim$ 2 times larger (during  B1-B4) during our observations compared to that estimated using \textit{RXTE} observations. The observed mismatch could be attributed to the different energy bands of the two instruments, the different models (\textit{CPL+DBB} vs \textit{thcomp*diskbb}), and the variation in the spectral states of the source over time. The large inner accretion disk radius in the B5 state could be due to the change in the coronal geometry (corona covering the inner disk), which is supported by the fact that the covering fraction increased during B5.

A detailed spectral evolution study of the source was carried out using  long-term observations with \textit{BeppoSAX} and \textit{RXTE}\citep{2013ApJ...767..160T}. The source traced the island and banana states.  They noted that $\Gamma$ remains close to 2 during the entire observations. However, $kT_e$ varies from $\sim$  2.9 to 21 keV. During the \textit{XSPECT} observations, $\Gamma$ varied from $\sim$ 1.9 to 1.6.
A Gaussian absorption feature at $\sim$ 1 keV was observed in all sections of the HID that is probably associated with the Ne X transition \citep{2006ApJ...647.1341I}.
\subsection{4U 0614+091}
4U 0614+091 exhibited quasi-periodic variation in intensity on time scales of a week (see Figure \ref{fig:light}). Such a variation has been previously reported in the source using \textit{NICER} data \citep{2023ApJ...957...27M}. We find that as the intensity decreases, the hard color increases, indicating that the spectrum becomes harder at lower intensities (see Figures \ref{fig:light} and \ref{fig:hid}). The lower optical depth ($\tau$ $\sim$ 0.8-1.4) and high electron temperature (50-120 keV) suggest that the source was in the low-hard or island state during the first two segments (IS1, IS2) of the HID.  The source spectra were softer from
segments BS1 to BS4, which were characterized by a low electron temperature and a high optical depth. Therefore, the source was in the `banana' state from BS1 to BS4. The present analysis suggests that as the source intensity varies on a time scale of one or two weeks, the spectral state also varies. Hence, unlike other atoll sources, the time scale of the spectral transition is short for this source. The  X-ray spectra of the source were investigated in detail with long term \textit{NICER} and \textit{NuSTAR} observations \citep{2024ApJ...975...68M}. They applied \textit{diskbb+bbody+cutoffpl} plus a reflection model. They also found significant variations in the cut-off energy, power-law index, and accretion disk parameters. The covering fraction was found to be near unity in IS1 and IS2, suggesting that the accretion disk is covered by the corona. The covering fraction is around $30-40$ \% from BS1 to BS4, indicating that part of the disk becomes visible as the size of the corona decreases. We also detected absorption features at $\sim$ 1 keV in all segments of the HID, probably due to a transition in the Ne X ion. 
\subsection{Ser X-1}
A low $kT_e$ and a high $\tau$ obtained from spectral fitting suggest that the source was in the banana state during \textit{XSPECT} observations. The X-ray spectra did not show much evolution. \citet{2020MNRAS.494.3177M} analyzed the \textit{NuSTAR} observations of this source  and modeled the X-ray spectrum with a combination of Comptonized emission, an MCD component, and reflected emission. They reported an inner disk radius of $25-35$ km, which, after applying the color-correction factor, agrees with the $R_{eff}$ values obtained in our observations. The photon index $\Gamma$ and the electron temperature $kT_e$ reported  using the \text{NuSTAR} observation \citep{2020MNRAS.494.3177M} are similar to the values obtained using the XSPECT data of the source.  We have also observed an iron line with an energy of $\sim$ 6.6 keV and equivalent widths in the range of $\sim$ $70-90$ eV. The width of the iron line varies from $\sim$ 0.16 keV to $\sim$ 0.25 keV. The covering fraction varies between 80\% and 100\%, suggesting that the corona size is varying.
\subsection{GX 9+1}
\citet{2023MNRAS.525.2355T} studied the spectral evolution of the source using the \textit{AstroSat} data. They used a model similar to the one used in our study. Their studies revealed that $kT_{in}$ is in the range of $\sim$ $1.7-2$ keV, which is higher compared to those obtained in this work ($kT_{in}$ $\sim$ 0.9 keV). However, the values of $kT_{in}$ and disk normalization reported by \citet{2025MNRAS.540.1578S} using \textit{NICER}, \textit{NuSTAR} , and \textit{IXPE} data are quite similar to  those observed in the present study. The present analysis also suggests that an optically thick, cool corona covers the inner region of the accretion disk, which is in accordance with previous BeppoSAX observations \citep{2005A&A...439..575I}. 
\subsection{4U 1735-44}
The source remained in the soft spectral state during the \textit{XSPECT} observations. The observed values of $kT_{in}$  agree with previously reported  values in the source \citep{2020ApJ...895...45L,2024MNRAS.534.2783L}. However, the accretion disk is truncated at slightly larger values ($\sim$ 50-60 km). Also, $\Gamma$ ($\sim$ 1.97)  and $kT_e$ ($\sim$ 3.13) reported by \citet{2020ApJ...895...45L} are slightly higher compared to the values obtained using XSPECT spectral analysis. The covering fraction of the corona is $\sim$ 65-80\%, which suggests that the inner part of the accretion disk is not completely obscured by an optically thick and cool corona.   
\\
\linebreak
We found that in the five atoll sources, $\Gamma$ decreases, and the ratio $F_{hard}$/$F_{tot}$ increases with increasing total flux $F_{tot}$, suggesting the hardening of the Comptonized emission. We also noticed a subtle increase in the $y-par$ with an increase in the X-ray flux, which suggests that the strength of the Comptonized component is increasing. Cyg X-2 shows an opposite trend, where $\Gamma$ increases and $y-par$ decreases with an increase in the X-ray flux. This suggests that the nature of the accretion flow  is probably different in the atoll sources and the Z-source Cyg X-2. 
Further, we derive the accretion disk luminosity using the formula,
\begin{equation}
L_{disk} = 4 \pi R_{in}^2 \sigma T_{in}^4
\end{equation}
where, $T_{in}$ is the inner disk temperature, and $\sigma$ is the Stefan-Boltzmann constant.

The bolometric luminosity of the source is given by,
\begin{equation}
L_{bol} = (1-f)*L_{disk} + f*L_{disk} (1+y)
\end{equation}
where $f$ is the covering fraction of the corona and $y$ is the Compton $y-par$. 
The variation of $L_{disk}$ and $L_{bol}$ is depicted in Figures \ref{fig:lseed} and \ref{fig:lbol} respectively.
From the figure, it is evident that the motion of the atoll sources along the HID is driven by an increase in the disk luminosity, as expected if the mass accretion rate is increasing. The bolometric luminosity also increases along the HID, which agrees with the variation seen in the total flux. In Cygnus X-2, $L_{disk}$ increases as the system moves along the HB of the HID and then decreases as the source further moves along the NB. If the mass accretion rate is increasing along the NB, as indicated by the  multi-wavelength observation of the source \citep{1990A&A...235..131H}, then the decrease seen in $L_{disk}$ is probably linked to the disruption of the inner region of the accretion disk and asymmetric accretion flow at a super-Eddington accretion rate ($L_{bol}$ = 1.7 $L_{Edd}$ at HA). At super-Eddington rates, photons primarily diffuse through optically thin regions \citep{1995ApJ...454L.137P}.    
\section{Summary}
\begin{enumerate}
\item We investigated the evolution of the X-ray spectral properties of the NS-LMXBs: Cyg X-2, 4U 1820-30, 4U 0614+091, Ser X-1,  GX 9+1 and 4U 1735-44 as a function of position on the HID using long duration \textit{XSPECT} data.
\item The X-ray spectra of these sources were described by \textit{thcomp*diskbb} and \textit{compTT+diskbb} models, where \textit{thcomp*diskbb} model gives a better description of the source spectra.
\item The Fe emission line at $\sim$ 6.6 keV is observed in all sources except for the source 4U 0614+091. An emission line at $\sim$ 0.91 keV is observed in Cyg X-2, and an absorption line at $\sim$ 1 keV is observed in 4U 0614+091 and 4U 1820-30.
\item Cyg X-2 traced two branches, HB and NB, in the HID during the \textit{XSPECT} observations. The evolution of the source along the HB and NB is determined by variations in the Comptonization flux, inner accretion disk radius, optical depth, and electron temperature.
\item 4U 0614+091 showed two states: island and banana. The electron temperature was lower, and the optical depth was higher in the banana branch, as expected.
\item 4U 1820-30 was found in the lower part of the island state and  showed significant evolution in Comptonization parameters.
\item Ser X-1, GX 9+1, and 4U 1735-44 were in the soft spectral state (banana state) where the truncated accretion disk is  either partially or completely covered by an optically thick corona. 
\item The accretion flow is truncated in all cases, where the region between the inner part of the disk and the neutron star surface is occupied by the hot corona/inner-flow. The spectral data alone are not sufficient to constrain the geometry of the corona, and a detailed spectro-polarimetric analysis is required in order to investigate the accretion flow geometry of LMXBs.
\end{enumerate}
 \paragraph{Acknowledgments}
The authors thank GH, SAG, DD, PDMSA, and the Director URSC for their encouragement and continued support in carrying out this research. 
This research has made use of data and  software provided by the High Energy Astrophysics Science Archive Research Center (HEASARC), which is a service of the Astrophysics Science Division at NASA/GSFC.



\paragraph{Data Availability Statement}
The \textit{XSPECT} data used here are available at \href{https://pradan1.issdc.gov.in/x01/}{PRADAN}.  The \textit{BeppoSAX} data used here are available at the  \href{https://heasrc.gsfc.nasa.gov}{High Energy Astrophysics Science Archive Research Center (HEASARC)} site.



\bibliographystyle{raa}
\bibliography{example}
\end{document}